\documentclass[acmsmall]{acmart}
\usepackage{mathpartir}
\usepackage{stmaryrd}
\usepackage{cleveref}
\usepackage{amsmath}
\usepackage{amsthm}
\usepackage{enumitem}
\usepackage{xspace}
\usepackage{tabularx}
\usepackage{wrapfig}
\usepackage{xcolor}
\usepackage{tikz}
\usetikzlibrary{arrows.meta,decorations.pathmorphing,calc, positioning,bending}
\usetikzlibrary{arrows.meta,decorations.pathreplacing,calc}

\usepackage{etoolbox} 
\newbool{showappendix}
\setbool{showappendix}{true}

\newcommand{\appreftext}{the supplementary materials}
\ifbool{showappendix}
  {\newcommand{\appref}[1]{\Cref{#1}}}
  {\newcommand{\appref}[1]{\appreftext}}
\author{Vaibhav Mehta}
\affiliation{%
  \institution{Cornell University}
  \city{Ithaca, NY}
  \country{USA}
}
\orcid{0000-0003-2357-3023}
\email{vm353@cornell.edu}
\author{Idhant Gode}
\affiliation{%
   \institution{Cornell University}
  \city{Ithaca, NY}
  \country{USA}
}
\orcid{0009-0004-1515-2995} 

\author{Justin Hsu}
\affiliation{%
   \institution{Cornell University}
  \city{Ithaca, NY}
  \country{USA}
}
\orcid{0000-0002-8953-7060}

\definecolor{manifold}{RGB}{236,242,250}
\definecolor{manifoldedge}{RGB}{70,110,160}
\definecolor{paraA}{RGB}{231,111,81}    
\definecolor{paraB}{RGB}{42,157,143}     
\definecolor{vecA}{RGB}{183,65,40}
\definecolor{vecB}{RGB}{20,110,98}
\definecolor{maparrow}{RGB}{90,70,150}
\providecommand{\logic}{\textsc{SymPL}\xspace}
\providecommand{\qlogic}{\textsc{SymplErr}\xspace}
\providecommand{\tool}{\textsc{SymplEst}\xspace}

\newcommand{\sem}[1]{\llbracket #1 \rrbracket}
\newcommand{\R}{\mathbb{R}}
\newcommand{\N}{\mathbb{N}}
\newcommand{\id}{\mathrm{id}}
\newcommand{\Skip}{\mathbf{skip}}
\newcommand{\For}[1]{\mathbf{for}\,(i := 0;\; i < #1;\; i{+}{+})}
\newcommand{\Solve}[3]{\mathsf{solve}(#1,\;\mu #2.\,#3)}
\newcommand{\solve}{\mathsf{solve}}
\DeclareMathOperator{\degg}{deg}
\newcommand{\depth}{\mathrm{depth}}
\usepackage{thmtools}
\declaretheorem[name=Theorem,numberwithin=section]{theorem}
\declaretheorem[name=Lemma,numberwithin=section]{lemma}
\declaretheorem[name=Definition,numberwithin=section]{definition}
\declaretheorem[name=Assumption,numberwithin=section]{assumption}
\declaretheorem[name=Remark]{remark}

\setcopyright{cc}
\setcctype{by}
\acmJournal{PACMPL}
\acmYear{2027} \acmVolume{11} \acmNumber{POPL} \acmArticle{5}
\acmMonth{1} \acmDOI{10.1145/3871707}

\begin{document}

\title{A \logic Program Logic for Geometric Numerical Integrators}
\begin{abstract}
Geometric numerical integrators are key algorithms for simulating differential equations and are used routinely across science and engineering. They approximate the evolution of a dynamical system while preserving geometric structure, i.e., \emph{differential forms}, ensuring simulations remain physically faithful over long time horizons. Yet, establishing that a given integrator actually preserves a geometric invariant is subtle and error-prone. Today, these proofs are largely conducted manually by experts, a task that involves reasoning about the complex interactions between program semantics and differential forms. 

We present \logic, a Hoare-style program logic for verifying geometric
invariants of numerical integrators. In \logic, assertions are differential
forms, and proof rules describe how programs transform them.  \logic formalizes
the semantics of calls to implicit equation solvers, which are common in
geometric integrators.  Next, we develop \qlogic, a quantitative extension of
\logic that bounds how far a program drifts from preserving a differential form
when an implicit solver can only compute an approximate solution.
Finally, we implement \tool, an automated verifier
for \logic, and use it to verify geometric properties of a suite of 
integrators.
\end{abstract}


\maketitle
\section{Introduction}
Differential equations serve as a key tool in modeling physical systems. They define how the state of a system---the position of a planet,
the velocity of a particle, or the configuration of a
protein---changes from one instant to the next. By solving such an equation, we can recover the state of a system at any given point in time, allowing us to predict and understand how a physical system behaves.
However, most differential equations cannot be solved exactly and must be
simulated on a computer. At a high level, we can pick a small step size
$h$ and write a program that, given the current state at time $t$, computes
the approximate state at time $t + h$.
Running this program in a loop traces out the trajectory of the
system; such a program is called an \emph{integrator}.

However,
an integrator can only approximate the solution to a differential
equation: each step is off by a little, and after many steps, these errors
accumulate. Worse still, errors can change the
character of the motion. For instance, a planet that orbits indefinitely in an idealized model might slowly spiral into the sun in simulation. Similarly, a frictionless pendulum that should swing forever might steadily gain or lose energy.  Thus, over time, the simulation can stop making physical sense.

\paragraph{Geometric Numerical Integration}  
Many ideal systems of interest conserve certain geometric quantities exactly. \emph{Geometric numerical integrators} are integrators designed to preserve these quantities at every step, so that even though each step is still approximate, the errors no longer change the character of the motion. For instance, a simulated planet will keep orbiting around the sun, and a simulated pendulum can avoid a systematic drift in energy over long time horizons.
This long-time fidelity is backed by a rich mathematical theory, developed
over decades, starting from the pioneering works
of~\citet{de1956methods,ruth1983canonical,feng1984difference}; see~\citet{hairer2006geometric} for a comprehensive overview.  

It has been repeatedly observed that geometric integrators outperform
general-purpose methods over long time horizons~\cite{wisdom1991symplectic, marsden2001discrete, hartmann2016molecular}. 
Thus, geometric integrators have become indispensable across science.
They underpin simulations in molecular dynamics~\cite{tuckerman1992reversible}, plasma and
accelerator physics~\cite{boris1970relativistic,forest1990fourth}, and celestial
mechanics. They have also found applications in areas like machine
learning~\cite{francca2020conformal}, computer
graphics~\cite{kharevych2006geometric}, and even underlie many sampling
techniques via Hamiltonian Monte Carlo as implemented in the Stan programming
language~\cite{gelman2015stan}. Geometric
integrators are supported by major simulation packages and
libraries~\cite{plasmapy2026,pyhamsys,zymplectic}, and scientists continue to
develop increasingly sophisticated integrators for new applications.
However, despite their importance, verification of geometric integrators has received little attention. 
  

\paragraph{Challenges}
Establishing that an integrator preserves its intended invariant is difficult
for several reasons. First, the invariant we want to verify is \emph{geometric}. These invariants are expressed using \emph{differential forms}---mathematical objects that capture geometric structure. The specification concerns how the program transforms tangent vectors and differential forms, beyond individual input-output values.
Such properties are difficult to test, since a trajectory can seem physically plausible even as the geometric quantity drifts.

Second, an integrator can preserve its invariant exactly even if individual statements distort the geometric invariant. 
Therefore, reasoning compositionally becomes challenging. 

Third, geometric integrators are mathematically intricate programs. They are composed of complex expressions and can take \emph{implicit} steps, in which the next state is defined as the solution of a fixpoint equation with no closed-form solution. 
Such equations are typically delegated to off-the-shelf solvers that can be swapped without changing the integrator. Worse still, in practice, solvers compute fixpoints only approximately, introducing errors that can break preservation of the differential form. When a programmer observes such drift, they cannot easily tell whether it stems from a bug in the integrator or from solver inaccuracy---meaning our verification techniques must also account for these errors. 
These difficulties place geometric integrators beyond the reach of standard verification tools.

\paragraph{Our Work}
In this paper, we address these challenges by developing \logic, a program
logic for geometric integrators, including \textsc{SymPL}ectic integrators.
Our key idea is to use differential forms as assertions: pre- and
postconditions in \logic are differential forms, so triples directly express
geometric properties of programs. This addresses the first challenge, since we
no longer need to encode a geometric invariant indirectly as a predicate on
program values. It also addresses the second challenge because a triple
describes how a program transforms a differential form; intermediate assertions need not be the invariant itself, so \logic can reason compositionally even when individual
statements do not preserve the geometric invariant.


We address the third challenge in two ways. For integrators that require solving
fixpoint equations, \logic provides semantics and a proof rule for these
implicit solve commands. 
To reason about programs where a fixpoint is computed only approximately, we develop \qlogic, a quantitative extension of \logic that bounds how far a differential form can drift due to inexact fixpoint computations. 

Finally, we implement an automated verifier for \logic called \tool.  To our knowledge, \logic is the first program logic capable of reasoning about geometric numerical integrators, and \tool is the first tool to automatically verify geometric properties of integrators. 

After a brief overview (\Cref{sec:over}), we present our contributions:
\begin{enumerate}
\item We present \logic, a sound program logic for verifying geometric
  invariants in numerical programs (\Cref{sec:logic}). Using differential forms
  as assertions, \logic tracks how programs---including those with calls to
  implicit solvers---transform geometric properties.
  \item We demonstrate how \logic can be used to verify a range of integrators, including state-of-the-art integrators proposed in the scientific literature  (\Cref{sec:examples}). 
  \item We develop \qlogic, a \emph{quantitative} extension of \logic that bounds how much solver approximation errors can perturb geometric invariants (\Cref{sec:quant}). \qlogic tracks error propagation through differential forms as a function of solver accuracy, establishing formal guarantees on how closely the program preserves the invariant.
  \item We implement \tool, an automated verifier built on \logic, and
  use it to automatically verify geometric properties of a suite of 12 integrators (\Cref{sec:eval}). 
\end{enumerate}
\section{Technical Overview}
\label{sec:over}
\subsection{Geometric Numerical Integrators}
\label{subsec:s2Si}

\begin{figure}[t]
\begin{minipage}{0.5\textwidth}
\begin{tikzpicture}[>=Stealth, scale=0.65,
  compbrace/.style={decorate, decoration={brace, amplitude=4pt}, thick},
  guide/.style={densely dashed, gray!70, thin}]
 
  \draw[gray!20, very thin] (-0.4,-0.4) grid (5.4,4.6);
  \draw[->, thick] (-0.4,0) -- (5.6,0) node[below right] {$q$ \small(position)};
  \draw[->, thick] (0,-0.4) -- (0,4.8) node[above left] {$p$ \small(momentum)};
 
  \coordinate (Z) at (1,1);          
  \coordinate (U) at (3.6,1.6);      
  \coordinate (V) at (1.7,3.1);      
  \coordinate (W) at (4.3,3.7);      
 
  \fill[blue!15] (Z) -- (U) -- (W) -- (V) -- cycle;
  \draw[blue!55!black, thick] (Z) -- (U) -- (W) -- (V) -- cycle;
 
 
\draw[guide] (3.6,1) -- (U);                    
\draw[guide] (Z) -- (3.6,1);                    
\draw[compbrace, red!70!black]
   (3.6,0.9) -- (1,0.9)   node[midway, below=5pt] {$dq(u)$};

\draw[compbrace, red!70!black]
  (3.75,1.6) -- (3.75,1) node[midway, right=5pt] {$dp(u)$};
 
  \draw[guide] (V) -- (1,3.1);                    
  \draw[guide] (Z) -- (1,3.1);                    
  \draw[compbrace, green!45!black]
    (0.85,1) -- (0.85,3.1) node[midway, left=5pt] {$dp(v)$};
  \draw[compbrace, green!45!black]
    (1,3.25) -- (1.7,3.25) node[midway, above=5pt] {$dq(v)$};
 
  \draw[->, ultra thick, red!70!black]   (Z) -- (U)
    node[pos=0.6, below right=1pt] {$u$};
  \draw[->, ultra thick, green!45!black] (Z) -- (V)
    node[pos=0.6, above left=1pt] {$v$};
  \fill (Z) circle (2pt) node[below left=1pt] {$z$};
\end{tikzpicture}
        \caption{The symplectic form
       is the area of the parallelogram spanned by $u$ and $v$.}
       \label{fig:symp-fig}
  \end{minipage}
  \hfill
  \begin{minipage}{0.45\textwidth}
\centering
\[
\begin{aligned}
&{\color{red}\bigl\{\,dq\wedge dp\,\bigr\}} \\
&\For{T}\\
 &\;\;\;\;{\color{red}\bigl\{\,dq\wedge dp\,\bigr\}} \\
  &\;\;\;\; q := q + h\,p/m; \\
  &\;\;\;\;{\color{red}\bigl\{\,dq\wedge d(p-h\,k\,q)\,\bigr\}} \\
  &\;\;\;\; p := p - h\,k\,q; \\
 &\;\;\;\;{\color{red}\bigl\{\,dq\wedge dp\,\bigr\}}\\
 &{\color{red}\bigl\{\,dq\wedge dp\,\bigr\}}
\end{aligned} \]
\caption{Symplectic Euler program with a proof outline in \logic.}
\label{fig:tour-semi-euler}
\end{minipage}
\end{figure}
To make the idea of geometric numerical integration concrete, we consider a one-dimensional harmonic oscillator, in which a mass $m$ attached to a spring with a stiffness constant $k$ moves back and forth. The position $q$ and momentum $p$ of the mass, both functions of time, evolve according
to the differential equations
\[
  \dot q=\frac{p}{m},
  \qquad
  \dot p=-kq,
\]
where $\dot q$ and $\dot p$ denote derivatives with respect to time $t$.
The position changes as a function of the momentum and mass $m$, 
while the momentum is driven by the restoring force $-kq$.

This system is an instance of a \emph{Hamiltonian system}, which is a 
physical system with position coordinates
$q_1,\ldots,q_n$ and momentum coordinates $p_1,\ldots,p_n$, that preserves total energy as it evolves. Importantly, Hamiltonian systems preserve an underlying geometric structure called the \emph{symplectic form} which measures the oriented areas in the
$q_i$-$p_i$ coordinate planes, as shown in \Cref{fig:symp-fig}. In an exact
solution to a Hamiltonian system, this area remains constant over time. 

In a bit more detail, the symplectic form is expressed as a differential form: 
\[
  \omega_0=\sum_{i=1}^n dq_i\wedge dp_i.
\]
Intuitively, $dp$ and $dq$ are small changes in the momentum and position coordinates, and the wedge product $\wedge$ measures the oriented area of the parallelogram spanned by the two vectors.
For the one-dimensional oscillator, this specializes to $\omega_0=dq\wedge dp$.  We will formalize what this means in \Cref{subsec:math-prelim}, but for now, we will work with the symplectic form $\omega_0$ purely syntactically. 

To accurately simulate the oscillator system, a natural choice is an integrator that preserves the symplectic form. 
Such integrators are known as \emph{symplectic integrators}, and they have been widely studied and used across scientific domains to perform simulations~\cite{donnelly2005symplectic}.  
For example, to simulate the oscillator for many timesteps, we might use a simple symplectic scheme called \emph{symplectic Euler} as shown in~\Cref{fig:tour-semi-euler}. 


The assignments are discretizations of the differential equations with $h>0$ as the step size. The first
assignment approximates $\dot q = p/m$ by moving $q$ by $h\cdot p/m$, and the
second assignment approximates $\dot p = -kq$ analogously.  One execution of the loop body
advances the simulated system by time $h$, so running the loop for $T$
iterations simulates time $Th$.
The step size $h$, the mass $m$, the stiffness $k$, and the number of steps $T$ are \emph{logical variables}. They are fixed parameters that the program reads but never modifies.

Our goal is to prove that this program preserves the symplectic form. To do so,
we first need to understand how a program transforms a differential form.
Intuitively, the symplectic form is a function of small vectors $dp$ and $dq$,
thought of as infinitesimal changes in some direction. For the smooth,
infinitely differentiable programs we consider, each program transforms input
vectors to output vectors, and thus gives a corresponding transformation of the
symplectic form.


\subsection{Verifying Symplecticity in \logic}
We can specify preservation of differential forms as triples in \logic. For symplectic Euler:
\[\{\omega_0\}\,C\,\{\omega_0\}.\]
Here $\omega_0$ is the symplectic form, and the triple says that the program $C$ preserves the oriented area spanned by small changes in position and momentum.

\paragraph*{Proving triples in \logic} To prove the desired triple in \logic, we
first notice that the program in~\Cref{fig:tour-semi-euler} has a $\mathbf{for}$
loop. Intuitively, the \textsc{For} rule in \logic says that if the loop body $C_l$ preserves an assertion $A$, i.e., if $\{A\}\,C_l\,\{A\}$ holds, then a $\mathbf{for}$ loop with loop body $C_l$ also preserves $A$. Thus, we need to show the loop body preserves $\omega_0$.

In the loop body, we start with $\omega_0$ as the desired postcondition and work \emph{backwards} through the assignments. For an assignment $z := e$, similar to Hoare logic, \logic has an assignment rule. The \textsc{Assign} rule computes the precondition by substituting
$e$ for $z$ in the postcondition: if $A$ is an assertion, then
$\{A[e/z]\}\,z := e\,\{A\}$.  


We now walk through this calculation, reading \Cref{fig:tour-semi-euler} from
bottom to top. Starting from the postcondition $\{dq\wedge dp\}$ and the command
$p := p-h\cdot k\cdot q$, \textsc{Assign} substitutes
$p-h\cdot k \cdot q$ for $p$, giving the intermediate assertion
$dq\wedge d(p-h\cdot k\,q)$.  Applying \textsc{Assign} once more to the
position update substitutes $q+h\cdot p/m$ for $q$, yielding
\[
  d(q+h\cdot p/m)\wedge d(p-h\cdot k(q+h\cdot p/m)).\]
  Using standard properties of differential forms, this assertion simplifies to $dq\wedge dp$. The \textsc{Equiv} rule, \logic's analog of the consequence rule, lets us replace the computed precondition with $dq \wedge dp$, the desired precondition. Thus, the symplectic Euler step preserves
$\omega_0$.  The \textsc{For} rule lets us conclude this for the whole program. We present the details of this example in~\Cref{subsec:semi-euler}.
\subsection{Implicit Integrators}
\label{subsec:tour-implicit}
The integrator above was explicit: each new value was computed by a formula in the current state. Many symplectic
integrators used in practice are more complex. Instead of giving an explicit formula for
the new value, they define it as the solution of a \emph{stage equation}
\[
  \vec\xi \;=\; F(\vec\xi, \vec x),
\]
where $\vec\xi$ is the unknown new value and $\vec x$ is the current state.
Because $\vec\xi$ appears on both sides, there is often no closed-form
expression for it; instead, the integrator calls a solver, such as Newton's
method or fixpoint iteration, to compute it. Such integrators are called
\emph{implicit integrators}.

Before we can even reason about a call to such a solver, we have to
consider two semantic questions. First, such an equation may have no solution, or several solutions. Second, even when a unique solution exists, it may not depend smoothly on the
state. Recall that a program acts on a differential form by transforming the
small changes $dq$ and $dp$ through its derivative; if the solution is not
differentiable in the state, this transformation is undefined. To give a semantics to such a statement,  we have to rule out these pathologies.

\logic addresses both issues by introducing a syntactic construct
$\Solve{\vec y}{\vec\xi}{\vec G}$ that models calls to an implicit equation
solver.  We then identify general syntactic conditions under which the equation has a unique solution that depends smoothly on the state.
This allows us to give precise semantics to implicit integrators and to reason
about them soundly.  Our syntactic restriction captures most realistic
integrators. We present the details in \Cref{sec:logic}. 

\section{The Logic \logic}
\label{sec:logic}
\subsection{Mathematical Preliminaries}
\label{subsec:math-prelim}
\begin{figure}
\centering
\begin{tikzpicture}[
    scale=0.7,
    transform shape,
    >={Stealth[round]},
    every node/.style={font=\small},
    vec/.style={->,line width=1.1pt},
]
 
\begin{scope}[shift={(0,0)}]
  \draw[fill=manifold,draw=manifoldedge,line width=1pt]
    plot[smooth cycle,tension=0.85]
    coordinates {(-2.2,0.2) (-1.3,1.7) (0.4,2.0) (1.9,1.2)
                 (2.1,-0.5) (1.0,-1.8) (-0.8,-1.7) (-2.1,-0.9)};
  \node[manifoldedge] at (-1.5,1.45) {$M$};
 
  \coordinate (p) at (-0.3,-0.1);
  \coordinate (pu)  at ($(p)+(1.6,0.0)$);
  \coordinate (pv)  at ($(p)+(0.4,1.4)$);
  \coordinate (puv) at ($(p)+(2.0,1.4)$);
  \fill[paraA,opacity=0.32] (p)--(pu)--(puv)--(pv)--cycle;
  \draw[paraA!70!black,line width=0.7pt] (p)--(pu)--(puv)--(pv)--cycle;
  \draw[vec,vecA] (p)--(pu) node[below right=-2pt]{$q$};
  \draw[vec,vecA] (p)--(pv) node[above left=-3pt]{$p$};
  \fill (p) circle (1.6pt);
  \node[paraA!75!black] at (1.15,0.55) {$\omega_M$};
\end{scope}
 
\begin{scope}[shift={(8.6,0)}]
  \draw[fill=manifold,draw=manifoldedge,line width=1pt]
    plot[smooth cycle,tension=0.85]
    coordinates {(-2.0,-0.2) (-1.6,1.5) (0.2,2.1) (2.0,1.5)
                 (2.3,-0.3) (1.4,-1.7) (-0.4,-2.0) (-1.9,-1.1)};
  \node[manifoldedge] at (1.55,1.5) {$N$};
 
  \coordinate (q) at (-0.1,-0.2);
  \coordinate (qu)  at ($(q)+(1.5,0.5)$);
  \coordinate (qv)  at ($(q)+(-0.3,1.4)$);
  \coordinate (quv) at ($(q)+(1.2,1.9)$);
  \fill[paraB,opacity=0.32] (q)--(qu)--(quv)--(qv)--cycle;
  \draw[paraB!60!black,line width=0.7pt] (q)--(qu)--(quv)--(qv)--cycle;
  \draw[vec,vecB] (q)--(qu);
  \draw[vec,vecB] (q)--(qv);
  \fill (q) circle (1.6pt);
  \node[paraB!70!black] at (0.95,0.75) {$\omega_N$};
\end{scope}
 
\draw[->,line width=1.4pt,maparrow,bend left=20]
      (2.7,1.05) to node[above=2pt,maparrow,font=\normalsize]{$f$} (5.8,1.05);
 
\draw[->,line width=1.4pt,maparrow,bend left=20,densely dashed]
      (5.8,-1.15) to node[below=2pt,maparrow,font=\normalsize]{$f^{*}$} (2.7,-1.15);
 
\node[maparrow,font=\large] at (4.3,-3.0) {$f^{*}\omega_N=\omega_M$};
 
\end{tikzpicture}
\caption{A smooth map $f:M\to N$ between two spaces $M$ and $N$ induces a pullback operation $f^*$ that sends a form $\omega_N$ on $N$ to $f^*\omega_N$.  The map $f$ is symplectic if it preserves the symplectic form, that is, if $f^*\omega_N=\omega_M$.}
\label{fig:pullback}
\end{figure}
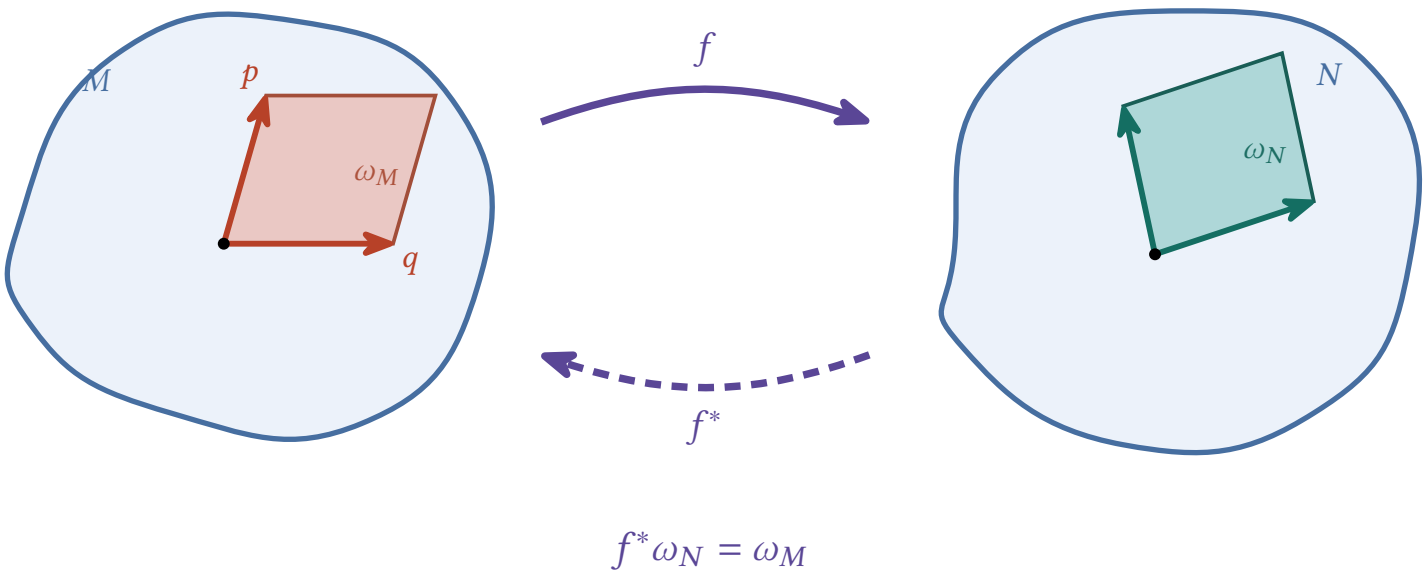
To state geometric properties and manipulate them inside a proof system, we
work with differential forms. This subsection
recalls basic mathematical preliminaries. We point the reader to~\citet{fortney2018visual} for a more comprehensive introduction to differential geometry. We state these definitions for an arbitrary open set
$X\subseteq\R^D$ with coordinates $x^1,\ldots,x^D$.
 
\paragraph{Smooth functions and maps.}
All the programs we work with are \emph{smooth}, that is, infinitely
differentiable. All geometric integrators are also smooth, since the geometric properties of interest are not well-defined for non-smooth functions.   

\begin{definition}[Smooth function and smooth map]
\label{def:smooth}
A function $f:X\to\R$ is \emph{smooth} if all of its partial
derivatives of every order exist and are continuous on $X$.  A map
$F:X\to Y\subseteq\R^E$ is \emph{smooth} if each of its coordinate
functions $F^1,\ldots,F^E:X\to\R$ is smooth.  We write $C^\infty(X)$
for the set of all smooth functions $X\to\R$.
\end{definition}
Next, we define a \emph{total derivative}, which captures the rate of change of a multivariable function. It is a matrix of partial derivatives. 
\begin{definition}[Total derivative]
\label{def:total-deriv}
The \emph{total derivative} of a smooth map $F:X\to\R^E$ is an
$E\times D$  matrix $DF_x$ at each point $x\in X$, whose
$(i,j)$ entry is the partial derivative
$\partial F^i/\partial x^j$ evaluated at $x$.  Here, $F^i$ is the $i$-th
coordinate function of $F$.  
\end{definition}
If $v=(v^1,\ldots,v^D)\in\R^D$ is a
vector, then $v^j$ denotes its $j$-th coordinate, and
$DF_x$ acts on $v$ by matrix multiplication:
\[
  (DF_x\,v)^i=\sum_{j=1}^D\frac{\partial F^i}{\partial x^j}(x)\,v^j .
\]
Thus, $DF_x$ is the linear map that sends an input displacement $v$ to
the first-order displacement of $F$ at $x$ in the direction $v$.
Next, we will develop some machinery for specifying and reasoning about geometry using differential forms.  
\paragraph{Tangent vectors.}
Differential forms are evaluated on vectors.  A \emph{tangent vector at
a point $x\in X$} is simply a vector $v\in\R^D$, which we picture as a
displacement---a possible speed and direction of motion---away from
$x$.

\paragraph{Differential forms.}
Differential forms are mathematical objects that assign a number to infinitesimal displacements at each point.  Thus, they can be integrated over curves, surfaces, and higher-dimensional regions, by accumulating the differential forms assigned to each point. 

Intuitively, differential forms are real-valued functions on some number tangent vectors.
A $1$-form assigns a number to each tangent vector, and a $k$-form assigns a number to each $k$-tuple of tangent vectors. Concretely, one can think of the most basic $2$-form as taking in two vectors and returning the area of the parallelogram they span, with a sign that depends on their orientation. Similarly, the most basic $3$-form takes in three vectors and returns the volume of the parallelepiped they span, again with a sign that depends on their orientation. We write $\Omega^k(X)$ for the set of all $k$-forms on $X$, and $\Omega^{\bullet}(X)$ for the set of all differential forms on $X$.

We now define a 1-form more formally and then show how to construct higher-degree forms. 
To do so, we first introduce the notation $dx^i$, which is a function that returns the $i$-th component of a vector. For instance, $dx^2$ sends the vector $(7,-2,5)$ to its second component, $-2$.
\begin{definition}[Differential 1-form]
A differential 1-form $\alpha$ on $X$ assigns to each point $x\in X$ a
  \emph{linear} function $\alpha_x:\R^D\to\R$ on tangent vectors, i.e.,
  $\alpha_x(v+w)=\alpha_x(v)+\alpha_x(w)$ and $\alpha_x(cv)=c\cdot\alpha_x(v)$
  for all $v,w\in\R^D$ and $c\in\R$. Every 1-form can be written as
  \[
    \alpha=\sum_{i=1}^D f_i\,dx^i
  \]
  for unique smooth coefficient functions $f_i\in C^\infty(X)$.
\end{definition}

\begin{example}[Evaluating a $1$-form]
\label{ex:one-form}
A $1$-form is evaluated on a tangent vector $v$ at the point $x$ by
$\alpha_x(v)=\sum_{i=1}^D f_i(x)\,v^i$.  In particular, each coordinate
$1$-form $dx^i$ reads off the $i$-th component, $(dx^i)_x(v)=v^i$. For instance, consider the
$1$-form $\alpha=z\,dx^1$ on $\R^3$.  At the point $(1,1,4)$,  $z$ will evaluate to $4$, so $\alpha_{(1,1,4)} = 4 \cdot dx^1$. Thus, this form will send the vector
$v=(2,0,1)$ to $\alpha_{(1,1,4)}(v)=4\cdot v^1= 4 \cdot 2 = 8$.
\end{example}

\paragraph{Operations on forms.}
We can build higher-degree forms from simpler ones using basic operations like 
the \emph{wedge product} $\wedge$, which takes a $k$-form and an $\ell$-form and produces a $(k+\ell)$-form. Formally: 
\begin{definition}[Wedge product]
\label{def:wedge}
The \emph{wedge product} is the operation
$\wedge:\Omega^k(X)\times\Omega^\ell(X)\to\Omega^{k+\ell}(X)$, defined
for all degrees $k,\ell$, characterized by the following axioms for all
forms of compatible degrees, scalars $c_1,c_2\in\R$, and smooth functions
$f\in\Omega^0(X)$:
\begin{enumerate}[label=\textup{(W\arabic*)},leftmargin=*]
\item \textup{(Bilinearity)}
  \[
  \begin{aligned}
    (c_1\alpha_1+c_2\alpha_2)\wedge\beta
      &= c_1(\alpha_1\wedge\beta)+c_2(\alpha_2\wedge\beta),\\
    \alpha\wedge(c_1\beta_1+c_2\beta_2)
      &= c_1(\alpha\wedge\beta_1)+c_2(\alpha\wedge\beta_2).
  \end{aligned}
  \]
\item \textup{(Associativity)}
  $(\alpha\wedge\beta)\wedge\gamma=\alpha\wedge(\beta\wedge\gamma)$.
\item \textup{(Graded anticommutativity)}
  $\alpha\wedge\beta=(-1)^{k\ell}\,\beta\wedge\alpha$ for
  $\alpha\in\Omega^k(X)$ and $\beta\in\Omega^\ell(X)$.
\item \textup{(Scalars)} $f\wedge\alpha=f\,\alpha$, the form $\alpha$
  with each coefficient function multiplied by $f$.
\end{enumerate}
\end{definition}
A simple consequence of these axioms is that the wedge of a $1$-form with itself always vanishes.
\begin{example}[Self-wedge vanishes]
\label{lem:self-wedge}
For every $1$-form $\alpha$ on $X$, $\alpha\wedge\alpha=0$. To understand why, we can use the graded anticommutativity property (W3) of the wedge product.
With $k=\ell=1$ it gives
$\alpha\wedge\alpha=(-1)^{1\cdot1}\,\alpha\wedge\alpha=-\,\alpha\wedge\alpha$.
Adding $\alpha\wedge\alpha$ to both sides yields $2\,\alpha\wedge\alpha=0$,
hence $\alpha\wedge\alpha=0$.
\end{example}

In general, taking the wedge of two 1-forms yields a 2-form. 
Below, we show how to construct a $2$-form from two $1$-forms, and then evaluate it.
\begin{example}[Constructing and evaluating a $2$-form]
\label{ex:two-form}
We \emph{construct} a $2$-form by wedging two $1$-forms.  For instance, consider the $1$-forms $\eta=dx^1+2\,dx^2$ and $\theta=3\,dx^1+dx^2$ on $\mathbb{R}^3$. We can simplify $ \eta\wedge\theta$ as follows:
\begin{align*}
  \eta\wedge\theta
  &= (dx^1+2\,dx^2)\wedge(3\,dx^1+dx^2) \\
  &= 3\,(dx^1\wedge dx^1) + dx^1\wedge dx^2 + 6\,(dx^2\wedge dx^1) + 2\,(dx^2\wedge dx^2)
     && \text{(bilinearity, W1)} \\
  &= dx^1\wedge dx^2 + 6\,(dx^2\wedge dx^1)
     && \text{(\Cref{lem:self-wedge})} \\
  &= dx^1\wedge dx^2 + 6\,(-\,dx^1\wedge dx^2)
     && \text{(anticommutativity, W3)} \\
  &= dx^1\wedge dx^2 - 6\,dx^1\wedge dx^2
   = -5\,dx^1\wedge dx^2 .
\end{align*}
Now, we evaluate $-5\,dx^1\wedge dx^2$ on a pair of vectors $u,v$. To evaluate a $2$-form $\alpha \wedge \beta$ on a pair of vectors $u,v$, at a point $z$ the formula is given by: 
\[
(\alpha \wedge \beta)_z(u,v) = \alpha_z(u) \cdot \beta_z(v) -  \alpha_z(v) \cdot \beta_z(u).
\]
Specializing this to $-5\,dx^1\wedge dx^2$:
\[
  (-5\,dx^1\wedge dx^2)_z(u,v)
  =-5\,(dx^1)_z(u)\,(dx^2)_z(v)-(-5\,(dx^1)_z(v))\,(dx^2)_z(u).
\]
For the
1-forms $dx^1$ and $dx^2$, which read off the first and second
components ($dx^1(u)=u^1$, $dx^2(u)=u^2$):
\[
  (-5\,dx^1\wedge dx^2)(u,v)=-5\cdot u^1v^2 + 5 \cdot u^2v^1.
\]
For $u=(2,1,0)$ and $v=(0,3,0)$ we get
\[
(-5\,dx^1\wedge dx^2)(u,v)=(-5\cdot 2 \cdot 3 + 5 \cdot 1 \cdot 0) = -5\cdot 6=-30 .
\]  
\end{example}

Having seen how to wedge $1$-forms together, we can now formally define a
general $k$-form. It is a sum of wedge products of $1$-forms, with smooth functions as coefficients.

\begin{definition}[Differential $k$-form]
\label{def:form}
For $k\ge1$, a \emph{differential $k$-form} on $X$ is a sum of coordinate
wedge products weighted by smooth functions,
\[
  \alpha=\sum_{i_1<\cdots<i_k} f_{i_1\cdots i_k}\,
         dx^{i_1}\wedge\cdots\wedge dx^{i_k},
  \qquad f_{i_1\cdots i_k}\in C^\infty(X).
\]
\end{definition}

At each point $x$, it takes in $k$ tangent vectors and returns a number,
linearly in each tangent vector.  A $0$-form has no vector arguments, so it is just a
smooth function, $\Omega^0(X)=C^\infty(X)$.
A simple example of a $k$-form is the \emph{volume form}. \begin{example}[Volume form]
  \label{ex:vol}
The standard volume form is
\[
  \mathrm{vol}
  \triangleq dx^1\wedge\cdots\wedge dx^D\in\Omega^D(X).
\]
It is constructed by wedging $D$ one-forms $dx^i$. It measures the volume of the parallelepiped spanned by $D$ vectors.
\end{example}
Another operation that is used to build more complex differential forms is the \emph{exterior derivative}. It generalizes the total derivative we saw in~\Cref{def:total-deriv}.  The exterior derivative $d$ takes a $k$-form and produces a $(k+1)$-form. 
\begin{definition}[Exterior derivative]
The \emph{exterior derivative} is the family of maps
$d:\Omega^k(X)\to\Omega^{k+1}(X)$, defined for all $k$, characterized
by the following axioms for all forms $\alpha,\beta$:
\begin{enumerate}[label=\textup{(D\arabic*)},leftmargin=*]
\item \textup{(Total derivative)} on a $0$-form $f$, which is just a
  smooth function $f:X\to\R$, $df$ is the $1$-form corresponding to the
  total derivative of $f$.  Since $Df_x$ is a $1\times D$
  matrix, it acts on one tangent vector and returns a scalar:
  \[
    df_x(v)=Df_x\,v
    =\sum_{i=1}^D\frac{\partial f}{\partial x^i}(x)\,v^i .
  \]
  Equivalently,
  $df=\sum_{i=1}^D(\partial f/\partial x^i)\,dx^i$.  Here $dx^i$ is the
  differential of the coordinate function $x^i$; when evaluated on $v$, it gives
  $(dx^i)_x(v)=v^i$.
\item \textup{(Linearity)} $d(\alpha+\beta)=d\alpha+d\beta$.
\item \textup{(Graded Leibniz rule)}
  $d(\alpha\wedge\beta)=d\alpha\wedge\beta+(-1)^k\,\alpha\wedge d\beta$
  for $\alpha\in\Omega^k(X)$.
\item \textup{(Nilpotence)} $d(d\alpha)=0$ for every form $\alpha$.
\end{enumerate}
\end{definition}

Finally, we define an operation called a \emph{pullback}. As illustrated in~\Cref{fig:pullback}, a function $f$ induces an operation taking forms on the target space to forms on the source space, by tracing back along $f$. The pullback formalizes this operation:
\begin{definition}[Pullback]
\label{def:pullback}
For smooth $F:X\to Y$ and $\beta\in\Omega^k(Y)$, the
\emph{pullback} $F^*\beta\in\Omega^k(X)$ is
\[
  (F^*\beta)_x(v_1,\ldots,v_k)
  =\beta_{F(x)}(DF_x v_1,\ldots,DF_x v_k).
\]
\end{definition}
We remark that the pullback always exists for smooth maps. 
If $f:X\to X$ is the denotation of an integrator, it is symplectic precisely when
\(
  f^*\omega_0=\omega_0.
\)
Now, we are ready to define \logic formally.  
\subsection{The Programming Model}
\label{subsec:prog-model}
\begin{figure}[t]
\centering
\[
\begin{array}{r@{\quad}r@{}c@{}l}
\text{Logical variables} & \ell &{}\;\in\;{}& \mathrm{LVar} \\[3pt]
\text{Contexts} & \Delta &{}\;::=\;{}& \emptyset \;\mid\; \Delta,\,\ell{:}\R \;\mid\; \Delta,\,\ell{:}\N \\[3pt]
\text{Expressions} & e &{}\;::=\;{}& x \;\mid\; \ell \;\mid\; c \;\mid\; f(e_{1},\dots,e_{m}) \\[3pt]
\text{Commands}    & C &{}\;::=\;{}& \Skip \;\mid\; \vec x := \vec e
        \;\mid\; C_{1};\,C_{2} \;\mid\;{} \For{T}\,C
\end{array}
\]
\caption{Syntax of logical variables, contexts, expressions, and commands.}
\label{fig:syntax}
\end{figure}
We work with a simple imperative programming language, displayed in \Cref{fig:syntax}. We restrict the grammar so that programs are smooth, ensuring operations like pullback are well-defined. In practice, geometric integrators are smooth, so this restriction does not limit the class of integrators we can verify.
Expressions are built from program variables, logical variables, and real constants by applying primitive operations $f$ drawn from a fixed set
of \emph{smooth primitives} like arithmetic operations, $\sin$,
$\exp$, etc. Variables hold scalar quantities, but for convenience, we will often use the notation $\vec x$ to refer to tuples of variables. We assume all arithmetic is ideal, i.e., we do not consider floating-point arithmetic. 
This is common in numerical analysis of integrators~\cite{hairer2006geometric} as geometric properties typically do not hold under floating-point arithmetic.   

\paragraph{Logical variables.}
Besides program variables, programs may mention \emph{logical variables} $\ell$, drawn from a set $\mathrm{LVar}$ that is disjoint from the set of program variables. Logical variables model parameters of the system, such as the step size $h$, physical constants like the mass $m$, or the number of steps $T$. A program can read a logical variable but never modify it. Each logical variable has a sort, either $\R$ or $\N$. A \emph{context} $\Delta$ is a finite list of logical variables together with their sorts. Every context declares the step size $h{:}\R$, which plays a special role for implicit solvers (\Cref{subsec:solve}). An expression or command is \emph{well formed} in $\Delta$ if every free logical variable it mentions is declared in $\Delta$.

\paragraph{Commands.}
The $\Skip$ command does nothing. The assignment $\vec x := \vec e$ is a simultaneous assignment whose left-hand side $\vec x=(x_{1},\dots,x_{m})$ is a tuple of program variables and whose right-hand side $\vec e=(e_{1},\dots,e_{m})$ is a tuple of expressions; the new value of $x_{j}$ is $e_{j}$ for each $j$.
The sequencing operation $C_1; C_2$ runs $C_1$ and then $C_2$. The bounded loop $\For{T}\,C$ runs $C$ for $T$ iterations, where the bound $T$ is a logical variable of sort $\N$. The loop binds the loop counter $i$, a logical variable of sort $\N$ that the body $C$ may read. We exclude branching and non-terminating loops to ensure all programs are smooth. 

\subsection{Denotational Semantics}
\label{subsec:semantics}
Programs run on the state space $\R^{D}$; we assume a fixed set of $D$ program
variables to denoting the coordinates of $\R^{D}$.
We use $\sigma\in\R^{D}$ to denote a state and $\sigma(x)$ for the value of
the variable $x$ at $\sigma$. 

Logical variables are interpreted by a \emph{valuation} $\nu$ of a context $\Delta$, which maps each logical variable declared in $\Delta$ to a value of its sort. Expressions, commands, and assertions are interpreted relative to a valuation, which we write as a subscript.

\paragraph{Expressions.}
For a valuation $\nu$, an expression denotes a smooth function $\sem{e}_\nu\colon\R^{D}\to\R$,
defined inductively:
\begin{gather*}
  \sem{x}_\nu(\sigma)=\sigma(x),\qquad
  \sem{\ell}_\nu(\sigma)=\nu(\ell),\qquad
  \sem{c}_\nu(\sigma)=c,\\
  \sem{f(e_{1},\dots,e_{m})}_\nu(\sigma)
    =\sem{f}\bigl(\sem{e_{1}}_\nu(\sigma),\dots,\sem{e_{m}}_\nu(\sigma)\bigr).
\end{gather*}
For a fixed valuation, $\sem{e}_\nu$ is a function of the state, and logical
variables and $c$ denote constants. Smoothness and derivatives are always
defined with respect to the state $\sigma$.

\paragraph{Commands.}
For a valuation $\nu$, a command denotes a smooth state transformer
$\sem{C}_\nu\colon\R^{D}\to\R^{D}$. The denotational semantics of every command
 is entirely standard.
Let
$\sigma[\vec x\leftarrow\vec v]$ denote the state obtained from $\sigma$
by simultaneously overwriting each $x_{j}$ with value $v_{j} \in \R$ and leaving
every other coordinate unchanged. Then, the semantics is given by
\begin{align*}
  \sem{\Skip}_\nu(\sigma) &= \sigma, \\
  \sem{\vec x := \vec e}_\nu(\sigma)
    &= \sigma\bigl[\vec x \leftarrow \sem{\vec e}_\nu(\sigma)\bigr], \\
  \sem{C_{1};\,C_{2}}_\nu(\sigma)
    &= \sem{C_{2}}_\nu\bigl(\sem{C_{1}}_\nu(\sigma)\bigr), \\
  \sem{\For{T}\,C}_\nu(\sigma)
    &= \bigl(\sem{C}_{\nu[i\mapsto n-1]}\circ\dots\circ\sem{C}_{\nu[i\mapsto 1]}\circ\sem{C}_{\nu[i\mapsto 0]}\bigr)(\sigma),
    \qquad n=\nu(T).
\end{align*}
The bounded loop is thus the sequential composition of $n$ copies of
the body, where the counter $i$ takes the values $0,1,\dots, n-1$ in turn. If $n=0$, the loop denotes the identity.

We state definitions and theorems with an explicit context and valuation. In examples and case studies, we leave both implicit.

\subsection{The Program Logic \logic}
\label{subsec:logic}
We now develop the logic \logic, which tracks how programs manipulate
differential forms. 
\paragraph{Assertions.}
Assertions are built inductively via the grammar
\[
  A \;::=\; e \;\mid\; dA \;\mid\; A_{1}+A_{2} \;\mid\; A_{1}\wedge A_{2},
\]
where $e$ is an expression from \Cref{fig:syntax}. Assertions may mention program and logical variables.

\paragraph{Semantics.}
For a valuation $\nu$, an assertion denotes a differential form on $\R^{D}$, $\sem{A}_\nu\in
\Omega^{\bullet}(\R^{D})$, defined inductively:
\begin{align*}
  \sem{A_{1}+A_{2}}_\nu &\triangleq \sem{A_{1}}_\nu+\sem{A_{2}}_\nu, \quad A_1, A_2 \text{ have the same degree }\\
  \sem{dA}_\nu &\triangleq d\,\sem{A}_\nu, \qquad
  \sem{A_{1}\wedge A_{2}}_\nu &\triangleq \sem{A_{1}}_\nu\wedge\sem{A_{2}}_\nu.
\end{align*}
 An atom $e$ denotes the smooth function $\sem{e}_\nu$ of \Cref{subsec:semantics}, which is a $0$-form. 
 The assertion $dA$ is interpreted as the exterior derivative of $A$, and $A_{1}+A_{2}$ and $A_{1}\wedge A_{2}$ are similarly interpreted as the sum and wedge of $A_{1}$ and $A_{2}$.

\begin{example}[Example assertions]
\label{ex:assertions}
The assertion $\sum_{j=1}^{n} dq_{j}\wedge dp_{j}$ denotes the 
canonical symplectic form $\omega_{0}$. Here, $dp_j$ is the $1$-form obtained by taking the exterior derivative of $p_j$. It reads off the coordinate $p_j$, and $dq_j$ is the $1$-form that reads off $q_j$. Wedging them together gives a $2$-form that measures oriented area in the $q_j$-$p_j$ plane, and summing over $j$ gives the symplectic form $\omega_0$.

As a more substantial example, the assertion
$e^{i\lambda}(dq\wedge dp)$, 
where $\lambda$ is a logical variable and $i$ is a loop counter, denotes
the symplectic form rescaled by an exponential factor. Each value of $i$ gives a
different differential form. This geometric quantity can model the steady energy
dissipation of a system (\Cref{subsec:conformal}). 

Another example assertion is the volume form we saw earlier in \Cref{ex:vol}. In our syntax, this can be expressed as \(dx^1\wedge\cdots\wedge dx^D\). In \Cref{subsec:boris}, we will verify a volume-preserving integrator.

\end{example}

\paragraph{Validity.}
A triple $\{A\}\,C\,\{B\}$ is valid if the pullback of the postcondition $B$
along the program $C$ equals the precondition $A$. The denotations of $C$, $A$, and $B$ depend on the valuation, so validity is quantified over all valuations. In \Cref{subsec:solve}, we will see that adding calls to implicit solvers makes programs smooth only on certain regions, so our definition of validity only holds for regions on which the command $C$ is smooth. 
\begin{definition}[Validity]
\label{def:validity} Let $\nu$ be a valuation of $\Delta$. The \logic triple
$\{A\}\,C\,\{B\}$ is \emph{valid at $\nu$}, written $\nu\models\{A\}\,C\,\{B\}$,
if for every state $\sigma\in\R^{D}$ such that $\sem{C}_\nu$ is smooth
\[
\bigl(\sem{C}_\nu^{*}\,\sem{B}_\nu\bigr)_{\sigma} \;=\; \bigl(\sem{A}_\nu\bigr)_{\sigma}.
\]
The triple is \emph{valid in $\Delta$}, written $\Delta\models\{A\}\,C\,\{B\}$, if $\nu\models\{A\}\,C\,\{B\}$ for every valuation $\nu$ of $\Delta$.
\end{definition}
The pullback $\sem{C}_\nu^*\sem{B}_\nu$ gives a differential form  that describes how $B$ is transformed by $C$.  The validity condition says that this differential form must equal the differential form $A$ at every state $\sigma$.
Next, we walk through the proof rules of \logic, which are presented in \Cref{fig:rules}.
We use $\mathrm{fv}(A)$ to denote the set of program variables that occur in an assertion $A$, and $\mathrm{mod}(C)$ for the set of program variables that a command $C$ assigns to.
\begin{figure}[t]
\centering
\begin{mathpar}
\inferrule[\textsc{Skip}]{\ }{
 \{A\}\,\Skip\,\{A\}
}
\and
\inferrule[\textsc{Assign}]{\ }{
 \{A[\vec e/\vec x]\}\,\;\vec x := \vec e\;\,\{A\}
}
\and
\inferrule[\textsc{Seq}]{
 \{P\}\,C_{1}\,\{Q\} \\
  \{Q\}\,C_{2}\,\{R\}
}{
  \{P\}\,C_{1};\,C_{2}\,\{R\}
}
\and
\inferrule[\textsc{For}]{
\Delta,\,i{:}\N\vdash\{A\}\,C\,\{A[(i+1)/i]\}
}{
  \Delta\vdash\{A[0/i]\}\,\For{T}\,C\,\{A[T/i]\}
}
\and
\inferrule[\textsc{Equiv}]{
 A \equiv A' \and \{A\}\,C\,\{B\} \and B \equiv B' 
}{
 \{A'\}\,C\,\{B'\}
}
\and
\inferrule[\textsc{Sum}]{
  \{A_{j}\}\,C\,\{B_{j}\}\quad(j=1,2)
}{
  \{A_{1}{+}A_{2}\}\,C\,\{B_{1}{+}B_{2}\}
}
\and
\inferrule[\textsc{Wedge}]{
  \{A_{j}\}\,C\,\{B_{j}\}\quad(j=1,2)
}{
  \{A_{1}{\wedge}A_{2}\}\,C\,\{B_{1}{\wedge}B_{2}\}
}
\and
\inferrule[\textsc{Ext}]{
  \{A\}\,C\,\{B\}
}{
  \{dA\}\,C\,\{dB\}
}
\and
\inferrule[\textsc{Const}]{
  \mathrm{fv}(A)\cap\mathrm{mod}(C)=\emptyset
}{
 \{A\}\,C\,\{A\}
}
\end{mathpar}
\caption{Proof rules of \logic.}
\label{fig:rules}
\end{figure}

\paragraph{Program-statement rules.}
As usual, we have one rule for each program form.
The rule \textsc{Skip} is trivial since $\Skip$ leaves every assertion unchanged.
The rule \textsc{Assign} derives a valid precondition by simultaneous syntactic substitution. For a simultaneous assignment $\vec x := \vec e$ and postcondition $A$, the precondition is $A[\vec e/\vec x]$, i.e.,\ $A$ with each assigned variable replaced by its right-hand expression. 
The rule \textsc{Seq} composes triples; if $\{P\}\,C_{1}\,\{Q\}$ and $\{Q\}\,C_{2}\,\{R\}$ then $\{P\}\,C_{1};C_{2}\,\{R\}$, enabling modular reasoning about sequential composition.
Finally,
the rule \textsc{For} is an inductive rule for bounded loops.  The
loop counter $i$ is a logical variable, so the precondition and postcondition may depend on it.  The rule says that if the body $C$ transforms
$A$ into $A[(i+1)/i]$, then the loop transforms
$A[0/i]$ into $A[T/i]$. Thus, $A$ serves as a loop invariant, and the rule is a form of induction on $i$.

\paragraph{Structural rules.}
Our logic includes structural rules, which apply to any form of program.
The rule \textsc{Equiv} allows replacing assertions with equivalent ones.  We write $A\equiv A'$ if $\sem{A}_\nu=\sem{A'}_\nu$ as differential forms for every valuation $\nu$ of $\Delta$, where both sides are defined on the same set of states. This is analogous to the standard rule of consequence in Hoare logic, but it is an equivalence rather than an implication. \textsc{Equiv} allows us to simplify the syntactically computed form, then check if it is equal to the desired precondition. 
The rules \textsc{Sum} and \textsc{Wedge} exploit the algebraic structure of assertions. They allow modular reasoning on linear combinations and wedge products:
from $\{A_{j}\}\,C\,\{B_{j}\}$ for $j=1,2$ we derive
$\{A_{1}+A_{2}\}\,C\,\{B_{1}+B_{2}\}$ and $\{A_{1}\wedge A_{2}\}\,C\,\{B_{1}\wedge B_{2}\}$. The \textsc{Ext} rule allows adding the exterior derivative to assertions: if $\{A\}\,C\,\{B\}$ then $\{dA\}\,C\,\{dB\}$.
Finally, 
 \textsc{Const} (constancy) captures the fact that a command $C$ preserves any assertion $A$ whose free variables are disjoint from the variables $C$ may modify:
if $\mathrm{fv}(A)\cap\mathrm{mod}(C)=\emptyset$ then $\{A\}\,C\,\{A\}$.

\paragraph{Soundness.}
The proof rules of \Cref{fig:rules} are sound with respect to the
semantic notion of validity in \Cref{def:validity}. We write $\Delta\vdash\{A\}\,C\,\{B\}$ when $\{A\}\,C\,\{B\}$ is derivable in \logic in the context $\Delta$.
\begin{restatable}[Soundness of \logic]{theorem}{thmexactsound}
\label{thm:exact-sound}
Every Hoare triple derivable from the rules of \Cref{fig:rules} is
valid, that is, if  
$\Delta\vdash\{A\}\,C\,\{B\}$, then $\Delta\models\{A\}\,C\,\{B\}$.
\end{restatable}
The proof is given in \appref{app:soundness}.

\paragraph{Weakest preconditions and completeness.}
Unlike in standard Hoare logic, a valid triple $\{A\}\,C\,\{B\}$ has a unique precondition. By \Cref{def:validity}, $\sem{A}_\nu$ must equal the pullback $\sem{C}_\nu^*\sem{B}_\nu$, so every valid precondition is equivalent to it. For loop-free commands, \textsc{Assign} and \textsc{Seq} compute this precondition syntactically, which gives a Dijkstra-style weakest-precondition transformer:
\[
  \mathrm{wp}(\Skip,B)=B,\qquad
  \mathrm{wp}(\vec x:=\vec e,B)=B[\vec e/\vec x],\qquad
  \mathrm{wp}(C_1;C_2,B)=\mathrm{wp}(C_1,\mathrm{wp}(C_2,B)).
\]
Consequently, \logic is complete for loop-free commands. If $\Delta\models\{A\}\,C\,\{B\}$, then $A\equiv\mathrm{wp}(C,B)$, so we derive $\{\mathrm{wp}(C,B)\}\,C\,\{B\}$ with \textsc{Assign} and \textsc{Seq}, and conclude $\Delta\vdash\{A\}\,C\,\{B\}$ with \textsc{Equiv}.
Conversely, if 
$A\not\equiv\mathrm{wp}(C,B)$, then we can conclude that $A$ is \emph{not} a
valid pre-condition for the judgment: this property can be used to detect
errors, for instance by showing that a given differential form is not preserved.

\subsection{Calls to Implicit Solvers}
\label{subsec:solve}
The expressions and commands of \Cref{subsec:prog-model} are all explicit, and can be computed using the current program state.  Many integrators, 
however, advance the state by solving an implicit \emph{stage
equation} at every timestep, for which there may not be an explicit solution in terms of the current program state. The next state of the integrator is a solution to an equation like $x = f(x)$, which is typically solved by a variety of algorithms, like Newton's method. 
To reason about such integrators, we extend the
expression grammar of \Cref{fig:syntax} with a new primitive, the
\emph{implicit solver}.
\[
e \;::= \dots \mid \; \Solve{\vec y}{\vec\xi}{\vec G}
\]
The expression $\Solve{\vec y}{\vec\xi}{\vec G}$ models a call to an
uninterpreted black-box solver. Intuitively, it returns a vector $\vec\xi$ of $m$ values that solves the implicit equation
\[
  \vec\xi \;=\; \vec y \;+\; h\,\vec G(\vec\xi).
\]
This syntactic form of implicit equations captures most implicit integrators, while still allowing us to give a precise semantics.
The \emph{unknown} $\vec\xi$ is a
fresh name, bound by $\mu\vec\xi$, for the vector of $m$ values being
solved for.  The \emph{anchor} $\vec y$ is a tuple of $m$
variables whose current values are the starting point of the step.  The
\emph{kernel} $\vec G$ is an expression that may mention
$\vec\xi$, program variables and logical variables. 
More formally, for a valuation $\nu$, the kernel denotes a smooth map
\[
  \sem{\vec G}_\nu\;\colon\;\R^{m}\times\R^{D}\;\longrightarrow\;\R^{m}.
\]
  For a state $\sigma$ and a step size $h\in\R$, a solution of
the solve expression at $\sigma$ is a vector $\vec z\in\R^{m}$
satisfying the \emph{stage equation}
\begin{equation}\label{eq:fixpt}
  \vec z \;=\; ({\sigma(y_1)}_\nu,\dots,\sigma({y_m})_\nu) \;+\; h  \cdot\sem{\vec G}_\nu(\vec z,\sigma).
\end{equation}

 Because
$\vec z$ appears on both sides, Equation \eqref{eq:fixpt} may not have a solution. For the semantics to be well-defined, we need
the equation to have, at every state of interest, a unique solution
depending smoothly on the program state $\sigma$.  Our syntactic restriction combined with the following Regularity assumption guarantees a unique solution exists and is smooth.

\begin{assumption}[Regularity]
\label{ass:reg}
For every valuation $\nu$, every kernel $\vec G$ appearing in a $\solve$ expression denotes a map $\sem{\vec G}_\nu$ that is smooth on
all of $\R^{m}\times\R^{D}$.
\end{assumption}
This assumption is satisfied by all the integrators we consider in this paper, and it is satisfied by most integrators in practice.
Under the Regularity assumption, we prove that for any compact set of initial states there exists
a range of step sizes $h$ for which the $\solve$ expression has a
unique smooth solution map.
\begin{restatable}[Smooth implicit solve]{theorem}{thmift}
\label{thm:ift}
Fix a valuation $\nu$. By the Regularity assumption, $\sem{\vec G}_\nu$ is smooth on $\R^{m}\times\R^{D}$.
Let $K\subseteq\R^{D}$ be a compact set of states. Then there exist an open interval $U_K\ni0$,
an open neighborhood $V_K\supseteq K$, and a smooth map
$\varphi_{\vec G}\colon V_K\times U_K\to\R^{m}$ such that, for every
$(\sigma,h)\in V_K\times U_K$, $\varphi_{\vec G}(\sigma,h)$ is the unique
solution of the stage equation~\eqref{eq:fixpt} in a neighborhood of
the anchor value $(\sigma(y_1),\dots,\sigma(y_m))$, and $\varphi_{\vec G}(\sigma,h)$ tends to the anchor value as
$h\to0$, uniformly for $\sigma\in K$.  In particular, for each fixed
$h\in U_K$ the solution map $\varphi_{\vec G}(\cdot,h)$ is smooth on the open
neighborhood $V_K\supseteq K$.
\end{restatable}
This theorem says that so long as \Cref{ass:reg} holds, for any compact set $K$ of states there exists a range of step sizes $h$ for which we can find a unique smooth solution to the stage equation for each state in $K$. 

\paragraph{Semantics.}
For a valuation $\nu$ the implicit-solver expression has the denotation
\[
  \sem{\Solve{\vec y}{\vec\xi}{\vec G}}_\nu(\sigma) \;=\; \varphi_{\vec G}(\sigma,\nu(h)),
\]
where $\varphi_{\vec G}$ is the solution map constructed by \Cref{thm:ift} for any compact set $K$ with $\sigma\in V_K$ and $\nu(h)\in U_K$.
Using this, we can show that programs are smooth on a neighborhood of any compact set of initial states:
\begin{restatable}[Smooth denotation on compact sets]{theorem}{thmsmoothdenot}
\label{thm:smooth-denot}
Under the Regularity assumption (\Cref{ass:reg}), for every command $C$, every valuation $\nu$,
and every compact set of states $K_{0}\subseteq\R^{D}$, there exist an open
neighborhood $\widetilde K\supseteq K_{0}$ and an open interval $U$ around
$0$ such that $\sem{C}_{\nu[h\mapsto h']}$ is defined on $\widetilde K$ for every $h'\in U$, and the map $(\sigma,h')\mapsto\sem{C}_{\nu[h\mapsto h']}(\sigma)$ is smooth on
$\widetilde K\times U$. In particular, for each $h'\in U$,
$\sem{C}_{\nu[h\mapsto h']}\colon\widetilde K\to\R^{D}$ is smooth.  
\end{restatable}
The proof is by structural induction on commands and expressions, applying \Cref{thm:ift} for the $\mathsf{solve}$ case. 
 This smoothness result holds for compact sets of states. In particular, if a program starts from a compact set $K$, there exists a step size $h$ such that the full program is smooth, even if the outputs are no longer in the same compact set.  This suffices for our purposes since simulations start from a bounded set of initial conditions. 
 Thus, we can define the pullback along programs with implicit solvers.
\paragraph{Reasoning about implicit solvers.}
The rule \textsc{Assign} treats an implicit assignment in the same way
as an explicit one: it substitutes the value written into $\vec x$
back into the postcondition.  For the
implicit assignment $\vec x := \Solve{\vec y}{\vec\xi}{\vec G}$ we will substitute 
the syntactic form $\Solve{\vec y}{\vec\xi}{\vec G}$.  So from a postcondition $A$, the rule
produces the precondition $A[\Solve{\vec y}{\vec\xi}{\vec G}/\vec x]$: each assigned
variable $x_{i}$ is replaced by the corresponding component of
$\Solve{\vec y}{\vec\xi}{\vec G}$.

However, $\Solve{\vec y}{\vec\xi}{\vec G}$ has \emph{no closed form}, so the
precondition $A[\Solve{\vec y}{\vec\xi}{\vec G}/\vec x]$ mentions a function we
cannot simplify.
 In practice, most assertions mention differentials of the assigned variables.
 Therefore, when we apply the \textsc{Assign} rule, the differential $dx_{i}$
 becomes $d(\Solve{\vec y}{\vec\xi}{\vec G})$, so we never need $\varphi_{\vec
 G}$ itself---only its exterior derivative. While $\varphi_{\vec G}$ often
 has no closed form, its derivative $d\varphi_{\vec G}$ can often be computed by
 implicit differentiation.
\begin{example}
\label{ex:imp-diff}
We illustrate implicit differentiation
on $\Solve{y}{\xi}{G}$ with the scalar kernel $G=-k\,\xi$ for a constant $k$,
so that $\sem{G}_\nu(z,\sigma)=-kz$. Write $\varphi$ for the solution map
$\varphi_{G}(\cdot,h)$. By \eqref{eq:fixpt},
$\varphi(\sigma) = \sigma(y) + h\,(-k\,\varphi(\sigma))$ at every state $\sigma$, 
so as functions of the state, $\varphi = y - hk\,\varphi$.
Applying $d$ to both sides and solving for $d\varphi$ gives
\[
  d\varphi = dy - hk\,d\varphi
  \quad\Longrightarrow\quad
  (1+hk)\,d\varphi = dy
  \quad\Longrightarrow\quad
  d\varphi = \frac{1}{1+hk}\,dy .
\]

So we obtain an expression for the $1$-form $d\phi$ without $\mathsf{solve}$.
\end{example}

The same recipe
works for a general kernel $\vec G$. Applying $d$, collecting the
$d\varphi_{\vec G}$ terms, and inverting the matrix
$I - h\,\partial_{\vec z}\sem{\vec G}_\nu$
yields $d\varphi_{\vec G}$ in closed form. Thus, we can compute and simplify
the precondition $A[\Solve{\vec y}{\vec\xi}{\vec G}/\vec x]$ whenever the
assigned variables appear in $A$ only under differentials, which covers
many assertions. 
\section{Case Studies}
\label{sec:examples}
\subsection{Symplectic Euler Integrator}
\label{subsec:semi-euler}
As a warm-up, our first case study is the symplectic Euler integrator
for the harmonic oscillator, which we saw in 
\Cref{sec:over} (\Cref{fig:tour-semi-euler}). Working backwards from
$\omega_0=dq\wedge dp$ through the two explicit assignments
$C_{\mathrm{se}}\equiv(q:=q+h\,p/m);(p:=p-h\,k\,q)$, \textsc{Assign} yields the precondition $d(q+h\,p/m)\wedge d(p-h\,k(q+h\,p/m))$. The exterior derivative axioms (D1, D2) give
\[
  d(q+h\,p/m)=dq+\tfrac{h}{m}\,dp,
  \qquad
  d(p-h\,k(q+h\,p/m))=-h k\,dq+(1-c)\,dp ,
\]
where $c=h^2k/m$. We then simplify the precondition $A_{\mathrm{se}}=\bigl(dq+\tfrac{h}{m}\,dp\bigr)\wedge\bigl(-hk\,dq+(1-c)\,dp\bigr)$, with the wedge axioms:
\begin{align*}
  A_{\mathrm{se}}
  &= -hk\,dq\wedge dq+(1-c)\,dq\wedge dp -c\,dp\wedge dq+\tfrac{h}{m}(1-c)\,dp\wedge dp
     && \text{(bilinearity, W1)} \\
  &= (1-c)\,dq\wedge dp-c\,dp\wedge dq
     && \text{(\Cref{lem:self-wedge})} \\
  &= (1-c)\,dq\wedge dp+c\,dq\wedge dp
     && \text{(anticommutativity, W3)} \\
  &= dq\wedge dp .
\end{align*}
By \textsc{Equiv}, the precondition is $\omega_0$, so
$\vdash\{\omega_0\}\,C_{\mathrm{se}}\,\{\omega_0\}$.  To verify a full
simulation with a $\mathbf{for}$ loop, we take the constant loop
invariant $A(i)\equiv\omega_0$; the \textsc{For} rule then lifts the
one-step judgment to
\[
  \vdash \{\omega_0\}\,\For{T}\,C_{\mathrm{se}}\,\{\omega_0\},
\]
so the integrator is symplectic.

\subsection{Implicit Midpoint Integrator}
\label{subsec:implicit-midpoint}
We next consider a symplectic integrator whose update is not given by 
a direct formula, but instead requires solving an implicit equation. The \emph{implicit midpoint method} takes one step by
evaluating a point halfway between the old state and the new
state, so one step depends on the new state, which is what we
are trying to compute.  Thus, a midpoint step is expressed as an implicit equation.


\subsubsection*{The pendulum.}
As a concrete instance, we take a one-dimensional pendulum with displacement $q$, momentum $p$, and Hamiltonian:
\[
  H(q,p)=\frac12 p^2-\cos q .
\]
The differential equations describing the motion of such a pendulum are
\[
  \dot q=p,
  \qquad
  \dot p=-\sin q.
\]
The position changes with the momentum, and the momentum changes with the sine of the position.   The state space is $\R^2$ with coordinates $q,p$, 
and the canonical symplectic form is $\omega_0=dq\wedge dp$.  For this
Hamiltonian, the midpoint equations for the next state $\xi=(\xi_q,\xi_p)$ are
\begin{equation}
\label{eq:midpoint-pendulum}
  \xi_q = q + \frac{h}{2}(p+\xi_p),
  \qquad
  \xi_p = p - h\sin\!\left(\frac{q+\xi_q}{2}\right).
\end{equation}
Here, the variables $q,p$ are the current state, and $\xi=(\xi_q,\xi_p)$ is the next state. Since $\xi$ appears on both sides, we cannot solve for it explicitly.  Instead, we will encode the midpoint step as an implicit assignment and verify that it preserves $\omega_0$.

\subsubsection*{The midpoint step $C_{\mathrm{mid}}$.}
In \logic, the midpoint step is the simultaneous implicit assignment
\[
  C_{\mathrm{mid}}
  \;\equiv\;
  (q,p):=\Solve{(q,p)}{(\xi_q,\xi_p)}{G_{\mathrm{mid}}},
\]
where
\[
  G_{\mathrm{mid}}((\xi_q,\xi_p),(q,p))
  =
  \left(
    \frac{\xi_p+p}{2},
    -\sin\!\left(\frac{\xi_q+q}{2}\right)
  \right).
\]
Here $(\xi_q,\xi_p)$ is the unknown next state we need to solve for. 
  Thus, the stage equation is
\[
  (\xi_q,\xi_p)
  =
  (q,p)+h\,G_{\mathrm{mid}}((\xi_q,\xi_p),(q,p)).
\]
 The kernel $G_{\mathrm{mid}}$ is smooth on all of
$\R^{2}\times\R^{2}$, so \Cref{ass:reg} holds.  For any initial compact set of states $K$
and  step size $h$ in the interval given by
\Cref{thm:ift}, a solution exists, is unique, and
is smooth.
A simulation runs the midpoint step repeatedly.  For $T$ steps, the full program is
\(
  C_{\mathrm{sim}} \;\equiv\; \For{T}\,C_{\mathrm{mid}}.
\)
Our goal is to derive:
\(
  \models\{\omega_0\}\;C_{\mathrm{sim}}\;\{\omega_0\}.
\)

\subsubsection*{Verification of one step.}
We first show that this midpoint step is symplectic. The proof is similar to the explicit
examples.  By \textsc{Assign}, the postcondition
$\omega_0=dq\wedge dp$ is pulled back by substituting the solve
expression for $(q,p)$.  Each differential $dq,dp$ becomes the exterior
derivative of the corresponding component of the solve expression:
\[
  \begin{aligned}
    A_{\mathrm{sub}}
    &:=
    (dq\wedge dp)
    \left[\Solve{(q,p)}{(\xi_q,\xi_p)}{G_{\mathrm{mid}}}/(q,p)\right] \\
    &\phantom{:}=
    d\!\left(\Solve{(q,p)}{(\xi_q,\xi_p)}{G_{\mathrm{mid}}}\right)_q
    \wedge
    d\!\left(\Solve{(q,p)}{(\xi_q,\xi_p)}{G_{\mathrm{mid}}}\right)_p ,
  \end{aligned}
\]
where the subscripts $q$ and $p$ project out the $q$ and $p$ components of the solve expression.  Writing $\xi=(\xi_q,\xi_p)$ for the next state
denoted by this solve expression, we get $ A_{\mathrm{sub}} = d\xi_q\wedge d\xi_p$.  Thus,
the only remaining obligation is to show that
$ d\xi_q\wedge d\xi_p=dq\wedge dp$.


We show this by implicit differentiation, as in~\Cref{ex:imp-diff}.
Since the midpoint equations
\(
  \xi_q = q + \tfrac{h}{2}(p+\xi_p)
\)
and
\(
  \xi_p = p - h\sin\bigl(\tfrac{q+\xi_q}{2}\bigr)
\) 
hold, applying $d$ to both sides and using the chain rule gives
\[
  d\xi_q = dq + b\,(dp + d\xi_p),
  \qquad
  d\xi_p = dp - a\,(dq + d\xi_q),
\]
where $a=\tfrac h2\cos\bigl(\tfrac{q+\xi_q}{2}\bigr)$ and $b=\tfrac h2$.
Collecting the $d\xi$ terms on the left and solving, as in \Cref{ex:imp-diff}, but now with a $2\times2$ matrix, gives
\begin{align*}
  \begin{pmatrix} 1 & -b\\ a & 1 \end{pmatrix}
  \binom{d\xi_q}{d\xi_p}
  =
  \begin{pmatrix} 1 & b\\ -a & 1 \end{pmatrix}
  \binom{dq}{dp}
  \quad\text{and so}\quad
  \binom{d\xi_q}{d\xi_p}
  =
  \frac{1}{1+ab}
  \begin{pmatrix} 1-ab & 2b\\ -2a & 1-ab \end{pmatrix}
  \binom{dq}{dp}.
\end{align*}
The second step inverts the matrix on the left, which is possible because its determinant is $1+ab\geq 1-h^2/4>0$ for $|h|<2$; this plays the role of dividing by $1+hk$ in \Cref{ex:imp-diff}.

Computing $d\xi_q\wedge d\xi_p$ from the above equations, we get
\[
  d\xi_q\wedge d\xi_p
  = \frac{(1-ab)^2+4ab}{(1+ab)^2}\,dq\wedge dp
  = dq\wedge dp .
\]
Therefore,
\(
  A_{\mathrm{sub}}\equiv \omega_0
\),
and the implicit midpoint step for the pendulum satisfies
\[
  \vdash\{\omega_0\}\;C_{\mathrm{mid}}\;\{\omega_0\}.
\]
Then, applying the \textsc{For} rule yields:
\[
  \vdash\{\omega_0\}\;\For{T}\,C_{\mathrm{mid}}\;\{\omega_0\}.
\]
Thus, the implicit midpoint integrator preserves the symplectic form over $T$ timesteps.

\subsection{Boris Integrator}
\label{subsec:boris}
We now turn to the \emph{Boris integrator}~\cite{boris1970relativistic}, a standard plasma-physics scheme for charged-particle dynamics. Unlike our earlier case studies, it is non-symplectic but preserves the volume form~\cite{qin2013boris}.
 
We consider a particle in $\R^3$ with position $\vec x=(x_1,x_2,x_3)$ and
velocity $\vec v=(v_1,v_2,v_3)$, further described by its mass $m$ and
charge $q$. The particle moves through given electric and magnetic fields
$\vec E(\vec x)=(E_1,E_2,E_3)$ and $\vec B(\vec x)=(B_1,B_2,B_3)$,
which specify the field values at each position $\vec x$.
The electric field changes the particle's speed, while the magnetic field
changes its direction; the Boris scheme advances the particle by one step
of size $h$ through both fields.

\subsubsection*{The Boris step $C_{\mathrm{Boris}}$.}
\Cref{fig:boris-body} shows the loop body. The Boris integrator separates the electric and magnetic
effects into four steps. It first applies half of the electric impulse to the
velocity, giving $\vec v^{-}$. It then rotates the velocity around the magnetic
field $\vec B$ in two stages, through $\vec v'$ and $\vec v^{+}$; the vectors
$\vec t$ and $\vec s$ are chosen so that these stages compose into an
\emph{exact} rotation. Next, it applies the remaining half of the electric
impulse. Finally, it advances the position using the updated velocity.


\begin{figure}[t]
\centering
\[
\begin{aligned}
  C_{\mathrm{Boris}} \;\equiv\;\;
  & a := \tfrac{h q}{2m}; \\
  & (v_1^{-}, v_2^{-}, v_3^{-}) := (v_1 + a E_1,\; v_2 + a E_2,\; v_3 + a E_3); \\
  & (t_1, t_2, t_3) := (a B_1,\; a B_2,\; a B_3); \\
  & \rho := 1 + t_1^2 + t_2^2 + t_3^2; \\
  & (s_1, s_2, s_3) := \Bigl(\tfrac{2 t_1}{\rho},\; \tfrac{2 t_2}{\rho},\; \tfrac{2 t_3}{\rho}\Bigr); \\
  & (v_1', v_2', v_3') := (v_1^{-} + v_2^{-} t_3 - v_3^{-} t_2,\;\;
                           v_2^{-} + v_3^{-} t_1 - v_1^{-} t_3,\;\;
                           v_3^{-} + v_1^{-} t_2 - v_2^{-} t_1); \\
  & (v_1^{+}, v_2^{+}, v_3^{+}) := (v_1^{-} + v_2' s_3 - v_3' s_2,\;\;
                                    v_2^{-} + v_3' s_1 - v_1' s_3,\;\;
                                    v_3^{-} + v_1' s_2 - v_2' s_1); \\
  & (v_1, v_2, v_3) := (v_1^{+} + a E_1,\; v_2^{+} + a E_2,\; v_3^{+} + a E_3); \\
  & (x_1, x_2, x_3) := (x_1 + h v_1,\; x_2 + h v_2,\; x_3 + h v_3).
\end{aligned}
\]
\caption{The Boris step as a program. Each line is a simultaneous assignment.}
\label{fig:boris-body}
\end{figure}
\subsubsection*{Boris is volume-preserving.}
The Boris integrator preserves the volume form:
\[
  \Omega \;\triangleq\; dx_1\wedge dx_2\wedge dx_3\wedge dv_1\wedge dv_2\wedge dv_3 .
\]
In \logic, we can repeatedly apply the \textsc{Assign} rule with \textsc{Seq} to derive the judgment
\[
  \vdash\{\Omega\}\;C_{\mathrm{Boris}}\;\{\Omega\},
\]
and the \textsc{For} rule lifts this to the full simulation
$\For{T}\,C_{\mathrm{Boris}}$, showing the Boris integrator is volume-preserving, as proved by~\citet{qin2013boris}. 
This example illustrates how \logic applies to geometric quantities beyond symplecticity. 

\subsection{Conformal Symplectic Integrator}
\label{subsec:conformal}

Our previous case studies verified exact preservation of differential forms.
However, researchers have also considered other integrators that are
\emph{conformal} symplectic: instead of preserving $\omega_0$, they rescale it
by a fixed exponential factor at every step. Such integrators target dissipative
systems whose continuous dynamics lose energy over time due to physical effects, like friction or air resistance. We use this case study to show how \logic verifies a non-trivial conformal property by combining backward reasoning with the \textsc{For} rule.

\begin{wrapfigure}{r}{0.3\textwidth}
\begin{minipage}{0.25\textwidth} 
\centering
\[
\begin{aligned}
  &{\color{red}\bigl\{\,e^{2\gamma h i}\,\omega_0 \,\bigr\}}  \\
 & \quad \vec p := e^{-\gamma h}\,\vec p - \tfrac{h}{2}\nabla \mathcal{V}(\vec q); \\
  &{\color{red}\bigl\{\,e^{2\gamma h (i+1)}\,e^{-\gamma h}\,\omega_0\,\bigr\}} \\
  &\quad \vec q := \vec q + h\,\nabla \mathcal{T}(\vec p); \\
  &{\color{red}\bigl\{\,e^{2\gamma h (i+1)}\,e^{-\gamma h}\,\omega_0\,\bigr\}} \\
  &\quad \vec p := e^{-\gamma h}\!\bigl(\vec p - \tfrac{h}{2}\nabla \mathcal{V}(\vec q)\bigr); \\
  &{\color{red}\bigl\{\,e^{2\gamma h (i+1)}\,\omega_0\,\bigr\}}
\end{aligned}
\]
\caption{Proof outline for the loop body of the conformal St\"ormer--Verlet integrator.}
\label{fig:conformal-body}
\end{minipage}
\end{wrapfigure}
\paragraph{The integrator.}
Consider a system $H(q,p) = \mathcal{T}(p) + \mathcal{V}(q)$ subject to linear drag, giving the dissipative dynamics:
\[
  \dot q = \nabla \mathcal{T}(p), \qquad \dot p = -\nabla \mathcal{V}(q) - 2\gamma\,p, \hspace{4cm}
\]
with damping constant $\gamma > 0$. Here, $q$ and $p$ are position and momentum variables, and $\mathcal{T}$ and $\mathcal{V}$ are kinetic and potential energy. 

Unlike the previous Hamiltonian systems, this system loses energy over time due
to the drag term $-2\gamma p$, and the symplectic form is not conserved.
To match this dynamics, \citet{CSV1} propose
an integrator that contracts
the canonical symplectic form $\omega_0$ by a factor of $e^{-2\gamma t}$; such an integrator is called \emph{conformal symplectic}. 
Figure~\ref{fig:conformal-body} shows
the conformal St\"ormer--Verlet integrator introduced by~\citet{CSV1}.
We will refer to the loop body as $C_{\mathrm{conf}}$. 
The integrator first applies half a step of the drag force to $\vec p$, then updates the position, and finally applies the remaining half step of drag using the new position.
A full simulation runs for $T$ steps. 
To prove that at every step $\omega_0$ contracts by a factor of $e^{-2\gamma h}$, we need a loop invariant.  

\paragraph{A loop-indexed invariant.}
Let $i$ be the loop counter and consider the assertion
\(
  A \;\equiv\; e^{2\gamma h i}\,\omega_0.
\)
Substituting for the counter gives $A[(i+1)/i] = e^{2\gamma h (i+1)}\,\omega_0$ and $A[T/i] = e^{2\gamma h T}\,\omega_0$. The assertion $A[0/i] = e^{0}\,\omega_0$ is equivalent to $\omega_0$, so by \textsc{Equiv} we can use $\omega_0$ as the precondition.
The premise of the \textsc{For} rule therefore reduces to verifying the loop invariant
\begin{equation*}
\vdash  \bigl\{\,e^{2\gamma h i}\,\omega_0\,\bigr\}\;C_{\mathrm{conf}}\;\bigl\{\,e^{2\gamma h (i+1)}\,\omega_0\,\bigr\}.
\end{equation*}

We derive the precondition of $C_{\mathrm{conf}}$ from the postcondition
$e^{2\gamma h (i+1)}\,\omega_0$ by applying \textsc{Assign} backward through the
three statements, and then use \textsc{Seq}. The proof outline, read bottom-to-top, is shown in Figure~\ref{fig:conformal-body}. For each assignment, the precondition is obtained by substituting the assigned expression into the postcondition. The key point is that each of the two momentum updates introduces a factor of $e^{-\gamma h}$, for a net $e^{-2\gamma h}$, giving the precondition $e^{2\gamma h i}\,\omega_0$.
We have established the premise of \textsc{For} with invariant $A = e^{2\gamma h i}\,\omega_0$. Instantiating the rule yields the triple for the full simulation:
\[
\vdash
  \bigl\{\,\omega_0\,\bigr\}\;\For{T}\,C_{\mathrm{conf}}\;\bigl\{\,e^{2\gamma h T}\,\omega_0\,\bigr\}.
\]
Thus, we have shown the program is conformal symplectic. 
\subsection{Tao Integrator}
\label{subsec:tao}
An implicit integrator applies to an arbitrary Hamiltonian $H(q,p)$, but pays
for this generality by requiring calls to a solver.  For a \emph{nonseparable} Hamiltonian, in
which $q$ and $p$ are entangled---for instance $H(q,p)=\tfrac12(1+q^2)(1+p^2)$---no explicit symplectic scheme was known until recently, when~\citet{tao2016explicit} introduced an explicit integrator over an \emph{extended phase space} called the \emph{Tao integrator}.
Specifically, given a Hamiltonian $H(q,p)$, the Tao integrator \emph{doubles} the phase space, adding a second copy $(x,y)$ and integrating the
augmented Hamiltonian system
\[
  \bar H(q,p,x,y)
  \;=\;
  H(q,y) + H(x,p)
  \;+\;
  \kappa\,\tfrac12\bigl(\|q-x\|_2^2+\|p-y\|_2^2\bigr)
\]
on the extended space $\R^{4n}$, where $\kappa$ is a constant.

The Tao integrator preserves the extended symplectic form
$\bar\omega = \sum_{i=1}^n(dq_i\wedge dp_i + dx_i\wedge dy_i)$.   
To prove this, we make extensive use of the structural rules.  We give the full program and the derivation in \appref{app:tao}.
For each assignment, we propagate unmodified variables via the \textsc{Const} rule and updated ones via \textsc{Assign}. We use
\textsc{Wedge} and \textsc{Sum} to reassemble these terms into $\bar\omega$, with \textsc{Equiv}
discharging the algebraic simplification.  
Finally, we establish: 
\[
  \vdash\{\bar\omega\}\;\For{T}\,C_{\mathrm{Tao}}\;\{\bar\omega\}.
\]

\section{The Quantitative Logic \qlogic}
\label{sec:quant}
%

\providecommand{\Kc}{\mathcal{K}}
\providecommand{\op}{\mathrm{op}}
\providecommand{\Lip}{\mathrm{Lip}}
\providecommand{\Amp}{\mathrm{Amp}}
\providecommand{\Scal}{\mathrm{Scal}}
\providecommand{\QSol}[3]{\mathsf{solve}(#1,\;\mu #2.\,#3)}
\providecommand{\ASol}[3]{\mathsf{asolve}(#1,\;\mu #2.\,#3)}
\providecommand{\approxassign}{\mathrel{:\approx}}
\providecommand{\asolve}{\mathsf{asolve}}
\providecommand{\appref}[1]{\Cref{#1}}

\ifdefined\QuantitativeLogicAppendix
  \def\QuantitativeLogicAppendixExamples{}
  \def\QuantitativeLogicAppendixProofs{}
\fi
\ifdefined\QuantitativeLogicAppendixExamples
  \def\QuantitativeLogicAnyAppendix{}
\fi
\ifdefined\QuantitativeLogicAppendixProofs
  \def\QuantitativeLogicAnyAppendix{}
\fi

\ifdefined\QuantitativeLogicAppendixExamples

\section{Quantitative Logic: Detailed Calculations}
\label{app:quant}

This appendix gives the detailed example calculations used in
\Cref{sec:quant}: a complete p-implicit symplectic Euler
calculation in \Cref{app:quant-se}, and the detailed calculation
for the midpoint example in \Cref{app:quant-midpoint}.  The
estimates and proofs behind the rules they use are given in
\appref{app:quant-proofs}.

\subsection{Detailed Symplectic Euler Calculation}
\label{app:quant-se}

We first apply the quantitative rules to implicit symplectic Euler
with a fixpoint iteration, following~\cite{gajdos2026symplecticerrorimplicitsymplectic}. The point of the calculation is to
show, using only the constants and rules of \qlogic, that $M$ fixpoint
iterations give a one-step symplectic-form defect of order
$O(h^{M+1})$.  This differs from the midpoint oscillator example because
the fixpoint contraction here is generally $O(h)$ rather than
$O(h^2)$.

Let the state be $(q,p)\in\Kc\subset\R^d\times\R^d$, and write
\[
  \omega_0\triangleq\sum_{i=1}^d dq_i\wedge dp_i .
\]
Let $H$ be smooth on a neighborhood of the state and stage values used
below.  All estimates are uniform on the compact program-point regions
and on a compact solve range
$\Xi\subset\R^d$ satisfying the range, invariance, and contraction
hypotheses used by \Cref{ass:quant-solve,lem:quant-picard}.  We fix the
number $M\ge1$ of fixpoint iterations and take asymptotics as
$h\to0$.

The implicit symplectic Euler step is the sequence
\[
  C_p\equiv p\approxassign\ASol{p}{\xi}{G},
  \qquad
  C_q\equiv q:=q+hH_p(q,p),
\]
where
\[
  G(\xi;q,p)=-H_q(q,\xi),
  \qquad
  T(\xi;q,p)=p-hH_q(q,\xi).
\]
The exact fixpoint $\varphi(q,p)$ satisfies
\[
  \varphi=p-hH_q(q,\varphi).
\]
The implemented solver starts at the stored momentum and applies $T$
exactly $M$ times:
\[
  p_0=p,\qquad p_{n+1}=T(p_n;q,p),\qquad \hat\varphi=p_M.
\]

\paragraph{The exact precondition.}
We first compute the ideal precondition, ignoring solver error.  Pulling
$\omega_0$ back through the exact position update $C_q$ gives
\[
  A_{\mathrm{SE}}
  \triangleq
  \omega_0[q+hH_p(q,p)/q]
  =
  \sum_{i=1}^d d(q_i+hH_{p_i}(q,p))\wedge dp_i .
\]
The command $C_q$ is an exact assignment.  If
$L_e\ge\Lip(q+hH_p(q,p))$ on $\Kc$, then the \textsc{Assign}
rule gives
\[
  \vdash_{0,\,1+L_e^2}
  \{A_{\mathrm{SE}}\}\,C_q\,\{\omega_0\},
\]
because the assertions have form degree $2$.

Now write
\[
  S\triangleq\QSol{p}{\xi}{G},
  \qquad
  A_{\mathrm{pre}}\triangleq A_{\mathrm{SE}}[S/p].
\]
Semantically, $S$ denotes the exact fixpoint $\varphi$, so
\[
  A_{\mathrm{pre}}
  =
  \sum_{i=1}^d d(q_i+hH_{p_i}(q,\varphi))\wedge d\varphi_i .
\]
We show directly that $A_{\mathrm{pre}}=\omega_0$.  In the following
display all derivatives of $H$ are evaluated at $(q,\varphi)$.  From
\[
  \varphi_i=p_i-hH_{q_i}(q,\varphi)
\]
we obtain, for each $i$,
\[
  d\varphi_i
  =
  dp_i
  -h\sum_{j=1}^d H_{q_iq_j}\,dq_j
  -h\sum_{j=1}^d H_{q_ip_j}\,d\varphi_j.
\]
Equivalently,
\[
  dp_i
  =
  d\varphi_i
  +h\sum_{j=1}^d H_{q_iq_j}\,dq_j
  +h\sum_{j=1}^d H_{q_ip_j}\,d\varphi_j.
\]
Expanding $A_{\mathrm{pre}}$ componentwise gives
\[
\begin{aligned}
  A_{\mathrm{pre}}
  &=
  \sum_i dq_i\wedge d\varphi_i
  +h\sum_{i,j} H_{p_iq_j}\,dq_j\wedge d\varphi_i
  +h\sum_{i,j} H_{p_ip_j}\,d\varphi_j\wedge d\varphi_i . \\
  &=
  \sum_i dq_i\wedge d\varphi_i
  +h\sum_{i,j} H_{q_ip_j}\,dq_i\wedge d\varphi_j \\
  &=
  \sum_i dq_i\wedge
  \left(d\varphi_i+h\sum_j H_{q_ip_j}\,d\varphi_j\right).
\end{aligned}
\]
In the second step the $H_{p_ip_j}$ sum vanishes, because its
coefficient is symmetric in $i,j$ while
$d\varphi_j\wedge d\varphi_i$ is antisymmetric. 
Substituting the differentiated fixpoint equation,
\[
\begin{aligned}
  A_{\mathrm{pre}}
  &=
  \sum_i dq_i\wedge
  \left(dp_i-h\sum_j H_{q_iq_j}\,dq_j\right) \\
  &=
  \sum_i dq_i\wedge dp_i
  -h\sum_{i,j}H_{q_iq_j}\,dq_i\wedge dq_j .
\end{aligned}
\]
The second sum again vanishes because $H_{q_iq_j}=H_{q_jq_i}$ is
symmetric and $dq_i\wedge dq_j$ is antisymmetric.  Hence
\[
  A_{\mathrm{pre}}=\sum_i dq_i\wedge dp_i=\omega_0.
\]

\paragraph{Residual bounds for the fixpoint solver.}
We now bound the defect introduced by stopping the solver after $M$
iterations.  We instantiate the constants of
\Cref{def:quant-solve-bounds,ass:quant-solve} for
$G(\xi;q,p)=-H_q(q,\xi)$ and
$T(\xi;q,p)=p-hH_q(q,\xi)$.  Since the state input and solve variable are
independent in these definitions,
\[
\begin{gathered}
  \partial_\xi G=-H_{qp}(q,\xi),
  \qquad
  \partial_\xi^2G=-\partial_\xi^2H_q(q,\xi),\\
  \partial_\xi\partial_{q_j}G
  =-\partial_\xi\partial_{q_j}H_q(q,\xi),
  \qquad
  \partial_\xi\partial_{p_j}G=0,\\
  D_{\sigma}G=(-H_{qq}(q,\xi),0).
\end{gathered}
\]
Also
\[
  \partial_{q_j}T=-h\,\partial_{q_j}H_q(q,\xi),
  \qquad
  \partial_{p_j}T=e_j .
\]
Thus, the constants required by
\Cref{def:quant-solve-bounds,ass:quant-solve} may be chosen as the
corresponding suprema.  For example,
\[
\begin{gathered}
  \rho
  \triangleq
  h\sup_{\Xi\times\Kc}\|H_{qp}(q,\xi)\|_{\op},\\
  L_{\xi\xi}
  \triangleq
  h\sup_{\Xi\times\Kc}
  \|\partial_\xi^2H_q(q,\xi)\|_{\op},\qquad
  L_{\xi u}
  \triangleq
  h\sup_u\sup_{\Xi\times\Kc}
  \|\partial_\xi\partial_{\sigma^u}H_q(q,\xi)\|_{\op},\\
  L_\nabla
  \triangleq
  h\sup_{\Xi\times\Kc}\|D_{\sigma}G\|_{\op},
  \qquad
  L_u
  \triangleq
  \sup_u\sup_{\Xi\times\Kc}\|\partial_{\sigma^u}T\|.
\end{gathered}
\]
The derivative formulas above and compactness give $h$-independent
constants $C_\rho,C_{\xi\xi},C_{\xi u},C_\nabla,C_u$ such that
\[
  \rho\le C_\rho h,\qquad
  L_{\xi\xi}\le C_{\xi\xi}h,\qquad
  L_{\xi u}\le C_{\xi u}h,\qquad
  L_\nabla\le C_\nabla h,\qquad
  L_u\le C_u .
\]

The initial residual is
\[
  E_0
  =
  \|p-T(p;q,p)\|_{C^0}
  =
  \|hH_q(q,p)\|_{C^0},
\]
so $E_0\le C_Eh$ for an $h$-independent constant $C_E$.  Its state
derivative residual is
\[
  D_0
  =
  \sup_u\|\partial_u(p-T(p;q,p))\|_{C^0}
  =
  \sup_u\|\partial_u(hH_q(q,p))\|_{C^0},
\]
so $D_0\le C_Dh$ for an $h$-independent constant $C_D$.  Let
\[
  P
  =
  1+\frac{L_u}{1-\rho}
  \le
  1+\frac{C_u}{1-C_\rho h}.
\]
Applying \Cref{lem:quant-picard} with $k=M$,
\[
  \delta
  \le
  \rho^M E_0
  \le
  (C_\rho h)^M C_Eh
  =
  O(h^{M+1}),
\]
and
\[
\begin{aligned}
  \delta_1
  &\le
  \rho^M D_0
  +M\rho^{M-1}(L_{\xi\xi}P+L_{\xi u})E_0 \\
  &\le
  (C_\rho h)^M C_Dh
  +M(C_\rho h)^{M-1}
    (C_{\xi\xi}h\,P+C_{\xi u}h)C_Eh \\
  &=O(h^{M+1}),
\end{aligned}
\]
for fixed $M$.  The derived solve constants of
\Cref{def:quant-solve-derived} therefore satisfy
\[
  \varepsilon_U=\frac{\delta}{1-\rho}=O(h^{M+1}),
  \qquad
  \sigma_U=O(h^{M+1}),
  \qquad
  \tilde\sigma=\sqrt{2d^2}\,\sigma_U=O(h^{M+1}),
\]
and
\[
  \Lambda_{\mathrm{solve}}
  =
  1+\frac{L_\nabla+\rho}{1-\rho}+\tilde\sigma
  =
  1+O(h).
\]

\paragraph{The solve defect.}
It remains to evaluate the assertion perturbation functional
\Cref{def:quant-eta} on $A_{\mathrm{SE}}$.  Let
\[
  f_i(q,p)\triangleq q_i+hH_{p_i}(q,p),
  \qquad i=1,\ldots,d,
\]
so that
\[
  A_{\mathrm{SE}}=\sum_i df_i\wedge dp_i.
\]
The solve updates only the $p$ coordinates.  For the coordinate atom
$f=p_i$, the assertion constants of \Cref{ass:quant-assertion} are
\[
  H_f=0,
  \qquad
  R_f^{p}=1,
\]
and the $df$ clause of \Cref{def:quant-eta} gives
\[
  \eta(dp_i)=\tilde\sigma.
\]
For the atom $f=f_i=q_i+hH_{p_i}(q,p)$, compactness and smoothness of
$H$ give
\[
  H_f=O(h),
  \qquad
  R_f^{p}=O(h),
\]
because all second derivatives of $f_i$ and all derivatives of $f_i$ in
the updated $p$ directions come from the prefactor $hH_{p_i}$.  Thus
\[
  \eta(df_i)
  \le
  \Lambda_{\mathrm{solve}}H_{f_i}\varepsilon_U
  +R_{f_i}^{p}\tilde\sigma
  =
  O(h\varepsilon_U+h\tilde\sigma).
\]
The exact momentum update $U_p(q,p)=(q,\varphi(q,p))$ has uniformly
bounded Jacobian for $\rho<1$, so the background norms
$\|U_p^\star df_i\|_*$ and $\|U_p^\star dp_i\|_*$ are bounded
independently of $h$.  Indeed, differentiating the fixpoint equation
expresses $D\varphi$ through the inverse of $I+hH_{qp}$, whose norm is
bounded by $(1-\rho)^{-1}$ under the contraction hypothesis.  The wedge
clause then gives
\[
  \eta(df_i\wedge dp_i)
  =
  O(\tilde\sigma+h\varepsilon_U+h\tilde\sigma)
  =
  O(h^{M+1}).
\]
Summing over $i$,
\[
  \eta(A_{\mathrm{SE}})=O(h^{M+1}).
\]
The leading contribution comes from the $dp_i$ factor: the derivative of
the inexact momentum solve differs from the exact one by
$O(h^{M+1})$, while the extra error in $df_i$ is one order smaller
because $f_i$ depends on $p$ only through the explicit factor $hH_p$.

\paragraph{The one-step and loop judgments.}
Since the exact precondition of the solve is $\omega_0$, the
\textsc{Solve} rule gives
\[
  \vdash_{\eta(A_{\mathrm{SE}}),\,\Lambda_{\mathrm{solve}}^2}
  \{\omega_0\}\,C_p\,\{A_{\mathrm{SE}}\}.
\]
Composing this with the exact-assignment triple for $C_q$ yields
\[
  \vdash_{E_1,\Lambda_1}
  \{\omega_0\}\,C_p;C_q\,\{\omega_0\},
  \qquad
  E_1=\eta(A_{\mathrm{SE}})=O(h^{M+1}),
\]
with
\[
  \Lambda_1
  =
  \Lambda_{\mathrm{solve}}^2(1+L_e^2).
\]
Thus, in the sense of \Cref{rem:quant-pseudo-symplectic},
p-implicit symplectic Euler implemented with $M$ fixpoint iterations
is pseudo-symplectic of order $M$.  For $N$ repeated timesteps, the
\textsc{For} rule gives
\[
  E_N=E_1\sum_{j=0}^{N-1}\Lambda_1^j,
  \qquad
  \Lambda_N=\Lambda_1^N.
\]
\subsection{Detailed Midpoint Calculation}
\label{app:quant-midpoint}

We fill in the proof obligations behind \Cref{subsec:quant-example}.
Throughout, we use the box $|s|,|q|,|p|\le K$ chosen in
\Cref{subsec:quant-example} to bound norms and constants uniformly
over the program-point regions.  
The program is
\[
  C_s\equiv s:=q,\qquad
  C_q\equiv q\approxassign\ASol{q}{\xi}{G},\qquad
  C_p\equiv p:=p-\frac h2(s+q),
\]
where
\[
  G(\xi;s,q,p,h)=p-\frac h4(s+\xi),
  \qquad
  T(\xi;s,q,p,h)=q+hG(\xi;s,q,p,h)=q+hp-\rho(s+\xi),
\]
and $\rho=h^2/4<1$.

\paragraph{The command $C_p$.}
Start from the desired postcondition $\omega_0=dq\wedge dp$.  Backward
substitution through $C_p$ gives the postcondition seen by the solve:
\[
  A_{\mathrm{mid}}
  =
  \omega_0[p-\tfrac h2(s+q)/p]
  =
  dq\wedge dp-\frac h2\,dq\wedge ds.
\]
The command is exact, hence its local defect is $0$.  Its Jacobian is
\[
  D C_p=
  \begin{pmatrix}
    1&0&0\\
    0&1&0\\
    -h/2&-h/2&1
  \end{pmatrix},
\]
and \Cref{lem:quant-assign-jac}, with
$L_e=\sqrt{1+h^2/2}\ge\|D\psi\|$, gives
$\|D C_p\|_{\op}\le\sqrt{1+L_e^2}=\sqrt{2+h^2/2}$.  Thus
\[
  \vdash_{0,\,2+h^2/2}
  \{A_{\mathrm{mid}}\}\,C_p\,\{\omega_0\}.
\]

\paragraph{The command $C_q$.}
Let $S\triangleq\QSol{q}{\xi}{G}$, whose exact denotation $\varphi$ is the fixed
point of $T$, and set $A_{\mathrm{pre}}\triangleq A_{\mathrm{mid}}[S/q]$.  The
implemented solver uses fixpoint iteration: starting from the current
stored value $\xi_0=q$, it repeatedly applies $T$,
\[
  \xi_{j+1}=T(\xi_j;s,q,p,h),
\]
and returns $\hat\varphi=\xi_k$.  Thus the solver residual is
\[
  \mathcal R=\hat\varphi-T(\hat\varphi)=\xi_k-\xi_{k+1}.
\]
Because $T$ is $\rho$-Lipschitz in $\xi$, consecutive
differences shrink geometrically.  This is exactly the situation of
\Cref{lem:quant-picard}, and its additional hypotheses hold here: $T$
is affine in $\xi$ with constant derivative
$\partial_\xi T\equiv-\rho$, and on the box
$|T(\xi)|\le K(1+h+\rho)+\rho|\xi|$, so the interval
$\Xi\triangleq[-3K,3K]$ is convex, contains the seed $\xi_0=q$, and satisfies
$T(\Xi;\sigma)\subseteq\Xi$ for every state $\sigma$ in the box, since
$K(1+h+\rho)+3\rho K=K(1+h+h^2)\le 3K$ for $0<h<1$.

To obtain a bound uniform over all input regions for $C_q$, we bound
the initial residual on the full box, with $s$ unconstrained.  With
$\xi_0=q$,
\[
  q-T(q;s,q,p)=\rho(s+q)-hp.
\]
On $|s|,|q|,|p|\le K$ this gives
\[
  E_0\le K(2\rho+h)=\frac{Kh(h+2)}2.
\]
The partial derivatives of the initial residual are
$\partial_s=\rho$, $\partial_q=\rho$, and $\partial_p=-h$.  Since
$0<h<1$ we have $\rho=h^2/4<h$, so every coordinate direction
contributes at most $h$ and $D_0\le h$.

The solve constants are
\[
  \rho=h^2/4,\qquad
  L_{\xi\xi}=L_{\xi u}=0,\qquad
  L_u=\max(1,h),\qquad
  L_\nabla=h\sqrt{1+h^2/16}.
\]
The mixed and second $\xi$-derivative constants vanish because the
kernel is affine in $\xi$.  Applying \Cref{lem:quant-picard} gives
\[
  \delta\le \rho^k\frac{Kh(h+2)}2,
  \qquad
  \delta_1\le \rho^k h.
\]
Therefore
\[
  \varepsilon_U\le \rho^k\frac{2Kh(h+2)}{4-h^2},
  \qquad
  \sigma_U\le \rho^k\frac{4h}{4-h^2},
  \qquad
  \tilde\sigma=\sqrt3\,\sigma_U.
\]

The coordinate atoms in $A_{\mathrm{mid}}$ satisfy
\[
  L_s=L_q=L_p=1,\qquad
  H_s=H_q=H_p=0,\qquad
  R_q^q=1,\qquad
  R_s^q=R_p^q=0.
\]
The solve modifies only $q$.  Therefore, in the clauses of
\Cref{def:quant-eta},
\[
  \eta(dq)=\tilde\sigma,
  \qquad
  \eta(dp)=\eta(ds)=0.
\]
The exact update $U_q(s,q,p)=(s,\varphi,p)$ leaves $s$ and $p$ fixed,
so $\|U_q^\star dp\|_*=\|U_q^\star ds\|_*=1$.  Applying the wedge
clause in \Cref{def:quant-eta},
\[
  \eta(dq\wedge dp)=2\tilde\sigma,
  \qquad
  \eta(dq\wedge ds)=2\tilde\sigma.
\]
Thus
\[
  \eta(A_{\mathrm{mid}})
  =
  (2+h)\tilde\sigma
  \le
  \left(\frac{h^2}{4}\right)^k
  \frac{4\sqrt3\,h(2+h)}{4-h^2}.
\]
Finally, \Cref{lem:quant-solve-amp} gives
\[
 \Lambda_{\mathrm{solve}}
  \le
  1+
  \frac{h\sqrt{1+h^2/16}+h^2/4}{1-h^2/4}
  +\sqrt3\,\sigma_U.
\]
The solve rule yields
\[
  \vdash_{\eta(A_{\mathrm{mid}}),\,\Lambda_{\mathrm{solve}}^2}
  \{A_{\mathrm{pre}}\}\,C_q\,\{A_{\mathrm{mid}}\}.
\]

\paragraph{The command $C_s$.}
It remains to identify the precondition before the save.  Since
\[
  \varphi=q+hp-\rho(s+\varphi),
\]
implicit differentiation gives
\[
  d\varphi=\frac{dq+h\,dp-\rho\,ds}{1+\rho}.
\]
Since $S$ denotes $\varphi$, the denotation of
$A_{\mathrm{pre}}=A_{\mathrm{mid}}[S/q]$ is computed by substituting
$\varphi$ for $q$.  Thus
\[
  (1+\rho)A_{\mathrm{pre}}
  =
  (dq+h\,dp-\rho\,ds)\wedge dp
  -\frac h2(dq+h\,dp-\rho\,ds)\wedge ds.
\]
Expanding and using $\rho=h^2/4$,
\[
  (1+\rho)A_{\mathrm{pre}}
  =
  dq\wedge dp-\frac h2\,dq\wedge ds-\rho\,dp\wedge ds.
\]
Now apply $[q/s]$, so $ds$ becomes $dq$:
\[
  (1+\rho)A_{\mathrm{pre}}[q/s]
  =
  dq\wedge dp-\rho\,dp\wedge dq
  =
  (1+\rho)dq\wedge dp.
\]
Therefore
$A_{\mathrm{pre}}[q/s]=\omega_0$.
For $C_s$, the Jacobian maps $(v_s,v_q,v_p)$ to $(v_q,v_q,v_p)$, so
$\|D C_s\|_{\op}=\sqrt2$ and the degree-$2$ amplification is at most
$2$:
\[
  \vdash_{0,\,2}\{\omega_0\}\,C_s\,\{A_{\mathrm{pre}}\}.
\]

\paragraph{Sequencing and iteration.}
First, \textsc{Seq} combines the $C_q$ and $C_p$ triples:
\[
  \vdash_{\eta(A_{\mathrm{mid}}),\,
   \Lambda_{\mathrm{solve}}^2(2+h^2/2)}
  \{A_{\mathrm{pre}}\}\,C_q;C_p\,\{\omega_0\}.
\]
Composing once more with $C_s$ transports this defect through the save
map, multiplying it by $2$.  Hence
\[
  E_1
  =
  2\,\eta(A_{\mathrm{mid}})
  \le
  \left(\frac{h^2}{4}\right)^k
  \frac{8\sqrt3\,h(2+h)}{4-h^2},
\]
and
\[
  \Lambda_1
  \le
  2\,\Lambda_{\mathrm{solve}}^2
  \left(2+\frac{h^2}2\right).
\]
The \textsc{For} rule then yields
\[
  E_N=E_1\sum_{j=0}^{N-1}\Lambda_1^j,
  \qquad
  \Lambda_N=\Lambda_1^N.
\]

\fi

\ifdefined\QuantitativeLogicAppendixProofs

\section{Quantitative Logic: Proof Details}
\label{app:quant-proofs}

This appendix proves the estimates behind the rules of \qlogic used in
\Cref{sec:quant} and in the detailed calculations of \appref{app:quant}:
\Cref{app:quant-amp} proves amplification bounds,
\Cref{app:quant-solve-cert} derives the solver constants,
\Cref{app:quant-defect} turns approximate update maps into assertion
defects, \Cref{app:quant-solve} turns solver residuals into update-map
errors, and \Cref{app:quant-rules} proves soundness of the composite
rule.

\subsection{Amplification}
\label{app:quant-amp}

\begin{definition}[Amplification factor]
\label{def:quant-amp}
For a smooth map $F\colon\Kc\to\Kc'$ and form degree $k$, define
\[
  \Amp_k(F)
  \triangleq
  \sup_{\|\omega\|_{*,\Kc'}>0}
  \frac{\|F^*\omega\|_{*,\Kc}}{\|\omega\|_{*,\Kc'}},
  \qquad \omega\in\Omega^k(\Kc').
\]
\end{definition}
 
\begin{lemma}[Basic amplification estimates]
\label{lem:quant-amp-basic}
Let $F\colon\Kc\to\Kc'$ and $G\colon\Kc'\to\Kc''$ be smooth maps.
With norms taken on the respective domains, we have:
\[
  \|F^*\omega\|_* \le \Amp_k(F)\|\omega\|_*,
  \qquad
  \Amp_k(G\circ F)\le \Amp_k(F)\Amp_k(G),
\]
and
\[
  \Amp_k(F)\le \|DF\|_{\op,C^0}^{k},
\]
with the convention that the last bound is $1$ for $k=0$.
\end{lemma}

\begin{proof}
The first inequality is the definition of $\Amp_k(F)$.  For composition,
for every $\omega\in\Omega^k(\Kc'')$,
\begin{align*}
  \|(G\circ F)^*\omega\|_*
  &= \|F^*(G^*\omega)\|_* && \text{(functoriality)}\\
  &\le \Amp_k(F)\,\|G^*\omega\|_* && \text{(first inequality for $F$)}\\
  &\le \Amp_k(F)\Amp_k(G)\,\|\omega\|_* && \text{(first inequality for $G$)}.
\end{align*}
Dividing by $\|\omega\|_*>0$ and taking the supremum
proves the composition bound.

For the Jacobian bound, fix $\sigma\in\Kc$ and vectors
$\|v_1\|,\ldots,\|v_k\|\le 1$.  Then
\begin{align*}
  |(F^*\omega)_{\sigma}(v_1,\ldots,v_k)|
  &= |\omega_{F(\sigma)}(DF_{\sigma}v_1,\ldots,DF_{\sigma}v_k)| && \text{(definition of pullback)}\\
  &\le \|\omega\|_* \prod_{i=1}^k\|DF_{\sigma}v_i\| && \text{($k$-linearity, $F(\sigma)\in\Kc'$)}\\
  &\le \|\omega\|_*\,\|DF\|_{\op,C^0}^{k}.
\end{align*}
Taking the supremum over $\sigma$ and the $v_i$ gives
$\|F^*\omega\|_*\le\|DF\|_{\op,C^0}^{k}\|\omega\|_*$, which is the
claim.  For $k=0$,
$\|F^*f\|_*=\sup_{\sigma\in\Kc}|f(F(\sigma))|\le\|f\|_*$, since
$F(\Kc)\subseteq\Kc'$.
\end{proof}

We also justify that the pullback used throughout acts within a fixed
form degree; this is what makes the common degree $k$ of a judgment
well defined.

\begin{lemma}[Pullback preserves degree]
\label{lem:quant-degree}
Let $F\colon\Kc\to\Kc'$ be smooth.  If $\omega\in\Omega^k(\Kc')$ then
$F^*\omega\in\Omega^k(\Kc)$.  Consequently, for every command $C$ and
every assertion $B$, $\degg(\sem C^*\sem B)=\degg(B)$.
\end{lemma}

\begin{proof}
Recall that $\Omega^k(\Kc)$ consists of smooth $k$-forms restricted to
$\Kc$, that is, smooth fields of alternating $k$-linear forms.

\emph{Pullback stays in $\Omega^k$.}  For smooth $F\colon\Kc\to\Kc'$ and
$\omega\in\Omega^k(\Kc')$ the pullback is defined pointwise by
\[
  (F^*\omega)_{\sigma}(v_1,\ldots,v_k)
  =\omega_{F(\sigma)}(DF_{\sigma}v_1,\ldots,DF_{\sigma}v_k),
  \qquad v_1,\ldots,v_k\in T_{\sigma}\Kc .
\]
Each differential $DF_{\sigma}\colon T_{\sigma}\Kc\to T_{F(\sigma)}\Kc'$ is linear, and
$\omega_{F(\sigma)}$ is alternating and $k$-linear; precomposing an
alternating $k$-linear form with a linear map in every argument
preserves both multilinearity and antisymmetry, so
$(F^*\omega)_{\sigma}\in\Lambda^k T_{\sigma}^*\Kc$.  In local coordinates,
\[
  F^*\omega=\sum_{|I|=k}(\omega_I\circ F)\,
  dF^{i_1}\wedge\cdots\wedge dF^{i_k},
\]
whose coefficients $\omega_I\circ F$ are smooth and whose factors
$dF^{i}$ are smooth $1$-forms; hence $F^*\omega$ is smooth.  Thus
$F^*\omega\in\Omega^k(\Kc)$, with the same $k$: pullback alters neither
the number of arguments nor smoothness, so it preserves form degree.

\emph{Naturality.}  Pullback along a smooth map commutes with the form
operations: for $\alpha,\beta$ of equal degree and arbitrary
$\gamma,\delta$,
\[
  F^*(\alpha+\beta)=F^*\alpha+F^*\beta,
  \qquad
  F^*(\gamma\wedge\delta)=F^*\gamma\wedge F^*\delta,
  \qquad
  F^*(d\gamma)=d(F^*\gamma).
\]
The first identity is immediate from the pointwise definition; the
second and third are the standard naturality of the wedge product and of
the exterior derivative under smooth maps.

\emph{Assertion degree.}  Assertions are generated from scalar atoms by
$d(\cdot)$, by $+$ (formed only at equal degree), and by $\wedge$, with
denotations $\sem f\in\Omega^0(\Kc)$, $\sem{dA}=d\sem A$,
$\sem{A_1+A_2}=\sem{A_1}+\sem{A_2}$, and
$\sem{A_1\wedge A_2}=\sem{A_1}\wedge\sem{A_2}$, and with degree given by
$\degg(f)=0$, $\degg(dA)=\degg(A)+1$,
$\degg(A_1+A_2)=\degg(A_1)=\degg(A_2)$, and
$\degg(A_1\wedge A_2)=\degg(A_1)+\degg(A_2)$.  Fix a command $C$ and write
$F=\sem C$.  We show $\degg(F^*\sem B)=\degg(B)$ by induction on the
structure of $B$, using naturality and the inductive hypothesis (IH):
\begin{align*}
  \degg(F^*\sem f)
  &=\degg(f\circ F)=0=\degg(f),\\
  \degg(F^*\sem{dA})
  &=\degg\bigl(d(F^*\sem A)\bigr)=\degg(F^*\sem A)+1
   \stackrel{\text{IH}}{=}\degg(A)+1=\degg(dA),\\
  \degg(F^*\sem{A_1+A_2})
  &=\degg(F^*\sem{A_1}+F^*\sem{A_2})
   \stackrel{\text{IH}}{=}\degg(A_1)=\degg(A_1+A_2),\\
  \degg(F^*\sem{A_1\wedge A_2})
  &=\degg(F^*\sem{A_1}\wedge F^*\sem{A_2})
   \stackrel{\text{IH}}{=}\degg(A_1)+\degg(A_2)=\degg(A_1\wedge A_2).
\end{align*}
This proves $\degg(\sem C^*\sem B)=\degg(B)$ for every command $C$ and
assertion $B$.

\emph{Rules.}  Finally, inspect the rules of \Cref{fig:rules-quant}.  In
\textsc{Assign} and \textsc{Solve} the precondition is the syntactic
substitution $A[\,\cdot\,/\vec x]$, which denotes the pullback of
$\sem A$ along the (smooth) update map and so, by the previous paragraph,
has degree $\degg(A)$.  \textsc{Seq} shares the middle assertion $Q$,
forcing $\degg(P)=\degg(Q)=\degg(R)$; \textsc{For} iterates a
degree-preserving step, so all $A_t$ carry one degree; \textsc{Sum} acts
at a single degree on both sides; and \textsc{Wedge} adds the two summand
degrees identically in its premises and its conclusion.  Hence every
derivable judgment relates assertions of one common degree $k$, and the
indices $\varepsilon$ and $\Amp_k$ both refer to that $k$.
\end{proof}

\begin{lemma}[Assignment Jacobian]
\label{lem:quant-assign-jac}
Let $F$ update exactly the distinct coordinates
$\vec r=(r_1,\ldots,r_m)$:
\[
  F^i(\sigma)=\sigma^i\quad(i\notin\vec r),
  \qquad
  F^{r_a}(\sigma)=\psi_a(\sigma).
\]
Let
$E_{\vec r}=[e_{r_1}|\cdots|e_{r_m}]\in\R^{D\times m}$.  Then
\[
  DF=I_D+E_{\vec r}(D\psi-E_{\vec r}^{\top}).
\]
Consequently
\[
  \|DF\|_{\op,C^0}
  \le 1+\|D\psi-E_{\vec r}^{\top}\|_{\op,C^0}.
\]
If $L_\psi\ge\|D\psi\|_{\op,C^0}$, then also
\[
  \|DF\|_{\op,C^0}\le \sqrt{1+L_\psi^2}.
\]
\end{lemma}

\begin{proof}
Fix $\sigma$ and a tangent vector $v$.  The non-updated coordinates of
$DF_{\sigma}v$ are those of $v$, and its updated coordinates are $D\psi(\sigma)v$,
so
\[
  DF_{\sigma}v=(I_D-E_{\vec r}E_{\vec r}^{\top})v+E_{\vec r}D\psi(\sigma)v
       =\bigl(I_D+E_{\vec r}(D\psi(\sigma)-E_{\vec r}^{\top})\bigr)v.
\]
For a unit vector $v$, the triangle inequality and
$\|E_{\vec r}\|_{\op}=1$ give
\[
  \|DF_{\sigma}v\|
  \le \|v\|+\|E_{\vec r}\|_{\op}\,\|(D\psi(\sigma)-E_{\vec r}^{\top})v\|
  \le 1+\|D\psi-E_{\vec r}^{\top}\|_{\op,C^0}.
\]
For the second bound, the two summands are supported on complementary
coordinate subspaces, and $I_D-E_{\vec r}E_{\vec r}^{\top}$ is an
orthogonal projection, so for a unit vector $v$,
\begin{align*}
  \|DF_{\sigma}v\|^2
  &= \|(I_D-E_{\vec r}E_{\vec r}^{\top})v\|^2+\|E_{\vec r}D\psi(\sigma)v\|^2 && \text{(orthogonality)}\\
  &\le \|v\|^2+\|D\psi(\sigma)\|_{\op}^2\,\|v\|^2 && \text{(projection, $\|E_{\vec r}\|_{\op}=1$)}\\
  &\le 1+L_\psi^2.
\end{align*}
Taking the supremum over $\sigma$ and unit $v$ proves both bounds.
\end{proof}

\subsection{Solve Constants}
\label{app:quant-solve-cert}

Throughout this appendix we work under the range/contraction assumption
of \Cref{ass:quant-solve}, with the derivative bounds of
\Cref{def:quant-solve-bounds}, the residual bounds of
\Cref{ass:quant-residual}, and the assertion-sensitivity constants of
\Cref{ass:quant-assertion} for the $\asolve$ command $(C,A)$.
Here $C\equiv\vec x\approxassign\ASol{\vec x}{\vec\xi}{\vec G}$ updates the
coordinates $\vec r=(r_1,\ldots,r_m)$ of \Cref{ass:quant-assertion}.
For a state $\sigma\in\Kc$, we write
$\sigma^{\vec r}=(\sigma^{r_1},\ldots,\sigma^{r_m})$ for its updated coordinates,
i.e., the value of the anchor $\vec x$ at $\sigma$.
We abbreviate $\partial_{\sigma^u}$ as $\partial_u$.

\begin{definition}[Derived solve constants]
\label{def:quant-solve-derived}
With these bounds and constants, define
\[
  \varepsilon_U\triangleq\frac{\delta}{1-\rho},
  \qquad
  \sigma_U\triangleq
  \frac{\delta_1}{1-\rho}
  +
  \left(
    \frac{L_{\xi u}}{(1-\rho)^2}
    +
    \frac{L_{\xi\xi}L_u}{(1-\rho)^3}
  \right)\delta,
\]
\[
  \tilde\sigma\triangleq\sqrt{mD}\,\sigma_U,
  \qquad
 \Lambda_{\mathrm{solve}}\triangleq
  1+\frac{L_\nabla+\rho}{1-\rho}+\tilde\sigma.
\]
\end{definition}

\begin{lemma}[Solve Jacobian and amplification]
\label{lem:quant-solve-amp}
Under these solve assumptions and bounds, let
$U(\sigma)=\sigma[\vec x\leftarrow\varphi(\sigma)]$ be the exact update
and $\hat U(\sigma)=\sigma[\vec x\leftarrow\hat\varphi(\sigma)]$ be the
implemented update.  If
\[
  \sup_{j=1,\ldots,D}
  \|\partial_{\sigma^j}\hat\varphi
    -\partial_{\sigma^j}\varphi\|_{C^0}
  \le \sigma_U,
\]
then
\[
  \|D_{\sigma}\hat U\|_{\op,C^0}\le\Lambda_{\mathrm{solve}},
  \qquad
  \Amp_k(\hat U)\le\Lambda_{\mathrm{solve}}^k.
\]
\end{lemma}

\begin{proof}
Write $A=h\,\partial_{\vec\xi}\vec G(\varphi;\sigma)$.  By the contraction
hypothesis, $\|A\|_{\op}\le\rho<1$, so
$\|(I-A)^{-1}\|_{\op}\le(1-\rho)^{-1}$.  Differentiating the exact
fixpoint equation $\varphi=\sigma^{\vec r}+h\vec G(\varphi;\sigma)$ with
respect to the state gives
\[
  D_{\sigma}\varphi=E_{\vec r}^{\top}+A\,D_{\sigma}\varphi+h\,D_{\sigma}\vec G,
  \qquad\text{so}\qquad
  (I-A)(D_{\sigma}\varphi-E_{\vec r}^{\top})=h\,D_{\sigma}\vec G+A\,E_{\vec r}^{\top}.
\]
Using $\|h\,D_{\sigma}\vec G\|_{\op}\le L_\nabla$ and
$\|E_{\vec r}^{\top}\|_{\op}=1$,
\[
  \|D_{\sigma}\varphi-E_{\vec r}^{\top}\|_{\op}
  \le \|(I-A)^{-1}\|_{\op}\bigl(\|h\,D_{\sigma}\vec G\|_{\op}+\|A\|_{\op}\|E_{\vec r}^{\top}\|_{\op}\bigr)
  \le \frac{L_\nabla+\rho}{1-\rho}.
\]
Each of the $D$ columns of $D_{\sigma}\hat\varphi-D_{\sigma}\varphi$ has Euclidean
norm at most $\sigma_U$, so
\[
  \|D_{\sigma}\hat\varphi-D_{\sigma}\varphi\|_{\op}
  \le \|D_{\sigma}\hat\varphi-D_{\sigma}\varphi\|_{\mathrm F}
  \le \sqrt{D}\,\sigma_U
  \le \sqrt{mD}\,\sigma_U=\tilde\sigma .
\]
By \Cref{lem:quant-assign-jac} with $\psi=\hat\varphi$ and the
triangle inequality,
\begin{align*}
  \|D_{\sigma}\hat U\|_{\op,C^0}
  &\le 1+\|D_{\sigma}\hat\varphi-E_{\vec r}^{\top}\|_{\op,C^0}\\
  &\le 1+\|D_{\sigma}\varphi-E_{\vec r}^{\top}\|_{\op,C^0}
        +\|D_{\sigma}\hat\varphi-D_{\sigma}\varphi\|_{\op,C^0}\\
  &\le 1+\frac{L_\nabla+\rho}{1-\rho}+\tilde\sigma
   = \Lambda_{\mathrm{solve}}.
\end{align*}
The Jacobian bound of \Cref{lem:quant-amp-basic} then gives
$\Amp_k(\hat U)\le\|D_{\sigma}\hat U\|_{\op,C^0}^k\le\Lambda_{\mathrm{solve}}^k$.
\end{proof}

\subsection{Assertion Defects}
\label{app:quant-defect}

The \textsc{Solve} rule uses $\eta$ in the form
$\eta(A)$, evaluated at the derived constants of
\Cref{def:quant-solve-derived}.  We first define a generic perturbation
functional for two maps $F,G\colon\Kc\to\Kc'$ that agree on all
coordinates except $\vec r$.  The map $G$ is the exact/background update
used for the norms below.

\begin{definition}[Assertion perturbation functional]
\label{def:quant-eta}
Fix maps $F,G\colon\Kc\to\Kc'$, updated coordinates $\vec r$, and
numbers $\varepsilon,\tilde\sigma,M$.  Let $A$ be an assertion with
$\depth(A)\le1$ (\Cref{def:quant-depth}) satisfying the
assertion-sensitivity bounds in \Cref{ass:quant-assertion}.
Define
$\eta(A;\varepsilon,\tilde\sigma,M)$ inductively, with background norms
computed after the exact/background map $G$:
\[
\begin{aligned}
  \eta(f;\varepsilon,\tilde\sigma,M)
    &\triangleq L_f\varepsilon,\\
  \eta(df;\varepsilon,\tilde\sigma,M)
    &\triangleq M H_f\varepsilon+R_f^{\vec r}\tilde\sigma,\\
  \eta(cA;\varepsilon,\tilde\sigma,M)
    &\triangleq |c|\,\eta(A;\varepsilon,\tilde\sigma,M),\\
  \eta(A_1+A_2;\varepsilon,\tilde\sigma,M)
    &\triangleq \eta(A_1;\varepsilon,\tilde\sigma,M)
      +\eta(A_2;\varepsilon,\tilde\sigma,M),\\
  \eta(A_1\wedge A_2;\varepsilon,\tilde\sigma,M)
    &\triangleq
    \binom{p+q}{p}
    \bigl(\eta_1B_2+B_1\eta_2+\eta_1\eta_2\bigr),
\end{aligned}
\]
where $p=\degg(A_1)$, $q=\degg(A_2)$,
$\eta_i=\eta(A_i;\varepsilon,\tilde\sigma,M)$, and
$B_i=\|G^\star\sem{A_i}\|_*$.  In the scalar-multiple clause, $c$ is a
fixed scalar coefficient.  For an assertion $dB$ whose body $B$ is not
a scalar atom, first use linearity and the Leibniz rule to push $d$
down to scalar atoms, and then apply the clauses above.
\end{definition}

Using the derived constants of \Cref{def:quant-solve-derived}, we
abbreviate
\[
  \eta(A)
  \triangleq
  \eta(A;\varepsilon_U,\tilde\sigma,\Lambda_{\mathrm{solve}}).
\]

\begin{lemma}[Wedge perturbation]
\label{lem:quant-wedge-pert}
If
$\|\hat\alpha-\alpha\|_*\le\eta_1$ and
$\|\hat\beta-\beta\|_*\le\eta_2$, with
$\alpha,\hat\alpha\in\Omega^p(\Kc)$ and
$\beta,\hat\beta\in\Omega^q(\Kc)$, then
\[
  \|\hat\alpha\wedge\hat\beta-\alpha\wedge\beta\|_*
  \le
  \binom{p+q}{p}
  (\eta_1\|\beta\|_*+\|\alpha\|_*\eta_2+\eta_1\eta_2).
\]
\end{lemma}

\begin{proof}
Write $\Delta_\alpha=\hat\alpha-\alpha$ and
$\Delta_\beta=\hat\beta-\beta$.  For $\xi\in\Omega^p$ and
$\zeta\in\Omega^q$, the alternating-sum definition of the wedge product
gives $\|\xi\wedge\zeta\|_*\le\binom{p+q}{p}\|\xi\|_*\|\zeta\|_*$.
Hence
\begin{align*}
  \|\hat\alpha\wedge\hat\beta-\alpha\wedge\beta\|_*
  &= \|\Delta_\alpha\wedge\beta+\alpha\wedge\Delta_\beta
      +\Delta_\alpha\wedge\Delta_\beta\|_* && \text{(bilinearity)}\\
  &\le \binom{p+q}{p}
      \bigl(\|\Delta_\alpha\|_*\|\beta\|_*+\|\alpha\|_*\|\Delta_\beta\|_*
      +\|\Delta_\alpha\|_*\|\Delta_\beta\|_*\bigr)\\
  &\le \binom{p+q}{p}
      (\eta_1\|\beta\|_*+\|\alpha\|_*\eta_2+\eta_1\eta_2).
\end{align*}
\end{proof}

\begin{theorem}[Assertion defect under map perturbation]
\label{thm:quant-map-pert}
For a matrix-valued map $Q\colon\Kc\to\R^{m\times n}$, write
\[
  \|Q\|_{\max,C^0}\triangleq\sup_{\sigma\in\Kc}\max_{i,j}|Q_{ij}(\sigma)|.
\]
Let $F,G\colon\Kc\to\Kc'$ be smooth maps that agree outside the distinct
coordinate tuple $\vec r=(r_1,\ldots,r_m)$ and satisfy
\[
  \|F^{\vec r}-G^{\vec r}\|_{C^0}\le\varepsilon,
  \qquad
  \|D_{\sigma}F-D_{\sigma}G\|_{\max,C^0}\le\varepsilon_D.
\]
Let $M\ge\|D_{\sigma}F\|_{\op,C^0}$ and set
$\tilde\sigma=\sqrt{mD}\varepsilon_D$.  If $A$ has the
assertion-sensitivity bounds used in \Cref{def:quant-eta}, then
\[
  \|F^\star\sem A-G^\star\sem A\|_*
  \le
  \eta(A;\varepsilon,\tilde\sigma,M).
\]
\end{theorem}

\begin{proof}
By induction on $A$, following the clauses of \Cref{def:quant-eta}.

\emph{Scalar atom $f$.}  Since $F$ and $G$ differ only in the
coordinates $\vec r$,
$\|F-G\|_{C^0}=\|F^{\vec r}-G^{\vec r}\|_{C^0}\le\varepsilon$, so
\[
  \|F^\star f-G^\star f\|_*
  =\sup_{\sigma\in\Kc}|f(F(\sigma))-f(G(\sigma))|
  \le L_f\,\|F-G\|_{C^0}
  \le L_f\varepsilon .
\]

\emph{Differential $df$.}  By the chain rule,
\[
  F^\star df-G^\star df
  =d(f\circ F)-d(f\circ G)
  =\underbrace{\bigl((D_{\sigma}f)\circ F-(D_{\sigma}f)\circ G\bigr)D_{\sigma}F}_{(\mathrm{i})}
  +\underbrace{\bigl((D_{\sigma}f)\circ G\bigr)(D_{\sigma}F-D_{\sigma}G)}_{(\mathrm{ii})}.
\]
Since $H_f$ bounds the Hessian of $f$ and
$\|D_{\sigma}F\|_{\op,C^0}\le M$,
\[
  \|(\mathrm{i})\|_*
  \le \sup_{\sigma\in\Kc}\|(D_{\sigma}f)(F(\sigma))-(D_{\sigma}f)(G(\sigma))\|\,\|D_{\sigma}F\|_{\op}
  \le H_f\,\varepsilon\,M .
\]
Only the rows of $D_{\sigma}F-D_{\sigma}G$ indexed by $\vec r$ are nonzero, and each
entry is at most $\varepsilon_D$, so for $\|v\|\le1$ the vector
$(D_{\sigma}F-D_{\sigma}G)v$ lies in the updated coordinates and has norm at most
$\sqrt{mD}\,\varepsilon_D=\tilde\sigma$.  Pairing it with $D_{\sigma}f$ therefore
only involves $D_{\sigma}f|_{\vec x}$, and
\[
  \|(\mathrm{ii})\|_*
  \le \|D_{\sigma}f|_{\vec x}\|_{C^0}\,\tilde\sigma
  \le R_f^{\vec r}\tilde\sigma .
\]
Together,
$\|F^\star df-G^\star df\|_*\le MH_f\varepsilon+R_f^{\vec r}\tilde\sigma
=\eta(df;\varepsilon,\tilde\sigma,M)$.

\emph{Scalar multiples and sums.}  By linearity of pullback,
\begin{gather*}
  \|F^\star\sem{cA}-G^\star\sem{cA}\|_*
  =|c|\,\|F^\star\sem A-G^\star\sem A\|_*,\\
  \|F^\star\sem{A_1+A_2}-G^\star\sem{A_1+A_2}\|_*
  \le\sum_{j=1,2}\|F^\star\sem{A_j}-G^\star\sem{A_j}\|_*,
\end{gather*}
and the induction hypothesis bounds the right-hand sides by the
corresponding clauses of \Cref{def:quant-eta}.

\emph{Wedges.}  Since pullback commutes with $\wedge$,
\Cref{lem:quant-wedge-pert} applies with
$\hat\alpha=F^\star\sem{A_1}$, $\alpha=G^\star\sem{A_1}$,
$\hat\beta=F^\star\sem{A_2}$, $\beta=G^\star\sem{A_2}$, and $\eta_1,\eta_2$
from the induction hypothesis; its bound is the wedge clause of
\Cref{def:quant-eta}, with $B_i=\|G^\star\sem{A_i}\|_*$.

Finally, since $\depth(A)\le1$, every $dB$ whose body $B$ is not a
scalar atom reduces by linearity and the Leibniz rule to the cases above.
\end{proof}

\subsection{Residuals and the \textsc{Solve} Rule}
\label{app:quant-solve}

\begin{lemma}[State error from residual]
\label{lem:quant-c0}
Under these solve assumptions and bounds, let $U$ be the exact update using
$\varphi$ and let $\hat U=\sem C$ be the implemented update using
$\hat\varphi$.  Then
\[
  \|\hat U-U\|_{C^0}
  =
  \|\hat\varphi-\varphi\|_{C^0}
  \le\varepsilon_U.
\]
\end{lemma}

\begin{proof}
The updates $U$ and $\hat U$ agree outside the coordinates $\vec r$,
where their values are $\varphi$ and $\hat\varphi$, so
$\|\hat U-U\|_{C^0}=\|\hat\varphi-\varphi\|_{C^0}$.  Fix $\sigma$ and write
$T_{\sigma}(\vec\xi)=T(\vec\xi;\sigma)$.  Since $\varphi=T_{\sigma}(\varphi)$,
$\hat\varphi=T_{\sigma}(\hat\varphi)+\mathcal R$, and $T_{\sigma}$ is a contraction
with rate $\rho$,
\[
  \|\hat\varphi-\varphi\|
  =\|T_{\sigma}(\hat\varphi)-T_{\sigma}(\varphi)+\mathcal R\|
  \le\rho\,\|\hat\varphi-\varphi\|+\|\mathcal R\|
  \le\rho\,\|\hat\varphi-\varphi\|+\delta .
\]
Rearranging gives
$\|\hat\varphi-\varphi\|\le\delta/(1-\rho)=\varepsilon_U$, and taking
the supremum over $\sigma$ proves the claim.
\end{proof}

\begin{lemma}[Derivative error from residual]
\label{lem:quant-c1}
Under these solve assumptions and bounds, uniformly in each state
coordinate direction $u$,
\[
  \|\partial_u\hat\varphi
    -\partial_u\varphi\|_{C^0}
  \le\sigma_U.
\]
\end{lemma}

\begin{proof}
Fix $\sigma$ and a coordinate direction $u$, and abbreviate
$A=\partial_{\vec\xi}T(\varphi;\sigma)$,
$\hat A=\partial_{\vec\xi}T(\hat\varphi;\sigma)$,
$b=\partial_uT(\varphi;\sigma)$, and
$\hat b=\partial_uT(\hat\varphi;\sigma)$.  Differentiating
$\varphi=T(\varphi;\sigma)$ and
$\hat\varphi=T(\hat\varphi;\sigma)+\mathcal R$ in direction $u$ gives
\[
  (I-A)\,\partial_u\varphi=b,
  \qquad
  (I-\hat A)\,\partial_u\hat\varphi=\hat b+\partial_u\mathcal R,
\]
and both inverses have norm at most $(1-\rho)^{-1}$.  Solving and
subtracting,
\begin{align*}
  \partial_u\hat\varphi-\partial_u\varphi
  &=(I-\hat A)^{-1}(\hat b+\partial_u\mathcal R)-(I-A)^{-1}b\\
  &=(I-\hat A)^{-1}(\hat b-b+\partial_u\mathcal R)
    +\bigl((I-\hat A)^{-1}-(I-A)^{-1}\bigr)b\\
  &=(I-\hat A)^{-1}(\hat b-b+\partial_u\mathcal R)
    +(I-\hat A)^{-1}(\hat A-A)(I-A)^{-1}b .
\end{align*}
By \Cref{lem:quant-c0}, $\|\hat\varphi-\varphi\|\le\delta/(1-\rho)$, so
$\|\hat b-b\|\le L_{\xi u}\delta/(1-\rho)$ and
$\|\hat A-A\|_{\op}\le L_{\xi\xi}\delta/(1-\rho)$.  With
$\|\partial_u\mathcal R\|\le\delta_1$ and $\|b\|\le L_u$,
\begin{align*}
  \|\partial_u\hat\varphi-\partial_u\varphi\|
  &\le\frac{1}{1-\rho}\Bigl(\frac{L_{\xi u}\delta}{1-\rho}+\delta_1\Bigr)
    +\frac{1}{1-\rho}\cdot\frac{L_{\xi\xi}\delta}{1-\rho}\cdot\frac{L_u}{1-\rho}\\
  &=\frac{\delta_1}{1-\rho}
    +\Bigl(\frac{L_{\xi u}}{(1-\rho)^2}+\frac{L_{\xi\xi}L_u}{(1-\rho)^3}\Bigr)\delta
   =\sigma_U .
\end{align*}
Taking the supremum over $\sigma$ and $u$ proves the claim.
\end{proof}

\begin{lemma}[Fixpoint residuals]
\label{lem:quant-picard}
Assume, in addition to the standing solve assumptions, that the
compact set $\Xi\subseteq\R^m$ of \Cref{def:quant-solve-bounds} is
convex (e.g.\ a product of intervals), contains the seed $\sigma^{\vec r}$
for every $\sigma\in\Kc$, and is invariant under the stage map:
$T(\Xi;\sigma)\subseteq\Xi$ for all $\sigma\in\Kc$.  Let
$\vec\xi_0=\sigma^{\vec r}$ and
$\vec\xi_{n+1}=T(\vec\xi_n;\sigma)$, and let
$\hat\varphi=\vec\xi_k$.  Define
\[
  E_0\triangleq\|\sigma^{\vec r}-T(\sigma^{\vec r};\sigma)\|_{C^0},
  \qquad
  D_0\triangleq\sup_u
  \|\partial_u(\sigma^{\vec r}-T(\sigma^{\vec r};\sigma))\|_{C^0}.
\]
Then
\[
  \delta\le \rho^k E_0.
\]
Moreover, with
$P\triangleq\sup_u\|\partial_u \sigma^{\vec r}\|_{C^0}+L_u/(1-\rho)$,
\[
  \delta_1
  \le
  \rho^kD_0
  +
  k\rho^{k-1}(L_{\xi\xi}P+L_{\xi u})E_0.
\]
If the kernel is affine in $\vec\xi$, so
$L_{\xi\xi}=L_{\xi u}=0$, then $\delta_1\le\rho^kD_0$.
\end{lemma}

\begin{proof}
By the seed and invariance hypotheses, every iterate $\vec\xi_n$ lies
in $\Xi$; since $\Xi$ is convex, the derivative bounds of
\Cref{ass:quant-solve} and \Cref{def:quant-solve-bounds} integrate
along the segments between iterates.  In particular, $T(\cdot\,;\sigma)$ is
$\rho$-Lipschitz along the iteration.  Fix $\sigma$ and write
$e_n\triangleq\vec\xi_n-\vec\xi_{n+1}$.

\emph{Value residual.}  The residual after $k$ steps is
$\mathcal R=\vec\xi_k-T(\vec\xi_k)=e_k$, and for every $n$,
\[
  \|e_n\|
  =\|T(\vec\xi_{n-1})-T(\vec\xi_n)\|
  \le\rho\,\|e_{n-1}\|
  \le\cdots
  \le\rho^n\|e_0\|
  =\rho^n\|\sigma^{\vec r}-T(\sigma^{\vec r};\sigma)\|
  \le\rho^nE_0 .
\]
Taking $n=k$ and the supremum over $\sigma$ gives $\delta\le\rho^kE_0$.

\emph{Derivative residual.}  Fix a direction $u$ and write
$d_n\triangleq\partial_u\vec\xi_n-\partial_u\vec\xi_{n+1}$,
$A_n\triangleq\partial_{\vec\xi}T(\vec\xi_n)$, and
$b_n\triangleq\partial_uT(\vec\xi_n)$, so that
$\|A_n\|_{\op}\le\rho$ and $\|b_n\|\le L_u$.  Differentiating
$\vec\xi_{n+1}=T(\vec\xi_n;\sigma)$ gives
$\partial_u\vec\xi_{n+1}=A_n\,\partial_u\vec\xi_n+b_n$, and induction
on $n$ gives
\[
  \|\partial_u\vec\xi_n\|
  \le\rho^n\|\partial_u \sigma^{\vec r}\|+\frac{1-\rho^n}{1-\rho}L_u
  \le P .
\]
Subtracting the recurrences at $n$ and $n-1$,
\begin{align*}
  d_n
  &=(A_{n-1}\partial_u\vec\xi_{n-1}+b_{n-1})-(A_n\partial_u\vec\xi_n+b_n)\\
  &=A_n d_{n-1}+(A_{n-1}-A_n)\partial_u\vec\xi_{n-1}+(b_{n-1}-b_n).
\end{align*}
The bounds on the second derivatives of $T$ give
$\|A_{n-1}-A_n\|_{\op}\le L_{\xi\xi}\|e_{n-1}\|$ and
$\|b_{n-1}-b_n\|\le L_{\xi u}\|e_{n-1}\|$, so
\[
  \|d_n\|
  \le\rho\,\|d_{n-1}\|+(L_{\xi\xi}P+L_{\xi u})\|e_{n-1}\|
  \le\rho\,\|d_{n-1}\|+(L_{\xi\xi}P+L_{\xi u})\rho^{n-1}\|e_0\| .
\]
Unrolling this recurrence,
\[
  \|d_k\|
  \le\rho^k\|d_0\|+\sum_{n=1}^{k}\rho^{k-n}(L_{\xi\xi}P+L_{\xi u})\rho^{n-1}\|e_0\|
  =\rho^k\|d_0\|+k\rho^{k-1}(L_{\xi\xi}P+L_{\xi u})\|e_0\| .
\]
Since $\partial_u\mathcal R=d_k$, $\|d_0\|\le D_0$, and
$\|e_0\|\le E_0$, taking suprema over $\sigma$ and $u$ proves the derivative
bound.  If $L_{\xi\xi}=L_{\xi u}=0$, the sum vanishes and
$\delta_1\le\rho^kD_0$.
\end{proof}

\begin{theorem}[Soundness of \textsc{Solve}]
\label{thm:quant-solve-sound}
Under the range/contraction assumption of \Cref{ass:quant-solve}, the
derivative bounds of \Cref{def:quant-solve-bounds}, the residual bounds
of \Cref{ass:quant-residual}, and the assertion-sensitivity constants of
\Cref{ass:quant-assertion} for $(C,A)$, the rule
\textsc{Solve} of \Cref{sec:quant} is sound:
\[
  \models_{\eta(A)}
  \{A[\QSol{\vec x}{\vec\xi}{\vec G}/\vec x]\}\,
  C\,\{A\},
  \qquad
  \Amp_k(\sem C)\le\Lambda_{\mathrm{solve}}^k.
\]
\end{theorem}

\begin{proof}
Let $U$ be the exact update using $\varphi$ and $\hat U=\sem C$ be the
implemented update using $\hat\varphi$.  By
\Cref{lem:quant-c0,lem:quant-c1},
\[
  \|\hat U-U\|_{C^0}\le\varepsilon_U,
  \qquad
  \|D_{\sigma}\hat U-D_{\sigma}U\|_{\max,C^0}\le\sigma_U .
\]
The solve expression denotes the exact fixpoint $\varphi$, so the
substitution lemma (\Cref{lem:subst-pullback}) gives
$U^\star\sem A=\sem{A[\QSol{\vec x}{\vec\xi}{\vec G}/\vec x]}$.  Hence
\begin{align*}
  \bigl\|\sem C^\star\sem A-\sem{A[\QSol{\vec x}{\vec\xi}{\vec G}/\vec x]}\bigr\|_*
  &=\|\hat U^\star\sem A-U^\star\sem A\|_* && \text{(substitution lemma)}\\
  &\le\eta(A;\varepsilon_U,\tilde\sigma,\Lambda_{\mathrm{solve}}) && \text{(\Cref{thm:quant-map-pert})}\\
  &=\eta(A),
\end{align*}
where \Cref{thm:quant-map-pert} is applied with $F=\hat U$, $G=U$,
$\varepsilon=\varepsilon_U$, $\varepsilon_D=\sigma_U$, and
$M=\Lambda_{\mathrm{solve}}$.  Its hypothesis
$M\ge\|D_{\sigma}\hat U\|_{\op,C^0}$ is \Cref{lem:quant-solve-amp}, whose
hypothesis is \Cref{lem:quant-c1}; the same lemma gives the
amplification bound $\Amp_k(\sem C)\le\Lambda_{\mathrm{solve}}^k$.
\end{proof}
\begin{figure}
\begin{mathpar}
\inferrule[\textsc{Sum}]{
  \vdash_{\varepsilon_j,\Lambda}\{A_j\}\,C\,\{B_j\}\quad(j=1,2)
}{
  \vdash_{\varepsilon_1+\varepsilon_2,\,\Lambda}
  \{A_1+A_2\}\,C\,\{B_1+B_2\}
}
\and
\inferrule[\textsc{Wedge}]{
  \vdash_{\varepsilon_j,\Lambda_C^{k_j}}\{A_j\}\,C\,\{B_j\}\quad(j=1,2)
  \\
  \Lambda_C\ge\|D_{\sigma}\sem C\|_{\op,C^0}
}{
  \vdash_{\varepsilon_w,\,\Lambda_C^{k_1+k_2}}
  \{A_1\wedge A_2\}\,C\,\{B_1\wedge B_2\}
}
\end{mathpar}
where
\[
  \varepsilon_w\triangleq
  \binom{k_1+k_2}{k_1}
  \bigl(
    \varepsilon_1\|A_2\|_*
    +\|A_1\|_*\varepsilon_2
    +\varepsilon_1\varepsilon_2
  \bigr).
\]
  \caption{Omitted Rules for \qlogic}
    \label{fig:qrules2}
\end{figure}
\subsection{Composite Rule Soundness}
\label{app:quant-rules}

\begin{theorem}[Composite quantitative rules]
\label{thm:quant-composite-sound}
The \textsc{Seq}, \textsc{For}, \textsc{Sum}, and
\textsc{Wedge} rules in \Cref{sec:quant} and \Cref{fig:qrules2} are sound.
\end{theorem}

\begin{proof}
For \textsc{Seq}, write $F_1=\sem{C_1}\colon\Kc\to\Kc'$ and
$F_2=\sem{C_2}\colon\Kc'\to\Kc''$, and let
$E_2\triangleq F_2^\star\sem R-\sem Q$, so $\|E_2\|_*\le\varepsilon_2$.
Then
\begin{align*}
  \|\sem{C_1;C_2}^\star\sem R-\sem P\|_*
  &=\|F_1^\star(F_2^\star\sem R)-\sem P\|_* && \text{(functoriality)}\\
  &=\|(F_1^\star\sem Q-\sem P)+F_1^\star E_2\|_* && \text{(definition of $E_2$)}\\
  &\le\|F_1^\star\sem Q-\sem P\|_*+\Amp_k(F_1)\,\|E_2\|_* && \text{(\Cref{lem:quant-amp-basic})}\\
  &\le\varepsilon_1+\Lambda_1\varepsilon_2 ,
\end{align*}
and, by the composition bound of \Cref{lem:quant-amp-basic},
\[
  \Amp_k(F_2\circ F_1)\le\Amp_k(F_1)\Amp_k(F_2)\le\Lambda_1\Lambda_2 .
\]

For \textsc{For}, let $\Kc_t$ be the region at iteration $t$, so the
body maps $\Kc_t$ into $\Kc_{t+1}$.  Write $P_t$ for the first $t$
iterations of the loop
and $E_t\triangleq\sum_{s=0}^{t-1}\Lambda^s\varepsilon_s$.  We show
$\models_{E_t,\Lambda^t}\{A[0/i]\}\,P_t\,\{A[t/i]\}$ by induction on
$t$.  For $t=0$, $P_0$ is the identity, $E_0=0$, and $\Lambda^0=1$.
For $t<T$, the \textsc{Seq} case applied to the induction hypothesis and
the premise at time $t$ gives the indices
\[
  E_t+\Lambda^t\varepsilon_t=E_{t+1},
  \qquad
  \Lambda^t\cdot\Lambda=\Lambda^{t+1}.
\]
Taking $t=T$ gives the conclusion of \textsc{For}.

For \textsc{Sum}, by linearity of pullback and the triangle inequality,
\[
  \|\sem C^\star\sem{B_1+B_2}-\sem{A_1+A_2}\|_*
  =\|(\sem C^\star\sem{B_1}-\sem{A_1})+(\sem C^\star\sem{B_2}-\sem{A_2})\|_*
  \le\varepsilon_1+\varepsilon_2,
\]
and the amplification index is unchanged because the command is the
same.

For \textsc{Wedge}, set
$\Delta_j=\sem C^\star\sem{B_j}-\sem{A_j}$, so
$\|\Delta_j\|_*\le\varepsilon_j$.  Since pullback commutes with
$\wedge$,
\begin{align*}
  \|\sem C^\star\sem{B_1\wedge B_2}-\sem{A_1\wedge A_2}\|_*
  &=\|(\sem{A_1}+\Delta_1)\wedge(\sem{A_2}+\Delta_2)
     -\sem{A_1}\wedge\sem{A_2}\|_*\\
  &\le\binom{k_1+k_2}{k_1}
     \bigl(\varepsilon_1\|A_2\|_*+\|A_1\|_*\varepsilon_2
     +\varepsilon_1\varepsilon_2\bigr)
   =\varepsilon_w ,
\end{align*}
by \Cref{lem:quant-wedge-pert}.  The amplification side condition
follows from \Cref{lem:quant-amp-basic}: if
$\Lambda_C\ge\|D_{\sigma}\sem C\|_{\op,C^0}$, then
$\Amp_{k_1+k_2}(\sem C)\le\Lambda_C^{k_1+k_2}$.
\end{proof}

\subsection{Soundness of \qlogic}
\label{app:quant-sound}

\begin{proof}[Proof of \Cref{thm:quant-sound}]
Fix a valuation $\nu$ of $\Delta$.  We prove a stronger claim: every
judgment $\vdash_{\varepsilon',\Lambda'}\{A'\}\,C'\,\{B'\}$ in the
derivation is valid at $\nu$ on every compact $\Kc'\subseteq\overline{\Kc}$
from which $C'$ runs when $C$ is executed from $\Kc$.  The theorem is
the case of the root judgment with $\Kc'=\Kc$.  Each such $\sem{C'}_\nu$
maps $\Kc'$ into $\overline{\Kc}$, and each constant of the derivation is
a supremum over $\overline{\Kc}$, so it also bounds the corresponding
quantity on $\Kc'$.  We proceed by induction on the derivation.

\emph{\textsc{Assign}.}  The command $\vec x:=\vec e$ denotes the update
$F$ with $F^{\vec r}=\sem{\vec e}_\nu$.  By \Cref{lem:subst-pullback},
$F^*\sem A_\nu=\sem{A[\vec e/\vec x]}_\nu$, so the defect is $0$.  Since
$L_e\ge\Lip(\vec e)$, $\|D\sem{\vec e}_\nu\|_{\op,C^0}\le L_e$, so
\Cref{lem:quant-assign-jac} gives $\|DF\|_{\op,C^0}\le\sqrt{1+L_e^2}$,
and \Cref{lem:quant-amp-basic} gives
$\Amp_k(F)\le(1+L_e^2)^{k/2}$.

\emph{\textsc{Solve}.}  Immediate from \Cref{thm:quant-solve-sound}.

\emph{\textsc{Seq}, \textsc{For}, \textsc{Sum}, \textsc{Wedge}.}  For
\textsc{Seq}, the induction hypothesis applies to $C_1$ on $\Kc'$ and to
$C_2$ on the compact set $\sem{C_1}_\nu(\Kc')\subseteq\overline{\Kc}$;
for \textsc{For}, it applies to the premise at iteration $t$ on the
image of $\Kc'$ under the first $t$ iterations.  In each case
\Cref{thm:quant-composite-sound} combines the premises into the
conclusion.

Since $\nu$ was arbitrary,
$\Delta\models_{\varepsilon,\Lambda}\{A\}\,C\,\{B\}$ on $\Kc$.
\end{proof}

\fi

\ifdefined\QuantitativeLogicAnyAppendix\else

The logic \logic presented so far treats each statement as if it were
computed exactly.  Concretely, the semantics of $\mathsf{solve}$ assume that the
solver computes the \emph{exact} fixpoint.  In practice, iterative solvers are
terminated after finitely many steps and produce only an approximation of the
ideal value.  Errors in the fixpoint interact with differential forms in nontrivial ways. To understand these errors in more detail, let us first examine their source.





\subsection{Error Semantics of Solve}
\label{subsec:quant-solve-sem}
In \logic, an implicit step is the assignment
\(
  \vec x:=\QSol{\vec x}{\vec\xi}{\vec G},
\)
whose right-hand side denotes the exact fixpoint of the stage equation. To model the behavior of an implemented solver, \qlogic adds a separate \emph{approximate solve} command:
 \[ \vec x\approxassign\ASol{\vec x}{\vec\xi}{\vec G}.
\]
We stress that $\ASol{\vec x}{\vec\xi}{\vec G}$ is \emph{not} a standalone expression.
Here, as in \Cref{subsec:prog-model}, $\vec x=(x_1,\dots,x_m)$ is the tuple of
program variables being updated, which also serves as the anchor (\Cref{subsec:solve}). The vector $\vec\xi\in\R^m$ is the unknown, and $h$ is the fixed step size.  As in \Cref{subsec:semantics},
we denote states as $\sigma\in\R^{D}$, and
\(
  \sigma(\vec x)
  \triangleq
  \bigl(\sigma(x_1),\dots,\sigma(x_m)\bigr)
\)
for the current values of those variables. We write $\sigma^u$ for the
$u$-th coordinate of the full state and $D_\sigma$ for the derivative
with respect to the full state. At state $\sigma$, the fixpoint equation is
\(
  \vec\xi
  =
  \sigma(\vec x)+h\vec G(\vec\xi;\sigma).
\)
If we let
\[
  T(\vec\xi;\sigma)
  \triangleq
  \sigma(\vec x)+h\vec G(\vec\xi;\sigma),
\]
this equation has a unique smooth solution
$\varphi(\sigma)$, given by
\(
  \varphi(\sigma)=T(\varphi(\sigma);\sigma).
\)
In practice, to find this fixpoint, we have to call a solver that may not compute
$\varphi(\sigma)$ exactly.  The solver may run for finitely many steps and return an
approximation $\hat\varphi(\sigma)$.
To model this approximation, the $\asolve$ command denotes the implemented update map:
\[
  \sem{\vec x\approxassign\ASol{\vec x}{\vec\xi}{\vec G}}({\sigma}) \triangleq
  \sigma[\vec x\leftarrow\hat\varphi(\sigma)],
\]
which writes the computed approximation $\hat\varphi(\sigma)$ rather than the exact fixpoint $\varphi(\sigma)$.
We measure how closely the computed approximation satisfies the
fixpoint equation by the \emph{solver residual}:
\[
  \mathcal R(\sigma)\triangleq\hat\varphi(\sigma)-T(\hat\varphi(\sigma);\sigma),
\]
which is zero when $\hat\varphi(\sigma)$ is the exact fixpoint.

In this section, we introduce a new logic \qlogic that bounds how far an implemented map can move an assertion away from the ideal triple proved for the exact fixpoint in terms of the residual.  Specifically, the pullback along the exact solution may produce a different differential form than the pullback along the approximate solution. \qlogic bounds this difference. 
\subsection{Mathematical Preliminaries}
\label{subsec:quant-norms}

Throughout this section, we work with compact sets of states
$\Kc,\Kc'\subseteq\R^D$. All maps and differential forms are
defined and smooth on open neighborhoods of the relevant
compact sets. Accordingly, $\Omega^k(\Kc)$ denotes restrictions of
smooth differential $k$-forms to $\Kc$.
To quantify how error distorts a differential form, we need a notion of distance between differential forms, achieved by a type of norm called the \emph{comass norm}. We first recall some basic norms on vectors and matrices.

\begin{definition}[Vector norms]
\label{def:quant-norms}
For a vector $v=(v_1,\ldots,v_n)\in\R^n$,
\[
  \|v\|\triangleq\left(\sum_{i=1}^n v_i^2\right)^{1/2}.
\]
For a scalar $a$, this is just $\|a\|=|a|$.  
\end{definition}
Often, we want to capture the distance between matrices, rather than vectors.
This is done by the \emph{operator norm} which measures
how much a matrix stretches a vector.

\begin{definition}[Matrix and multilinear norms]
\label{def:quant-matrix-norms}
For a matrix $Q\in\R^{m\times n}$, the operator norm is the largest factor by which $Q$ can stretch a unit
vector:
\(
  \|Q\|_{\op}\triangleq\sup_{\|v\|=1}\|Qv\|.
\)
For a multilinear map
$B\colon\R^{n_1}\times\cdots\times\R^{n_\ell}\to\R^m$, the same
notation means 
\[
  \|B\|_{\op}\triangleq
  \sup_{\|v_1\|,\ldots,\|v_\ell\|\le1}\|B(v_1,\ldots,v_\ell)\|.
\]
\end{definition}

Next, we need to measure how much a map can stretch vectors and matrices across the state space.  This is done by taking the supremum of the appropriate norms over $\Kc$. 
\begin{definition}[Uniform norms]
\label{def:quant-uniform-norms}
For a map $F\colon\Kc\to\R^m$ and a matrix-valued map
$Q\colon\Kc\to\R^{m\times n}$,
\[
  \|F\|_{C^0}\triangleq\sup_{\sigma\in\Kc}\|F(\sigma)\|,
  \qquad
  \|Q\|_{\op,C^0}\triangleq\sup_{\sigma\in\Kc}\|Q(\sigma)\|_{\op}.
\]
\end{definition}

Now, we want to quantify errors between differential forms.  We
do this via the comass norm, which is the differential form analogue of an operator norm.
\begin{definition}[Comass norm~\cite{federer2014geometric}]
\label{def:quant-comass}
For a $k$-form $\omega$, the comass norm measures the largest value of
$\omega$ on unit tangent vectors:
\[
  \|\omega\|_{*,\Kc}\triangleq
  \sup_{\sigma\in\Kc}\sup_{\|v_1\|,\ldots,\|v_k\|\le1}
  |\omega_{\sigma}(v_1,\ldots,v_k)|.
\]
We omit the region subscript when it is clear from context.
For an assertion $A$, we write $\|A\|_*\triangleq\|\sem A\|_*$.
\end{definition}
Finally, to quantify how much a function's output can vary relative to changes in its input, we introduce the \emph{Lipschitz constant}.
\begin{definition}[Lipschitz constant]
\label{def:quant-lipschitz}
For a map $f \colon \Kc \to \R^m$, a constant $L \ge 0$ is a \emph{Lipschitz constant} of $f$ if $\|f(\sigma) - f(\sigma')\| \le L\|\sigma - \sigma'\|$ for all $\sigma, \sigma' \in \Kc$, in which case we write $\Lip(f) \le L$.
\end{definition}
Now, we are ready to present the logic \qlogic.
\subsection{Judgments and Validity in \qlogic}
A judgment in \qlogic has the form
\[
  \vdash_{\varepsilon,\Lambda}\{A\}\,C\,\{B\}.
\]
It records two additional pieces of information.  The \emph{defect}
$\varepsilon$ bounds how far the implemented pullback $\sem C^*\sem B$
may be from the intended precondition $\sem A$.  The \emph{amplification} $\Lambda$ bounds how much pulling back through $C$
can magnify an error introduced by a later command. 
The amplification factor is needed for composition. If $C_1$ is followed by
$C_2$, the defect introduced by $C_2$ is pulled back through $C_1$.
This pullback can increase the size of the defect, so a bound on the
defect of each command alone is not enough. The amplification factor
bounds how much this pullback can magnify the later error. We make this amplification
component precise.
\begin{definition}[Amplification factor]
\label{def:quant-amplification}
For a smooth map $F\colon\Kc\to\Kc'$, the amplification factor for $k$-forms is
\[
  \Amp_k(F)\triangleq
  \sup_{\|\omega\|_{*,\Kc'}>0}
  \frac{\|F^*\omega\|_{*,\Kc}}{\|\omega\|_{*,\Kc'}},
  \qquad \omega\in\Omega^k(\Kc').
\]
\end{definition}
Thus,
the amplification factor $\Amp_k(F)$ is the worst-case factor by
which pulling a $k$-form back along $F$ can increase its comass norm.
Now, we can define validity in \qlogic:

\begin{definition}[Validity in \qlogic]
\label{def:quant-semantic-judgment}
Let $\nu$ be a valuation of $\Delta$, let $\Kc\subseteq\R^D$
be a compact set, and let $A$ and $B$ be
assertions. The quantitative triple is
\emph{valid at $\nu$ on $\Kc$}, written
$\nu\models_{\varepsilon,\Lambda}\{A\}\,C\,\{B\}$, when
\[
  \|\sem C_\nu^*\sem B_\nu-\sem A_\nu\|_{*,\Kc}
  \le\varepsilon
  \quad\text{and}\quad
  \Amp_k\bigl(\sem C_\nu\bigr)\le\Lambda.
\]
The triple is \emph{valid in $\Delta$ on $\Kc$}, written
$\Delta\models_{\varepsilon,\Lambda}\{A\}\,C\,\{B\}$,
if it is valid on $\Kc$ for every valuation 
of $\Delta$.
\end{definition}

We leave the region $\Kc$ implicit in the notation. In practice, integrators are run from a compact set of initial conditions, and the solver is assumed to be smooth on a neighborhood of that set. The set $\Kc$ is the initial set of states from which the integrator is run.

\begin{remark}[Pseudo-symplecticity]
\label{rem:quant-pseudo-symplectic}
Our definition of validity generalizes previously studied notions of error such as \emph{pseudo-symplecticity}. 
\citet{aubry1998pseudo} define \emph{pseudo-symplecticity} as
preservation of the canonical symplectic form up to a specified order in
the step size.  Let $C$ be a
command, and let $\nu_h$ denote the valuation $\nu$ with the step size set to $h$.  For any $r>0$, if there exist constants $M,h_0>0$ such that for every $0<h<h_0$ there is an amplification bound $\Lambda$ with
\[
  \nu_h \models_{M h^r,\Lambda}\{\omega_0\}\,C\,\{\omega_0\},
\]
then from the definition of validity, we get
\[
  \|\sem{C}_{\nu_h}^*\omega_0-\omega_0\|_* \le M h^r = O(h^r),
\] 
which is the definition of pseudo-symplecticity by \citet{aubry1998pseudo}. 
\end{remark}

\subsection{Rules of \qlogic}
\label{subsec:quant-rules}
\begin{figure}
  \begin{mathpar}
\inferrule[\textsc{Assign}]{
  C\equiv \vec x:=\vec e
  \and
  L_e\ge\Lip(\vec e)
}{
  \vdash_{0,\,(1+L_e^2)^{k/2}}
  \{A[\vec e/\vec x]\}\,C\,\{A\}
}
\and
\inferrule[\textsc{Solve}]{
  C\equiv \vec x\approxassign\ASol{\vec x}{\vec\xi}{\vec G}
}{
  \vdash_{\eta(A),\,\Lambda_{\mathrm{solve}}^k}
  \{A[\QSol{\vec x}{\vec\xi}{\vec G}/\vec x]\}\,C\,\{A\}
}
\and
\inferrule[\textsc{Seq}]{
  \vdash_{\varepsilon_1,\Lambda_1}\{A_1\}\,C_1\,\{A_2\}
  \;
  \vdash_{\varepsilon_2,\Lambda_2}\{A_2\}\,C_2\,\{A_3\}
}{
  \vdash_{\varepsilon_1+\Lambda_1\varepsilon_2,\,\Lambda_1\Lambda_2}
  \{A_1\}\,C_1;C_2\,\{A_3\}
}
\inferrule[\textsc{For}]{
  \forall t<T.
  \vdash_{\varepsilon_t,\Lambda}\{A[t/i]\}\,C[t/i]\,\{A[(t+1)/i]\}
}{
  \vdash_{\sum_{t=0}^{T-1}\Lambda^t\varepsilon_t,\,\Lambda^T}
  \{A[0/i]\}\,\For{T}\,C\,\{A[T/i]\}
}
\end{mathpar}
\caption{Rules for \qlogic. All assertions are of degree $k$.}
\label{fig:rules-quant}
\end{figure}
The rules of \qlogic are presented in~\Cref{fig:rules-quant}.  
We now walk through the rules of \qlogic, which transform assertions
as in \logic while also tracking how errors propagate. 
\paragraph{Assignment Rules.}
First, we deal with the \textsc{Assign} rule. We define the following
parameter:
\begin{definition}[Explicit-assignment bound]
\label{ass:quant-assign}
For an explicit assignment $C\equiv \vec x:=\vec e$, where
$\vec x=(x_1,\ldots,x_m)$ is a tuple of distinct program variables,
we write $L_e$ for any constant satisfying
\(
  L_e\ge \Lip(\vec e).
\)
\end{definition}
Since $\vec e$ denotes a smooth map and $\Kc$ is compact, $\vec e$ has a finite
Lipschitz constant on $\Kc$.
Since explicit assignments are exact, \textsc{Assign} introduces no error. The precondition is the
syntactic pullback $A[\vec e/\vec x]$, and $\varepsilon=0$. The amplification $(1+L_e^2)^{k/2}$ bounds how much pulling a degree-$k$ postcondition back through the assignment can stretch it.

The \textsc{Solve} rule handles the $\asolve$ command, which returns approximate solutions to fixpoint equations.   The command $\vec x\approxassign\ASol{\vec x}{\vec\xi}{\vec G}$ denotes the implemented map $\hat\varphi$. However, in the precondition for the \textsc{Solve} rule, we substitute the exact $\solve$ expression
$A[\QSol{\vec x}{\vec\xi}{\vec G}/\vec x]$, which denotes the exact fixpoint $\varphi$. Thus, the precondition is the pullback of $A$ along the exact fixpoint and the index $\eta(A)$ bounds how far the pullback along $\hat\varphi$ can differ from it while $\Lambda_{\mathrm{solve}}$ bounds the amplification factor. 
To compute the terms $\eta$ and $\Lambda_{\mathrm{solve}}$, we need some assumptions on assertions and fixpoint solvers. 
The first assumption restricts the
\emph{derivative depth} of an assertion $A$.
\begin{definition}[Derivative depth]
\label{def:quant-depth}
The \emph{derivative depth} $\depth(A)$ of an assertion $A$ is the
largest number of nested exterior derivatives applied to any atom,
defined inductively:
\[
\begin{aligned}
  \depth(e) &= 0, &
  \depth(dA) &= 1+\depth(A), \\
  \depth(A_1+A_2) &= \max\bigl(\depth(A_1),\depth(A_2)\bigr), &
  \depth(A_1\wedge A_2) &= \max\bigl(\depth(A_1),\depth(A_2)\bigr).
\end{aligned}
\]
\end{definition} 

\begin{assumption}[Bounded depth]
\label{ass:quant-depth}
The postcondition $A$ of an approximate solve has $\depth(A)\le1$.
\end{assumption}

This assumption covers most geometric assertions that matter in
practice: the volume form and the symplectic form are wedge products of
coordinate differentials such as $dq_i\wedge dp_i$, so their derivative
depth is $1$.
Next, we assume there exist constants bounding how sensitive each function in the assertion is to changes in the state.
\begin{assumption}[Assertion-sensitivity constants]
\label{ass:quant-assertion}
Let $A$ be the postcondition of an approximate solve
$\vec x\approxassign\ASol{\vec x}{\vec\xi}{\vec G}$,
with derivative depth at most $1$ (\Cref{ass:quant-depth}).  Since program
variables denote coordinates on $\R^{D}$, we
write $\vec r=(r_1,\ldots,r_m)$ for the indices of the updated
coordinates, so that $\sigma(x_j)=\sigma^{r_j}$. For each scalar
atom $f$, we assume constants
\[
  \Lip(f)\le L_f,\qquad
  \|D_{\sigma}f|_{\vec x}\|_{C^0}\le R_f^{\vec r},\qquad
  \|D_{\sigma}^2f\|_{\op,C^0}\le H_f .
\]
Here $D_{\sigma}f|_{\vec x}=(\partial f/\partial x_1,\ldots,\partial f/\partial x_m)$ is the restriction of $D_{\sigma}f$ to the
updated coordinate directions $r_1,\ldots,r_m$, and $D_{\sigma}^2f$ is the Hessian of $f$, which is the matrix of second-order partial derivatives.
\end{assumption}
The Lipschitz constant $L_f$ bounds value errors in 
functions, the derivative bound $R_f^{\vec r}$ bounds first-order errors 
in $df$, and the bound $H_f$ controls how much $D_{\sigma}f$ varies
between the exact and approximate update points.
Next, we define some constants that bound the derivatives of the kernel $\vec G$ and the stage map $T$ of the $\asolve$ command. These constants will be used to bound how much the fixpoint changes when the state changes, which is crucial for bounding the error in the pullback. 
\begin{definition}[Approximate solve derivative bounds]
\label{def:quant-solve-bounds}
Consider an approximate solve command
$C\equiv \vec x\approxassign\ASol{\vec x}{\vec\xi}{\vec G}$ with stage
map $T$, and fix a compact set $\Xi\subseteq\R^m$.  For this
$\Xi$ and $T$, fix finite constants on
$\Xi\times\Kc$, satisfying:
\[
  L_{\xi\xi} \ge
  \sup_{\Xi\times\Kc}|h|\,\|\partial_{\vec\xi}^2\vec G\|_{\op},
  \qquad
  L_{\xi u} \ge
  \sup_{u}\sup_{\Xi\times\Kc}
  |h|\,\|\partial_{\vec\xi}\partial_{\sigma^u}\vec G\|_{\op},
\]
\[
  L_u \ge
  \sup_{u}\sup_{\Xi\times\Kc}
  \|\partial_{\sigma^u}T(\vec\xi;\sigma)\|,
  \qquad
  L_\nabla \ge 
  \sup_{\Xi\times\Kc}|h|\,\|D_{\sigma}\vec G\|_{\op}.
\]
Here $u\in\{1,\dots,D\}$ indexes the state coordinates
$\sigma^1,\dots,\sigma^D$.
\end{definition}
The constant $L_{\xi\xi}$ bounds the second derivative of $h\vec G$ with respect
to $\vec\xi$, $L_{\xi u}$ bounds its derivative with respect
to $\vec\xi$ and with respect to a state coordinate $\sigma^u$, while
$L_\nabla$ and $L_u$ bound the first derivatives of $h\vec G$ and of $T$,
respectively; these control how the
fixpoint error behaves under differentiation.

Next, we assume the stage map is a contraction in $\vec\xi$, which lets
us convert the solver's residual into a bound on its distance from the
exact fixpoint.
\begin{assumption}[Solve range and contraction]
\label{ass:quant-solve}
For the $\asolve$ command, let $\Xi$ be the compact set of
\Cref{def:quant-solve-bounds}, and let $\varphi$ and $\hat\varphi$ be
the exact fixpoint and computed approximation of \Cref{subsec:quant-solve-sem}.  We
assume $\varphi(\sigma),\hat\varphi(\sigma)\in\Xi$ for all
$\sigma\in\Kc$, and that there is a constant $\rho<1$ with
\[
  \rho\ \ge\ \sup_{\Xi\times\Kc}|h|\,\|\partial_{\vec\xi}\vec G\|_{\op}.
\]
\end{assumption}
In practice, $\rho<1$ holds for sufficiently small $h$. Our next assumption quantifies how close the solver is to computing the exact fixpoint.
\begin{assumption}[Solver residuals]
\label{ass:quant-residual}
For the solver residual $\mathcal R$ of \Cref{subsec:quant-solve-sem},
we assume value and derivative residual bounds 
\[
  \delta\ge\|\mathcal R\|_{C^0},
  \qquad
  \delta_1\ge\sup_{u}\|\partial_{\sigma^u}\mathcal R\|_{C^0},
  \qquad u\in\{1,\dots,D\}.
\]
\end{assumption}
The constant $\delta$ bounds the residual, i.e., how far the
returned $\hat\varphi$ is from a true fixpoint, and $\delta_1$ bounds the derivative of the residual. In practice, these constants are typically expressed in terms of the number of iterations the solver runs and $\rho$, but the specifics depend on the solver.

With these definitions and assumptions, the \textsc{Solve} rule bounds the error and the amplification factor,
$\Lambda_{\mathrm{solve}}$. The term $\eta$, defined inductively on the structure of the assertion $A$, 
bounds the error due to the solver, while  $\Lambda_{\mathrm{solve}}^k$ bounds the amplification factor. Both are defined in terms of the constants defined above. 
Their definitions can be found in \appref{app:quant-proofs}.



Next, we turn to the \textsc{Seq} rule. The error for $C_2$, $\varepsilon_2$, is amplified by $\Lambda_1$, the amplification bound of $C_1$. The total error of the sequenced command is $\varepsilon_1 + \Lambda_1\varepsilon_2$. The two amplification factors $\Lambda_1$ and $\Lambda_2$ compose multiplicatively as $\Lambda_1 \cdot \Lambda_2$. 
  \textsc{For} applies this
composition repeatedly: the error at iteration $t$ is propagated through the
preceding $t$ commands, giving $\sum_t\Lambda^t\varepsilon_t$. Structural rules can be found in \appref{fig:qrules2}.

Taken together, these rules are sound for our definition of validity:

\begin{theorem}[Soundness of \qlogic]
\label{subsec:quant-soundness}
\label{thm:quant-sound}
Let $\Kc\subseteq\R^D$ be a compact set. Suppose  there is a compact set $\overline{\Kc} \supseteq\Kc$
containing every state reached by executing $C$ under $\nu$ from $\Kc$,
and that every bound is computed over
$\overline{\Kc}$. If $\Delta\vdash_{\varepsilon,\Lambda}\{A\}\,C\,\{B\}$,
then $\Delta\models_{\varepsilon,\Lambda}\{A\}\,C\,\{B\}$ on $\Kc$.
\end{theorem}
For the soundness theorem, the constants
must be computed over $\overline{\Kc}$. In practice, $\Kc$ is a set of initial conditions from which we run our integrator, and
$\overline{\Kc}$ is a bound on the reachable states; this is often reasonable
since Hamiltonian systems preserve energy. Thus, our soundness theorem guarantees that the error bounds hold for all states reachable from $\Kc$, but not for arbitrary states. This type of guarantee is standard~\cite{hairer2006geometric,gajdos2026symplecticerrorimplicitsymplectic}.

\subsection{Example: Approximate Midpoint}
\label{subsec:quant-example}
We illustrate our logic on the implicit midpoint method from~\Cref{subsec:implicit-midpoint}, applied to the
harmonic oscillator $\dot q=p$, $\dot p=-q$. This is the same harmonic oscillator from \Cref{subsec:s2Si}, but we assume the spring constant $k$ and the mass $m$ are 1. 
  We assume the step size is $0<h<1$.
We fix a compact initial region $\Kc$ and choose $K>0$ large enough
that $\overline{\Kc}\triangleq[-K,K]^3$ contains $\Kc$.
The constants below are computed over $\overline{\Kc}$. Here we work symbolically, but to make this concrete, we could, for instance, choose $\Kc=[-1,1]^3$. Then, for a simulation of $T$ steps, 
we get $\overline{\Kc}=[-3^T,3^T]^3$.
An additional example taken from~\cite{gajdos2026symplecticerrorimplicitsymplectic} can be found in~\appref{app:quant}.

\subsubsection{Implicit Midpoint Program}
For the harmonic oscillator, we can see that one implicit midpoint step takes the starting position and momentum $(q_0,p_0)$ to the next position and momentum $(q_1,p_1)$ by solving the implicit equations:
\[
  q_1=q_0+\frac h2(p_0+p_1),
  \qquad
  p_1=p_0-\frac h2(q_0+q_1).
\]
As written, this is a coupled implicit system: $q_1$ and $p_1$ each
depend on the other. Rather than use a simultaneous assignment,  we first
reduce it to a single implicit equation by substituting the second
equation into the first, eliminating $p_1$.
\Cref{fig:quant-midpoint-prog} shows the resulting program.  We save the
old position in $s$, update the position variable by solving a fixpoint equation, then update the momentum.
The temporary variable $s$ stores the old
position $q$, because once $C_q$ overwrites $q$ with the new position, the momentum update $C_p$ still needs both the old position and the new
position.  The $\asolve$ command
approximates the fixpoint of the stage map
$T(\xi)=q+h\,G(\xi)=q+h\,p-\tfrac{h^2}{4}(s+\xi)$.  
\begin{figure}[t]
\centering
\[
\begin{aligned}
  C_s &\equiv s:=q,\qquad \\
  C_q &\equiv q\approxassign\ASol{q}{\xi}{G},\qquad \\
  C_p &\equiv p:=p-\tfrac h2(s+q),\\[3pt]
  &\text{where}\quad
  G(\xi;s,q,p,h)=p-\tfrac h4(s+\xi)
\end{aligned}
\]
\caption{The approximate implicit-midpoint step.  $C_s$ saves the old
position, $C_q$ solves the scalar stage equation for the new position,
and $C_p$ performs the explicit momentum update.  $G$ is the kernel.}
\label{fig:quant-midpoint-prog}
\end{figure}

\subsubsection{Fixpoint iteration}
The \textsc{Solve} rule does not assume any particular solver, but it needs residual bounds (\Cref{ass:quant-residual}) on solver error.  To get concrete error bounds, we must commit to an algorithm whose residual we can bound.  We use \emph{fixpoint iteration}, which starts from the value currently stored in $q$ and
applies $T$ repeatedly:
\[
  \xi_0=q,\qquad
  \xi_{j+1}=T(\xi_j)=q+hp-\frac{h^2}{4}(s+\xi_j),
\]
The iterates $\xi_0,\xi_1,\xi_2,\dots$ converge to the fixpoint
$\xi=T(\xi)$, which is the exact new position $q_1$. In practice, we  stop the solver after $k$ steps and return
$\hat\varphi=\xi_k$, storing it in $q$.  Because we stopped early,
$\hat\varphi$ is not quite a fixpoint; the amount it misses by is the
residual
\(
  \mathcal R=\hat\varphi-T(\hat\varphi).
\)


\subsubsection{Verification}
We prove the judgment $\{\omega_0\}\,C_s;C_q;C_p\,\{\omega_0\}$
by working backward.  Starting from the postcondition
$\omega_0$, we apply \textsc{Assign},  then compose triples at the end with \textsc{Seq}.

\paragraph{The momentum update $C_p$.}
Pulling $\omega_0$ back through $C_p$ gives the precondition:
\[
  A_{\mathrm{mid}}
  \triangleq
  \omega_0[p-\tfrac h2(s+q)/p]
  =
  dq\wedge dp-\frac h2\,dq\wedge ds.
\]
Since this command is an explicit assignment, it contributes no defect.  Its assigned
expression $p-\tfrac h2(s+q)$ has Lipschitz constant
$L_e=\sqrt{1+h^2/2}$, so the \textsc{Assign} rule gives the amplification $1+L_e^2=2+h^2/2$:
\[
  \vdash_{0,\,2+h^2/2}
  \{A_{\mathrm{mid}}\}\,C_p\,\{\omega_0\}.
\]

\paragraph{The solve $C_q$.}
This is the only inexact command. Let 
$A_{\mathrm{pre}}\triangleq A_{\mathrm{mid}}[\QSol{q}{\xi}{G}/q]$.  The constants the
\textsc{Solve} rule needs are
\[
  \rho=h^2/4,\qquad
  L_{\xi\xi}=L_{\xi u}=0,\qquad
  L_u=\max(1,h),\qquad
  L_\nabla=h\sqrt{1+\rho/4}.
\]
The residual indices $\delta$ and $\delta_1$ are the value and
derivative residual bounds of \Cref{ass:quant-residual}; as
\appref{app:quant-midpoint} shows for $k$ iterations, on $\overline{\Kc}$, the error $\delta$ and its derivative
$\delta_{1}$ for this problem are bounded as:
\[
  \delta\le \rho^k\frac{Kh(h+2)}2,
  \qquad
  \delta_1\le \rho^k h .
\]
The atoms of $A_{\mathrm{mid}}$ are the coordinate functions $s,q,p$,
which are each $1$-Lipschitz and linear.  They satisfy \Cref{ass:quant-assertion} with the constants
\[
  L_s=L_q=L_p=1,\qquad
  H_s=H_q=H_p=0,\qquad
  R_q^q=1,\quad R_s^q=R_p^q=0.
\]
  Plugging these constants into $\eta$ and $\Lambda_{\mathrm{solve}}$ from the \textsc{Solve} rule, we can derive:
\[
  \eta(A_{\mathrm{mid}})
  \le 
  \rho^k\,\frac{\sqrt3\,h(2+h)}{1-\rho},
  \qquad
 \Lambda_{\mathrm{solve}}\le\Lambda_q\triangleq
1+\frac{h\sqrt{1+\rho/4}+\rho+\sqrt3\,h\,\rho^k}{1-\rho}.
\]
The \textsc{Solve} rule then gives
\(
  \vdash_{\eta(A_{\mathrm{mid}}),\,\Lambda_q^2}
  \{A_{\mathrm{pre}}\}\,C_q\,\{A_{\mathrm{mid}}\}.
\)

\paragraph{The command $C_s$.}
This command is an explicit assignment, so we know its defect is $0$ \((\varepsilon = 0\)).  The precondition calculation gives
$A_{\mathrm{pre}}[q/s]=\omega_0$. The Lipschitz constant is $1$. Therefore, for
a $2$-form the amplification is at most $2$, so we can show:
\(
  \vdash_{0,\,2}\{\omega_0\}\,C_s\,\{A_{\mathrm{pre}}\}.
\)

\paragraph{Sequencing and iteration.}
We compose the three triples with \textsc{Seq}.  Composing $C_q;C_p$
gives
\[
\vdash_{\eta(A_{\mathrm{mid}}),\,\Lambda_q^2(2+h^2/2)}
  \{A_{\mathrm{pre}}\}\,C_q;C_p\,\{\omega_0\}.
\]
Applying \textsc{Seq} with $C_s$, we get
$\vdash_{E_1,\Lambda_1}\{\omega_0\}\,C_s;C_q;C_p\,\{\omega_0\}$ with
\[
  E_1=2\,\eta(A_{\mathrm{mid}})
  \le \rho^k\,\frac{2\sqrt3\,h(2+h)}{1-\rho},
  \qquad
  \Lambda_1=2\Lambda_q^2\Bigl(2+\frac{h^2}2\Bigr).
\]
Applying the \textsc{For} rule to $T$ repeated steps gives
\[
  \vdash_{E_T,\Lambda_1^T}
  \{\omega_0\}\,\For{T}\,(C_s;C_q;C_p)\,\{\omega_0\},
  \qquad
  E_T=E_1\sum_{j=0}^{T-1}\Lambda_1^j .
\]
We can see from $E_1$ that for one step of the loop, the error has a $\rho^k$ term, decaying exponentially in the number of fixpoint iterations. Qualitatively, this tells us how to tune the integrator. For fixed
$h$, each additional fixpoint iteration improves the local solver error bound by
a factor of $\rho=h^2/4$. For fixed $k$, decreasing $h$ improves the
contraction and reduces the one-step error.
\fi
\let\QuantitativeLogicAnyAppendix\undefined

\section{The Automated Verifier: \tool}
\label{sec:eval}
We implement \tool, an automated verifier for straight-line programs using \logic. Given a program and a desired precondition and postcondition, \tool works backwards through the program, applying rules from \logic to compute the precondition. We use SageMath~\cite{sagemath}, a computer algebra system, to discharge the side condition from the \textsc{Equiv} rule, which checks whether the computed precondition is equivalent to the user-provided one.
\begin{table}[t]
\centering
\small
\setlength{\tabcolsep}{4.5pt}
\renewcommand{\arraystretch}{0.92}
\caption{Automated verifier benchmark results.}
\begin{tabular}{lcccc}
\toprule
\multicolumn{5}{c}{\textbf{General-Purpose Integrators}} \\
\midrule
Method & \shortstack{Harmonic\\oscillator} & Pendulum &
  \shortstack{H\'enon--\\Heiles} & \shortstack{Double\\pendulum} \\
\midrule
Symplectic Euler      & 3.48s & 2.86s  & 4.06s   & N/A \\
Leapfrog              & 2.76s & 2.70s  & 2.61s   & N/A \\
Tao Integrator~\cite{tao2016explicit}  & 2.81s & 2.90s & 4.73s  & Timeout\\
Implicit midpoint     & 2.89s & 3.05s  & 3.51s   & 119.16s \\
Gauss--Legendre 2     & 4.67s & 10.64s & 112.25s & Timeout \\
\bottomrule
\end{tabular}

\vspace{0.6em}

\begin{tabular}{llc@{\hspace{2em}}llc}
\toprule
\multicolumn{3}{c}{\textbf{Conformal}} & \multicolumn{3}{c}{\textbf{Bespoke}} \\
\cmidrule(r){1-3}\cmidrule(l){4-6}
Benchmark & Time &  LoC & Benchmark & Time & LoC  \\
\midrule
Conformal St\"ormer--Verlet~\cite{CSV1} & 3.00s & 4  & Ruth--Forest & 2.92s & 11 \\
Conformal Relativistic~\cite{francca2020conformal}    & 2.61s & 3  & Boris Integrator      & 3.10s & 25\\
                             &   &   & SciBMad1     & 2.58s & 3 \\
                             &   &    & SciBMad2     & Timeout & 22 \\
                             &   &   & r-RESPA     & 3.07s & 20\\
\bottomrule
\end{tabular}
\label{table:results}
\end{table}




\paragraph{Benchmarks}
We evaluate \tool on a range of integrators across a variety of Hamiltonian
systems. Our benchmarks fall into three categories. \emph{General-purpose integrators} which
are standard symplectic integrators that apply to any Hamiltonian,
\emph{Bespoke integrators} that are specialized schemes designed for particular systems, and \emph{Conformal integrators} that contract assertions.

General-purpose integrators are standard broadly applicable methods, so we evaluate five schemes across four Hamiltonians of increasing difficulty. We consider a version of Symplectic Euler similar to \Cref{sec:over}, which is explicit for separable Hamiltonians. Symplectic Euler, Leapfrog, and Tao are explicit, but only Tao applies to nonseparable systems like the double pendulum. Implicit midpoint and Gauss--Legendre are implicit, so they can integrate nonseparable Hamiltonians. We describe these Hamiltonians in \appref{sec:benchmark-hamiltonians}.
 \begin{figure}[t]
  \centering
  \includegraphics[scale=0.35]{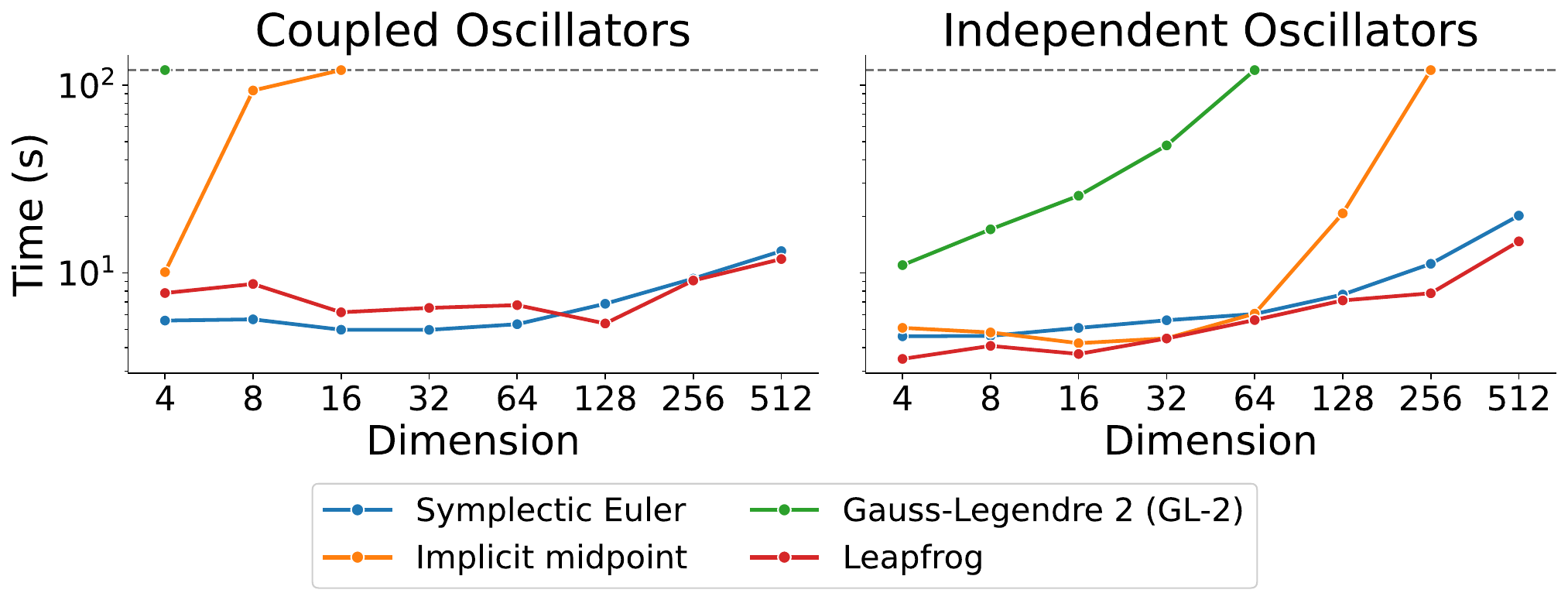}
  \caption{Scaling Results.}
  \label{fig:scaling}
\end{figure}

In the Bespoke benchmark, the Ruth--Forest~\cite{forest1990fourth} integrator is a common integrator used in molecular dynamics and celestial mechanics.
The next benchmark is the non-relativistic version of the Boris integrator taken from the PlasmaPy~\cite{plasmapy2026} implementation, similar to the integrator we saw in \Cref{subsec:boris}.
The SciBMad integrators are simplified versions of integrators from the SciBMad
system~\cite{signorelli26scibmad}, which simulates particle accelerators. We verify the two
components of its ``bend--kick--bend'' integrator: the \emph{multipole kick},
which models the deflection from a multipole magnet, and the \emph{exact bend},
which advances a particle through a curved magnet. We simplify the original
code by resolving branching,
fixing parameters, and translating the
GPU-specific parts into our language.
r-RESPA~\citep{tuckerman1992reversible} is an integrator from molecular
dynamics, where the forces on a particle are split into a
fast-varying part and a slow part. The integrator uses a nested
loop: an outer step applies the slow force, and an inner loop advances the fast force several times. 

\paragraph{Results}
\Cref{table:results} summarizes the results. We fix the dimension to $2$ and set a two-minute timeout. LoC counts lines of code, with simultaneous assignment to $n$ variables counted as $n$ lines. In the general-purpose suite, \tool verifies the explicit integrators on the harmonic oscillator, pendulum, and Hénon--Heiles systems in less than $5$s; the double pendulum with the Tao integrator times out. Implicit integrators are slower to verify because they rely on symbolic matrix inversion to simplify implicit derivatives. The Gauss--Legendre double-pendulum case times out because its trigonometric terms are costly to simplify. Both conformal examples verify in at most $3$s. In the bespoke suite, one SciBMad integrator times out as it has complex trigonometric expressions, but if we simplify those expressions by hand, \tool can automatically complete the remaining proof. All timeouts are in the simplification of differential forms when applying the \textsc{Equiv} rule.  


\paragraph{Scaling Experiments}
Increasing the dimension of the phase space makes both the integrator and the assertion we verify more complex, giving us a natural way to study how \tool scales. 
To understand scaling with dimension, we ran the general-purpose integrators (except for Tao) on
independent and coupled oscillator Hamiltonians. 
The independent oscillator is the harmonic oscillator with dimensions scaled up. In the coupled oscillator, $N$ oscillators are coupled, so the Hamiltonian includes an interaction term which becomes more complex as $N$ grows. Programs in this benchmark were as long as 1024 LoC.

\Cref{fig:scaling} reports the running times with a two-minute timeout, with log-scale axes. We can see three main trends.  First, verification of explicit integrators scales
well with a slow growth in runtime. 
Second, implicit methods are much more expensive to verify.  Implicit midpoint times out at \(D=256\) for independent
oscillators and at \(D=16\) for the coupled chain.  Third, the coupling between
degrees of freedom substantially increases the time taken. Gauss--Legendre 2 times
out at \(D=64\) for independent oscillators, but at \(D=4\) for the
coupled chain.  Overall, our experiments indicate that \tool scales well for
large explicit integrators, while implicit statements and Hamiltonians with complex expressions are the main bottlenecks.
\section{Related Work}
\label{sec:rw}
\paragraph{Smooth Semantics, Auto-Differentiation and Differential Forms}
Closest to our work is \citet{ongdiff}, who recast Auto-Differentiation (AD) as the pullback of differential $1$-forms. We use pullback, but to track how programs transform differential $k$-forms. Smooth semantics for languages with conditionals and loops remains challenging~\cite{beck1994if}. Existing approaches that support branching include first-order differentiable languages~\citep{abadi2019simple}, $\omega$PAP for almost-everywhere differentiability~\citep{huot2023omegapap}, and diffeological spaces~\citep{10.1007/978-3-030-45231-5_17}. However, it is unclear how to develop differential forms in these settings. 
\paragraph*{Program Logics beyond Logical Assertions} Many program logics have been developed that replace assertions with various mathematical objects.  For instance,~\citet{mehta2025hoare} develop a Hoare logic where the assertions are group actions. \citet{morgan1996probabilistic,kaminski2017weakestpreconditionreasoningexpected} consider program logics where assertions are expected values over a program's output, while Differential Dynamic Logic~\cite{platzer2012logics} allows continuous assertions about differential equations. To our knowledge, no prior work captures geometric quantities as differential forms directly. The \textsc{Seq} rule in \qlogic is reminiscent of composition in Graded Hoare Logic~\cite{gaboardi2021gradedhoarelogiccategorical}.
 \paragraph{Verification of Scientific Software} 
A growing body of work applies formal methods to scientific software, including differential equation solvers. For instance,~\citet{kellison2022verified} verify an ODE solver in the Rocq proof assistant, and~\citet{immler2018verified} verifies ODE solvers including the Runge--Kutta scheme in Isabelle/HOL, while~\citet{racketPDESolver} verify a PDE solver in Racket and~\citet{Boldo_2012} verify a C implementation of a finite difference scheme. However, none of these approaches verify geometric properties of integrators. 
\paragraph{Error in Symplectic Forms}
Prior work studies errors in preserving symplecticity. \citet{aubry1998pseudo} define pseudo-symplecticity for nearly symplectic integrators. While validity in \qlogic subsumes this definition, our logic only tracks error introduced by inexact solvers; it cannot prove pseudo-symplecticity of an integrator that is designed to be pseudo-symplectic.
 Closer to our work, \citet{gajdos2026symplecticerrorimplicitsymplectic}
and \citet{tan2005almostRK} study pseudo-symplecticity arising
from approximate fixpoint solves, obtaining $O(h^{k+1})$ and $O(h^{k+2})$ error bounds, respectively. In \appref{app:quant}, we do an example from~\citet{gajdos2026symplecticerrorimplicitsymplectic} and obtain the same bounds, despite our technique being more general. However, they do not require some of our assumptions. 


\section{Conclusion}
\label{sec:concl}
We presented \logic, a framework for verifying geometric numerical integrators.  We used \qlogic to bound drift under inexact
computation, and \tool automates these proofs.  We see several directions for future work. One is to
extend the language to conditionals while preserving smooth semantics on the relevant regions of state
space. Another is to improve symbolic simplification for differential forms by designing custom solvers. Finally,
we would like to connect \qlogic to floating-point implementations, achieving end-to-end error bounds. This poses two challenges. First, \qlogic bounds absolute error, while floating-point roundoff is relative to the magnitude of the computed values. Second, under floating-point arithmetic, programs are no longer smooth, so it is unclear how to define the pullback of a differential form along them.
\section*{Data Availability Statement}
The implementation of the tool \tool is available at~\citet{artifact}. We thank the anonymous Artifact Evaluation reviewers for finding a minor bug, now fixed. 
\section*{Acknowledgements}
We thank the anonymous reviewers for their helpful feedback. We are grateful to
Ariel Kellison for telling us about symplectic integrators, and for suggesting
the Boris integrator as an example. We thank Mark Barbone, Alexandra Silva and
the rest of Cornell PLDG for useful discussions, and we thank the authors of
SciBMad~\cite{signorelli26scibmad} for their help in understanding the SciBMad
integrators. This work was partially supported by the Office of Naval Research
(\#N00014-23-1-2134), the National Science Foundation (\#2319186), and a gift
from Jane Street.
\section*{AI Usage Statement}
We used LLMs to help with Figure 1 and proofreading. Further, coding agents were used to help with generating documentation for our artifact. 
\bibliographystyle{ACM-Reference-Format}
\bibliography{header, sample} 
\ifbool{showappendix}{
\appendix
\crefalias{section}{appendix}
\section{Benchmark Hamiltonians}
\label{sec:benchmark-hamiltonians}
Our general-purpose benchmark suite evaluates the verifier on a series of
Hamiltonians with increasing algebraic and geometric complexity.  The first
system is the one-degree-of-freedom harmonic oscillator,
\[
  H_1(q,p) = \frac{1}{2}p^2 + \frac{1}{2}q^2,
\]
which gives a linear Hamiltonian flow.  The second is the pendulum,
\[
  H_2(q,p) = \frac{1}{2}p^2 - \cos q,
\]
which keeps the phase space two-dimensional but introduces transcendental
dependence on the position variable.  The third is the H\'enon--Heiles system,
\[
  H_3(x,y,p_x,p_y)
    = \frac{1}{2}(p_x^2+p_y^2)
      + \frac{1}{2}(x^2+y^2)
      + x^2y - \frac{1}{3}y^3,
\]
a coupled two-degree-of-freedom polynomial Hamiltonian.  Finally, for methods
that can express nonseparable systems, we include the double pendulum
Hamiltonian.  Writing \(\Delta=\theta_1-\theta_2\), one standard nondimensional
form is
\[
  H_4(\theta_1,\theta_2,p_1,p_2)
  =
  \frac{
    p_1^2 + 2p_2^2 - 2p_1p_2\cos\Delta
  }{
    2(1+\sin^2\Delta)
  }
  - 2\cos\theta_1 - \cos\theta_2 .
\]
This final case is harder since it is two-dimensional, nonlinear,
nonseparable, and contains rational trigonometric terms.

For the dimension-scaling benchmark, we use harmonic chains, so that the
per-degree-of-freedom dynamics are simple while the phase-space dimension grows.
The uncoupled variant consists of \(N\) independent harmonic oscillators,
\[
  H_{\mathrm{reg}}(q,p)
    = \sum_{i=1}^N
      \left(
        \frac{1}{2}p_i^2 + \frac{1}{2}q_i^2
      \right),
  \qquad
  \frac{\partial V}{\partial q_i}=q_i .
\]
The coupled variant adds nearest-neighbour springs:
\[
  H_{\mathrm{cpl}}(q,p) 
    =
    \sum_{i=1}^N
      \left(
        \frac{1}{2}p_i^2 + \frac{1}{2}q_i^2
      \right)
    +
    \frac{k}{2}\sum_{i=1}^{N-1}(q_{i+1}-q_i)^2 .
\]
\def\QuantitativeLogicAppendixExamples{}

\let\QuantitativeLogicAppendixExamples\undefined
\section{Implicit Midpoint Calculation}
\label{app:midpoint-pendulum}

This appendix gives the algebra used in
\Cref{subsec:implicit-midpoint}.  Let $\xi=(\xi_q,\xi_p)$ be the smooth solution of
the midpoint equations
\[
  \xi_q = q + \frac{h}{2}(p+\xi_p),
  \qquad
  \xi_p = p - h\sin\!\left(\frac{q+\xi_q}{2}\right),
\]
and hold the step size $h$ fixed when taking differentials.  Set
\[
  M=\frac{\xi_q+q}{2},
  \qquad
  a=\frac{h}{2}\cos M,
  \qquad
  b=\frac{h}{2}.
\]
Differentiating the two midpoint equations gives
\[
  d\xi_q=dq+b(dp+d\xi_p),
  \qquad
  d\xi_p=dp-a(dq+d\xi_q).
\]
Equivalently,
\[
  \begin{pmatrix}
    1 & -b\\
    a & 1
  \end{pmatrix}
  \binom{d\xi_q}{d\xi_p}
  =
  \binom{dq+b\,dp}{dp-a\,dq}.
\]
The determinant is
\[
  1+ab=1+\frac{h^2}{4}\cos M .
\]
After intersecting the step-size interval from \Cref{thm:ift} with
$(-2,2)$, this determinant is strictly positive, since
$\cos M\ge -1$ and $h^2/4<1$.  Hence
\[
  \binom{d\xi_q}{d\xi_p}
  =
  \frac{1}{1+ab}
  \begin{pmatrix}
    1 & b\\
    -a & 1
  \end{pmatrix}
  \binom{dq+b\,dp}{dp-a\,dq}.
\]
Thus
\[
  d\xi_q=\frac{(1-ab)dq+2b\,dp}{1+ab},
  \qquad
  d\xi_p=\frac{-2a\,dq+(1-ab)dp}{1+ab}.
\]
Using bilinearity and antisymmetry of $\wedge$,
\begin{align*}
  d\xi_q\wedge d\xi_p
  &=
  \frac{1}{(1+ab)^2}
  \bigl((1-ab)dq+2b\,dp\bigr)
  \wedge
  \bigl(-2a\,dq+(1-ab)dp\bigr) \\
  &=
  \frac{(1-ab)^2+4ab}{(1+ab)^2}\,dq\wedge dp \\
  &=
  dq\wedge dp .
\end{align*}
Therefore, the substituted precondition for the midpoint step is
$d\xi_q\wedge d\xi_p=\omega_0$.
\section{Boris Integrator: Volume-Preservation Proof}
\label{app:boris}

This appendix derives the judgment
\[
  \models\{\Omega\}\;C_{\mathrm{Boris}}\;\{\Omega\},
  \qquad
  \Omega = dx_1\wedge dx_2\wedge dx_3\wedge dv_1\wedge dv_2\wedge dv_3,
\]
claimed in \Cref{subsec:boris} for the program of \Cref{fig:boris-body}, by
applying \textsc{Assign} backward through the nine assignments, chained with
\textsc{Seq}, and simplifying with \textsc{Equiv}.

\subsection*{Notation}
Number the assignments $C_1,\dots,C_9$ in program order, so
$C_{\mathrm{Boris}}\equiv C_1;\cdots;C_9$.  Write
$dX:=dx_1\wedge dx_2\wedge dx_3$ and, for a tuple of variables
$\vec w=(w_1,w_2,w_3)$, $dW:=dw_1\wedge dw_2\wedge dw_3$, so that
$\Omega=dX\wedge dV$.  The atoms $E_i$ and $B_i$ denote the smooth functions
$E_i(\vec x)$ and $B_i(\vec x)$, with
$dE_i=\sum_j(\partial E_i/\partial x_j)\,dx_j$ and likewise $dB_i$.  We
abbreviate $\alpha_i:=dv_i^{-}$.

The position variables are assigned only
by $C_9$, so every assertion arising while processing $C_8,\dots,C_1$
backward has the form $dX\wedge\theta$, and any term of $\theta$ containing
a factor $dx_j$ vanishes by antisymmetry; this disposes of all $dE_i$ and
$dB_i$ terms.  

\emph{$C_9$:\; $\vec x:=\vec x+h\vec v$.}
\textsc{Assign} gives the precondition
\[
  \Omega[\vec x+h\vec v/\vec x]
  =\bigwedge_{i=1}^{3}(dx_i+h\,dv_i)\wedge dV
  \equiv dX\wedge dV
  =\Omega,
\]
since every cross term contains a factor $dv_j$ already present in $dV$.

\emph{$C_8$:\; $\vec v:=\vec v^{+}+a\vec E$.}
Each $dv_i$ is replaced by $dv_i^{+}+E_i\,da+a\,dE_i$, and dropping the
vanishing terms and simplifying leaves $dX\wedge dV^{+}$.

\emph{$C_7$ and $C_6$.}
Through $C_7$,
\[
  dv_1^{+}
  \;\mapsto\;
  dv_1^{-}+s_3\,dv_2'-s_2\,dv_3',
\]
  for $dv_2^{+}$ and $dv_3^{+}$.  Through $C_6$,
\[
  dv_1'\;\mapsto\;\alpha_1+t_3\,\alpha_2-t_2\,\alpha_3,
  \qquad
  dv_2'\;\mapsto\;\alpha_2+t_1\,\alpha_3-t_3\,\alpha_1,
  \qquad
  dv_3'\;\mapsto\;\alpha_3+t_2\,\alpha_1-t_1\,\alpha_2.
\]

\emph{$C_5$ and $C_4$.}
These replace each $s_i$ by $2t_i/\rho$ and then $\rho$ by
$1+t_1^2+t_2^2+t_3^2$ in the scalar coefficients.  Abbreviate
\[
  \tau:=t_1^2+t_2^2+t_3^2,
  \qquad
  \kappa:=\frac{2}{1+\tau},
  \qquad
  \mu:=1-\kappa\tau=\frac{1-\tau}{1+\tau},
\]
so that $\mu+\kappa\tau=1$.  Carrying out the substitutions of $C_6$,
$C_5$, and $C_4$ in the $C_7$ forms, each $dv_i^{+}$ becomes a linear
combination $\beta_i$ of $\alpha_1,\alpha_2,\alpha_3$:
\[
\begin{aligned}
  \beta_1&=(\mu+\kappa t_1^2)\,\alpha_1
          +\kappa(t_1t_2+t_3)\,\alpha_2
          +\kappa(t_1t_3-t_2)\,\alpha_3,\\
  \beta_2&=\kappa(t_1t_2-t_3)\,\alpha_1
          +(\mu+\kappa t_2^2)\,\alpha_2
          +\kappa(t_2t_3+t_1)\,\alpha_3,\\
  \beta_3&=\kappa(t_1t_3+t_2)\,\alpha_1
          +\kappa(t_2t_3-t_1)\,\alpha_2
          +(\mu+\kappa t_3^2)\,\alpha_3,
\end{aligned}
\]
and the assertion is $dX\wedge\beta_1\wedge\beta_2\wedge\beta_3$.  We
simplify with \textsc{Equiv}.  Expanding $\beta_1\wedge\beta_2$ by
bilinearity, the squares $\alpha_i\wedge\alpha_i$ vanish and
$\alpha_j\wedge\alpha_i=-\alpha_i\wedge\alpha_j$; collecting terms and
using $\mu+\kappa\tau=1$,
\[
\begin{aligned}
  \beta_1\wedge\beta_2
  =\;&\bigl(\mu^2+\mu\kappa(t_1^2+t_2^2)+\kappa^2t_3^2\bigr)\,
       \alpha_1\wedge\alpha_2\\
  &+\kappa\bigl(t_1+(\mu-\kappa)\,t_2t_3\bigr)\,\alpha_1\wedge\alpha_3
   +\kappa\bigl(t_2-(\mu-\kappa)\,t_1t_3\bigr)\,\alpha_2\wedge\alpha_3 .
\end{aligned}
\]
Wedging with $\beta_3$, only multiples of
$\alpha_1\wedge\alpha_2\wedge\alpha_3$ survive:
\[
\begin{aligned}
  \beta_1\wedge\beta_2\wedge\beta_3
  =\Bigl[
  &\bigl(\mu^2+\mu\kappa(t_1^2+t_2^2)+\kappa^2t_3^2\bigr)
   \bigl(\mu+\kappa t_3^2\bigr)\\
  &+\kappa^2\bigl(t_1+(\mu-\kappa)\,t_2t_3\bigr)\bigl(t_1-t_2t_3\bigr)
   +\kappa^2\bigl(t_2-(\mu-\kappa)\,t_1t_3\bigr)\bigl(t_2+t_1t_3\bigr)
  \Bigr]\,\alpha_1\wedge\alpha_2\wedge\alpha_3 .
\end{aligned}
\] 
Expanding and regrouping, the bracket equals
\[
  \mu^2(\mu+\kappa\tau)
  +\kappa^2t_3^2\,(\mu+\kappa\tau)
  +\kappa^2(t_1^2+t_2^2)
  \;=\;
  \mu^2+\kappa^2\tau
  \;=\;
  \frac{(1-\tau)^2+4\tau}{(1+\tau)^2}
  \;=\;1 ,
\]
so \textsc{Equiv} rewrites the assertion to
$dX\wedge\alpha_1\wedge\alpha_2\wedge\alpha_3=dX\wedge dV^{-}$.

\emph{$C_3$:\; $\vec t:=a\vec B$.} 
The assertion $dX\wedge dV^{-}$ contains no occurrence of $\vec t$, so it
is unchanged.

\emph{$C_2$:\; $\vec v^{-}:=\vec v+a\vec E$.}
As for $C_8$, the assertion becomes $dX\wedge dV=\Omega$.

\emph{$C_1$:\; $a:=\tfrac{hq}{2m}$.}
The assertion $\Omega$ contains no occurrence of $a$.

\subsection*{Composition and the simulation}
Chaining the nine triples with \textsc{Seq} and discharging the
simplifications with \textsc{Equiv} yields
$\models\{\Omega\}\,C_{\mathrm{Boris}}\,\{\Omega\}$.  With the constant
loop invariant $A(i)\equiv\Omega$, the \textsc{For} rule gives
\[
  \models\{\Omega\}\;\For{T}\,C_{\mathrm{Boris}}\;\{\Omega\}.
\]
\section{Tao Integrator: Program and Proof}
\label{app:tao}
This appendix gives the full program for the Tao integrator of
\Cref{subsec:tao} and proves the one-step judgment
\[
  \models\{\bar\omega\}\;C_{\mathrm{Tao}}\;\{\bar\omega\},
  \qquad
  \bar\omega \;=\; \sum_{i=1}^n\bigl(dq_i\wedge dp_i + dx_i\wedge dy_i\bigr),
\]
for the augmented Hamiltonian
$\bar H = H(q,y) + H(x,p) + \kappa\,\tfrac12(\|q-x\|_2^2+\|p-y\|_2^2)$ on the
extended phase space $\R^{4n}$ with coordinates $(q,p,x,y)$.  Throughout we hold the
step size $\delta$ and the binding constant $\kappa$ fixed when taking
differentials, and we assume $H$ is $C^2$ so that all mixed second partials commute.
We write $\partial_{q_i}H$, $\partial_{p_i}H$, etc.\ for first partials and
$\partial^2_{q_iy_j}H = \partial^2 H/\partial q_i\,\partial y_j$ for second partials,
all evaluated at the indicated arguments.

\subsection*{The program}
The Tao step is the symmetric composition
$C_{\mathrm{Tao}}\equiv C_1;\,C_2;\,C_3;\,C_2;\,C_1$, where the three statements are the
simultaneous assignments of \Cref{fig:tao-app-body}.  Each is the exact $\delta$-flow
of one summand of $\bar H$, computed under the canonical symplectic form $\bar\omega$.

\begin{figure}[h]
\centering
\[
\begin{aligned}
  C_1 \;\equiv\;\;
  &\bigl(p_i,\,x_i\bigr)_{i=1}^n
   := \bigl(p_i-\delta\,\partial_{q_i}H(q,y),\;\; x_i+\delta\,\partial_{y_i}H(q,y)\bigr)_{i=1}^n; \\[2pt]
  C_2 \;\equiv\;\;
  &\bigl(q_i,\,y_i\bigr)_{i=1}^n
   := \bigl(q_i+\delta\,\partial_{p_i}H(x,p),\;\; y_i-\delta\,\partial_{x_i}H(x,p)\bigr)_{i=1}^n; \\[2pt]
  C_3 \;\equiv\;\;
  &\bigl(q_i,p_i,x_i,y_i\bigr)_{i=1}^n :=
   \tfrac12\!\left(
     \begin{aligned}
       &(q_i+x_i)+(q_i-x_i)c+(p_i-y_i)s,\\
       &(p_i+y_i)+(p_i-y_i)c-(q_i-x_i)s,\\
       &(q_i+x_i)-(q_i-x_i)c-(p_i-y_i)s,\\
       &(p_i+y_i)-(p_i-y_i)c+(q_i-x_i)s
     \end{aligned}
   \right)_{i=1}^n,
\end{aligned}
\]
\caption{The Tao step as a program, with $c=\cos(2\kappa\delta)$ and
$s=\sin(2\kappa\delta)$.  In $C_1$ the variables $q,y$ are unchanged and only
$p,x$ are updated; in $C_2$ the variables $p,x$ are unchanged and only $q,y$ are
updated; $C_3$ updates all four blocks.  Each assignment is simultaneous: the
right-hand sides are read from the pre-assignment state.}
\label{fig:tao-app-body}
\end{figure}

\subsection*{Verification of $C_1$}
We derive $\models\{\bar\omega\}\,C_1\,\{\bar\omega\}$ from the rules of
\Cref{fig:rules} rather than by only applying assignment rules.  Here
$\mathrm{mod}(C_1)=\{p_i,x_i\}_{i}$, so the position variables $q_i,y_i$ are left
untouched, while the assignment rule handles the updated ones.  We assemble the
postcondition $\bar\omega$ from per-coordinate triples.

\emph{Building blocks.}
For each $i$:
\begin{itemize}
  \item Since $\mathrm{fv}(dq_i)=\{q_i\}$ and $\mathrm{fv}(dy_i)=\{y_i\}$ are disjoint
    from $\mathrm{mod}(C_1)$, the \textsc{Const} rule gives
    \[
      \{dq_i\}\,C_1\,\{dq_i\}
      \qquad\text{and}\qquad
      \{dy_i\}\,C_1\,\{dy_i\}.
    \]
  \item For the updated coordinates, \textsc{Assign} substitutes the right-hand sides
    into $dp_i$ and $dx_i$ and computes the resulting exterior derivative, giving
    $\{\alpha_i\}\,C_1\,\{dp_i\}$ and $\{\beta_i\}\,C_1\,\{dx_i\}$ with
    \[
      \alpha_i = dp_i - \delta\sum_{j}\bigl(\partial^2_{q_iq_j}H\,dq_j + \partial^2_{q_iy_j}H\,dy_j\bigr),
      \quad
      \beta_i = dx_i + \delta\sum_{j}\bigl(\partial^2_{y_iq_j}H\,dq_j + \partial^2_{y_iy_j}H\,dy_j\bigr).
    \]
\end{itemize}

\emph{Assembly.}
Applying \textsc{Wedge} to the pairs $(dq_i,\alpha_i)$ and $(\beta_i,dy_i)$, and then
summing over $i$ and over the two families with \textsc{Sum}, yields
\[
  \{\Theta\}\,C_1\,\{\bar\omega\},
  \qquad
  \Theta = \sum_i\bigl(dq_i\wedge\alpha_i \;+\; \beta_i\wedge dy_i\bigr).
\]

\emph{Simplification.}
It remains to show $\Theta\equiv\bar\omega$, after which \textsc{Equiv} converts the
precondition $\Theta$ into $\bar\omega$ and closes the derivation.  Expanding with
bilinearity and antisymmetry of $\wedge$,
\[
  \Theta
  = \bar\omega
  - \delta\sum_{i,j}\partial^2_{q_iq_j}H\,dq_i\wedge dq_j
  + \delta\sum_{i,j}\partial^2_{y_iy_j}H\,dy_j\wedge dy_i
  - \delta\sum_{i,j}\partial^2_{q_iy_j}H\,dq_i\wedge dy_j
  + \delta\sum_{i,j}\partial^2_{y_iq_j}H\,dq_j\wedge dy_i .
\]
The first two correction sums vanish: each coefficient is symmetric in $i,j$ (equality
of mixed partials) while the wedge $dq_i\wedge dq_j$, resp.\ $dy_j\wedge dy_i$, is
antisymmetric.  In the last sum, relabeling $i\leftrightarrow j$ and using
$\partial^2_{y_jq_i}H=\partial^2_{q_iy_j}H$ turns it into
$+\delta\sum_{i,j}\partial^2_{q_iy_j}H\,dq_i\wedge dy_j$, which cancels the fourth.
Hence $\Theta\equiv\bar\omega$, and \textsc{Equiv} gives
\(
  \models\{\bar\omega\}\,C_1\,\{\bar\omega\}.
\)

\subsection*{Verification of $C_2$}
$C_2$ is the mirror image of $C_1$, now with $\mathrm{mod}(C_2)=\{q_i,y_i\}_i$, so the
roles of the two copies are interchanged.  The same three steps apply: \textsc{Const}
preserves $dp_i$ and $dx_i$ (their free variables are untouched by $C_2$);
\textsc{Assign} computes
\[
  dq_i \mapsto dq_i + \delta\sum_j\bigl(\partial^2_{p_ix_j}H\,dx_j + \partial^2_{p_ip_j}H\,dp_j\bigr),
  \qquad
  dy_i \mapsto dy_i - \delta\sum_j\bigl(\partial^2_{x_ix_j}H\,dx_j + \partial^2_{x_ip_j}H\,dp_j\bigr);
\]
and \textsc{Wedge}, \textsc{Sum}, \textsc{Equiv} assemble and simplify exactly as
before.  The diagonal Hessian terms drop by antisymmetry and the two surviving cross
terms cancel after relabeling and using $\partial^2_{p_ix_j}H=\partial^2_{x_jp_i}H$,
giving
\(
  \models\{\bar\omega\}\,C_2\,\{\bar\omega\}.
\)

\subsection*{Verification of $C_3$}
$C_3$ modifies all four blocks, so \textsc{Const} no longer applies; instead we use
\textsc{Equiv} to move to coordinates in which $C_3$ acts diagonally.  The coupling
$H_C=\kappa\,\tfrac12\sum_i\bigl((q_i-x_i)^2+(p_i-y_i)^2\bigr)$ is a sum of independent
per-index terms, so we work one block at a time and drop the subscript.  Introduce the
difference and sum coordinates
\[
  u = q-x,\quad v = p-y,\qquad a = q+x,\quad b = p+y ,
\]
in terms of which, by \textsc{Equiv},
\[
  \bar\omega_{\mathrm{block}} = dq\wedge dp + dx\wedge dy
  \;\equiv\; \tfrac12\bigl(da\wedge db + du\wedge dv\bigr).
\]
It therefore suffices to derive
$\{\tfrac12(da\wedge db + du\wedge dv)\}\,C_3\,\{\tfrac12(da\wedge db + du\wedge dv)\}$.
Substituting the right-hand sides of $C_3$ shows it fixes the sums and rotates the
differences: $q'+x'=a$, $p'+y'=b$, $q'-x'=u\,c+v\,s$, and $p'-y'=-u\,s+v\,c$.  Hence
\textsc{Assign} gives the per-coordinate triples
\[
  \{da\}\,C_3\,\{da\},\quad
  \{db\}\,C_3\,\{db\},\quad
  \{c\,du+s\,dv\}\,C_3\,\{du\},\quad
  \{-s\,du+c\,dv\}\,C_3\,\{dv\}.
\]
Applying \textsc{Wedge} to the pairs $(da,db)$ and to the two rotated differences,
\[
  \{da\wedge db\}\,C_3\,\{da\wedge db\},
  \qquad
  \{(c\,du+s\,dv)\wedge(-s\,du+c\,dv)\}\,C_3\,\{du\wedge dv\}.
\]
By \textsc{Equiv} the precondition of the second simplifies, using $c^2+s^2=1$, to
\[
  (c\,du+s\,dv)\wedge(-s\,du+c\,dv) = (c^2+s^2)\,du\wedge dv = du\wedge dv,
\]
so $\{du\wedge dv\}\,C_3\,\{du\wedge dv\}$.  Combining the two with \textsc{Sum}
preserves $\tfrac12(da\wedge db + du\wedge dv)$, and \textsc{Equiv} converts back to
$\bar\omega_{\mathrm{block}}$.  Summing over the blocks gives
\(
  \models\{\bar\omega\}\,C_3\,\{\bar\omega\}.
\)

\subsection*{Composition and the simulation}
Each assignment satisfies $\models\{\bar\omega\}\,C_j\,\{\bar\omega\}$, so by \textsc{Seq}
the symmetric composition does as well:
\[
  \models\{\bar\omega\}\;C_1;\,C_2;\,C_3;\,C_2;\,C_1\;\{\bar\omega\},
  \qquad\text{i.e.}\qquad
  \models\{\bar\omega\}\;C_{\mathrm{Tao}}\;\{\bar\omega\}.
\]
Taking the constant loop invariant $A(i)\equiv\bar\omega$, which does not mention $i$, the one-step judgment
is the premise of the \textsc{For} rule, and the
rule yields
\[
  \models\{\bar\omega\}\;\For{T}\,C_{\mathrm{Tao}}\;\{\bar\omega\}.
\]
Thus, the Tao integrator preserves the extended symplectic form $\bar\omega$ exactly,
for any number of steps and any binding constant $\kappa$.

\newpage
\def\QuantitativeLogicAppendixProofs{}

\let\QuantitativeLogicAppendixProofs\undefined

\section{Omitted Proofs from \S\ref{sec:logic}}
\label{app:semantics}


\thmift*

\begin{proof}[Proof of \Cref{thm:ift}]
By \Cref{ass:reg}, $\sem{\vec G}_\nu$ is smooth on $\R^{m}\times\R^{D}$.
For a state $\sigma$, write
$\vec\zeta_{\sigma}:=(\sigma(y_1),\dots,\sigma(y_m))$ for the anchor value.
Write $\widetilde K:=\R^{D}$, an open neighborhood of the compact set $K$, and write
$\hat F(\vec z,\sigma,h):=\vec z-\vec\zeta_{\sigma}-h\,\sem{\vec G}_\nu(\vec z,\sigma)$,
so that the stage equation~\eqref{eq:fixpt} reads
$\hat F(\vec z,\sigma,h)=0$.  The map $\hat F$ is smooth on
$\R^{m}\times\widetilde K\times\R$.  The argument applies the
implicit function theorem
locally at each state of $K$ with $h=0$, makes the resulting step-size
interval uniform by compactness, and glues the local solutions using
uniqueness.

\medskip\noindent
\emph{Step 1: local solutions with invertible Jacobian.}
Fix $\sigma_{0}\in K$ and set $\vec z_{0}:=\vec\zeta_{\sigma_{0}}$.  At the
base point $(\vec z_{0},\sigma_{0},0)$,
\[
  \hat F(\vec z_{0},\sigma_{0},0)=\vec z_{0}-\vec\zeta_{\sigma_{0}}=0,
  \qquad
  \partial_{\vec z}\hat F(\vec z_{0},\sigma_{0},0)
  = I_{m}-0\cdot\partial_{\vec z}\sem{\vec G}_\nu = I_{m},
\]
which is invertible.  Crucially, at $h=0$ one has
$\partial_{\vec z}\hat F=I_{m}$ \emph{for every} $(\vec z,\sigma)$, so
by continuity of $(\vec z,\sigma,h)\mapsto\partial_{\vec z}\hat F$ the
open set $\mathcal O:=\{\det\partial_{\vec z}\hat F\neq0\}$ contains the
whole slice $\R^{m}\times\widetilde K\times\{0\}$.  The implicit
function theorem at $(\vec z_{0},\sigma_{0},0)$ thus furnishes a
product neighborhood
$B_{\sigma_{0}}\times\Omega_{\sigma_{0}}\times H_{\sigma_{0}}$ of that
point, which we may take inside $\mathcal O$ (so that
$\partial_{\vec z}\hat F$ is invertible throughout it) and small enough
that $\vec\zeta_{\sigma}\in B_{\sigma_{0}}$ for all
$\sigma\in\Omega_{\sigma_{0}}$, together with a smooth map
\[
  \psi_{\sigma_{0}}\colon\Omega_{\sigma_{0}}\times H_{\sigma_{0}}\longrightarrow B_{\sigma_{0}}
\]
such that, for every $(\sigma,h)\in\Omega_{\sigma_{0}}\times H_{\sigma_{0}}$,
$\psi_{\sigma_{0}}(\sigma,h)$ is the unique $\vec z\in B_{\sigma_{0}}$
solving $\hat F(\vec z,\sigma,h)=0$.

\medskip\noindent
\emph{Step 2: a uniform interval and neighborhood by compactness.}
The sets $\{\Omega_{\sigma_{0}}\}_{\sigma_{0}\in K}$ form an open cover
of the compact set $K$; extract a finite subcover with centers
$\sigma_{1},\dots,\sigma_{n}$ and write
$\Omega_{i}:=\Omega_{\sigma_{i}}$, $H_{i}:=H_{\sigma_{i}}$,
$B_{i}:=B_{\sigma_{i}}$, $\psi_{i}:=\psi_{\sigma_{i}}$.  Set
\[
  U_K:=\bigcap_{i=1}^{n}H_{i},
  \qquad
  V_K:=\bigcup_{i=1}^{n}\Omega_{i},
  \qquad
  \mathcal N:=\bigcup_{i=1}^{n}\bigl(B_{i}\times\Omega_{i}\bigr).
\]
A finite intersection of open intervals about $0$ is an open interval
about $0$, so $0\in U_K$; $V_K$ is an open neighborhood of $K$; and, by the
last clause of Step~1, $\mathcal N$ is an open neighborhood in
$\R^{m}\times V_K$ of the section $\{(\vec\zeta_{\sigma},\sigma):\sigma\in V_K\}$.

\medskip\noindent
\emph{Step 3: the local solutions agree on overlaps.}
Fix $\sigma\in\Omega_{i}\cap\Omega_{j}$ and consider
\[
  A:=\bigl\{h\in U_K:\psi_{i}(\sigma,h)=\psi_{j}(\sigma,h)\bigr\}.
\]
We show $A=U_K$ by showing it is nonempty, closed, and open in the
connected set $U_K$.

\emph{Nonempty.}  At $h=0$ the stage equation reads
$\hat F(\vec z,\sigma,0)=\vec z-\vec\zeta_{\sigma}=0$, whose only
solution is $\vec z=\vec\zeta_{\sigma}$.  Hence
\[
  \psi_{i}(\sigma,0)\;=\;\vec\zeta_{\sigma}\;=\;\psi_{j}(\sigma,0),
\]
so $0\in A$.

\emph{Closed.}  The map $h\mapsto\psi_{i}(\sigma,h)-\psi_{j}(\sigma,h)$
is continuous on $U_K$, so
\[
  A\;=\;\bigl(\psi_{i}(\sigma,\cdot)-\psi_{j}(\sigma,\cdot)\bigr)^{-1}(\{0\})
\]
is the preimage of a closed set.

\emph{Open.}  Let $h_{*}\in A$ and
$\vec z_{*}:=\psi_{i}(\sigma,h_{*})=\psi_{j}(\sigma,h_{*})$.  Since
$\vec z_{*}\in B_{i}$, $\sigma\in\Omega_{i}$, and
$h_{*}\in U_K\subseteq H_{i}$, the point $(\vec z_{*},\sigma,h_{*})$ lies
in $B_{i}\times\Omega_{i}\times H_{i}\subseteq\mathcal O$, where
$\partial_{\vec z}\hat F$ is invertible.  Applying the implicit
function theorem there gives a ball $B_{*}\ni\vec z_{*}$ and a smooth
$\chi$, defined for $(\sigma',h')$ near $(\sigma,h_{*})$, that is the
unique solution of $\hat F(\cdot,\sigma',h')=0$ in $B_{*}$.  By
continuity of $\psi_{i}$ and $\psi_{j}$, for $(\sigma',h')$ near
$(\sigma,h_{*})$ both $\psi_{i}(\sigma',h')$ and $\psi_{j}(\sigma',h')$
lie in $B_{*}$ and solve $\hat F(\cdot,\sigma',h')=0$, so the
uniqueness of $\chi$ gives
\[
  \psi_{i}(\sigma',h')\;=\;\chi(\sigma',h')\;=\;\psi_{j}(\sigma',h').
\]
Taking $\sigma'=\sigma$ shows that every $h$ near $h_{*}$ lies in $A$,
so $A$ is open.

As $U_K$ is an interval, hence connected, $A=U_K$: the maps $\psi_{i}$ and
$\psi_{j}$ agree on $(\Omega_{i}\cap\Omega_{j})\times U_K$.

\medskip\noindent
\emph{Step 4: the glued solve map.}
Define $\varphi_{\vec G}\colon V_K\times U_K\to\R^{m}$ by
$\varphi_{\vec G}(\sigma,h):=\psi_{i}(\sigma,h)$ whenever
$\sigma\in\Omega_{i}$.  By Step~3 this is well defined, and it is smooth
because it coincides near each point with one of the smooth $\psi_{i}$.
Fix $\sigma\in\Omega_{i}$ and $h\in U_K$.  Since $\psi_{i}$ takes
values in $B_{i}$ and solves the stage equation,
\[
  \bigl(\varphi_{\vec G}(\sigma,h),\sigma\bigr)\in B_{i}\times\Omega_{i}\subseteq\mathcal N,
  \qquad
  \hat F\bigl(\varphi_{\vec G}(\sigma,h),\sigma,h\bigr)
  =\hat F\bigl(\psi_{i}(\sigma,h),\sigma,h\bigr)
  =0,
\]
so $\varphi_{\vec G}$ solves the stage equation.  For uniqueness, the
slice $\mathcal N_{\sigma}:=\{\vec z:(\vec z,\sigma)\in\mathcal N\}$ is
a neighborhood of $\vec\zeta_{\sigma}$ containing $B_{i}$.  If
$\vec z\in\mathcal N_{\sigma}$ satisfies $\hat F(\vec z,\sigma,h)=0$,
then $(\vec z,\sigma)\in B_{j}\times\Omega_{j}$ for some $j$, and
\[
  \vec z
  \;\stackrel{\text{Step 1}}{=}\;\psi_{j}(\sigma,h)
  \;\stackrel{\text{Step 3}}{=}\;\varphi_{\vec G}(\sigma,h).
\]
Thus $\varphi_{\vec G}(\sigma,h)$ is the unique solution in the
neighborhood $\mathcal N_{\sigma}$ of $\vec\zeta_{\sigma}$.

\medskip\noindent
\emph{Step 5: uniform consistency as $h\to0$.}
Rearranging $\hat F=0$ gives
$\varphi_{\vec G}(\sigma,h)-\vec\zeta_{\sigma}=h\,\sem{\vec G}_\nu(\varphi_{\vec G}(\sigma,h),\sigma)$.
Pick a compact interval $[-h_{1},h_{1}]\subseteq U_K$.  The continuous
image $\varphi_{\vec G}\bigl(K\times[-h_{1},h_{1}]\bigr)$ is compact, so
$(\varphi_{\vec G}(\sigma,h),\sigma)$ ranges over a compact subset of
$\R^{m}\times\widetilde K$ as $(\sigma,h)$ ranges over
$K\times[-h_{1},h_{1}]$; on it $\|\vec G\|$ attains a finite bound $M$.
Hence, for all $\sigma\in K$ and $|h|\le h_{1}$,
\[
  \|\varphi_{\vec G}(\sigma,h)-\vec\zeta_{\sigma}\|
  =|h|\,\|\sem{\vec G}_\nu(\varphi_{\vec G}(\sigma,h),\sigma)\|\le M\,|h|,
\]
which tends to $0$ uniformly in $\sigma\in K$ as $h\to0$.  This
establishes the theorem with the data $U_K$, $V_K$, and $\varphi_{\vec G}$
constructed above; taking the step size to be the logical variable
$h\in U_K$ recovers the solve map of \S\ref{subsec:solve}.
\end{proof}


\thmsmoothdenot*

We need a small auxiliary lemma to compose two commands while
controlling neighborhoods.

\begin{lemma}[Compact tube]
\label{lem:composition}
Let $S\subseteq\R^{D}$ be compact and $\widetilde S\supseteq S$ open.
Then there is an open set $W$ with
$S\subseteq W\subseteq\overline W\subseteq\widetilde S$ and
$\overline W$ compact.  Consequently, for every open interval
$U\subseteq\R$, every continuous
$f\colon\widetilde S\times U\to\R^{D}$, and every compact interval
$I\subseteq U$, the set $f(\overline W\times I)$ is a compact set
containing $f(W\times I)$.
\end{lemma}

\begin{proof}
Since $\widetilde S$ is open, every $\sigma\in S$ has a radius
$r_{\sigma}>0$ with $\overline B(\sigma,r_{\sigma})\subseteq\widetilde S$.
The open balls $B(\sigma,r_{\sigma})$ cover the compact set $S$; extract
a finite subcover with centers $\sigma_{1},\dots,\sigma_{n}$ and let $W$
be its union.  Then
\[
  S
  \;\subseteq\; W=\bigcup_{i=1}^{n}B(\sigma_{i},r_{\sigma_{i}})
  \;\subseteq\; \overline W
  \;\subseteq\; \bigcup_{i=1}^{n}\overline B(\sigma_{i},r_{\sigma_{i}})
  \;\subseteq\; \widetilde S,
\]
and $\overline W$ is compact as a closed subset of a finite union of
closed balls.  Finally,
\[
  f(W\times I)\;\subseteq\; f(\overline W\times I),
\]
and the right-hand side is the continuous image of the compact set
$\overline W\times I$, hence compact.
\end{proof}

\begin{proof}[Proof of \Cref{thm:smooth-denot}]
For a valuation $\nu$ and a real number $h$, write $\nu_h$ for the valuation $\nu$ with the step size set to $h$, and write
$F_C(\sigma,h):=\sem{C}_{\nu_h}(\sigma)$.
We first prove the smoothness claim by structural induction on the
command $C$. The claim is that for every valuation $\nu$ and every compact $S\subseteq\R^{D}$ there exist an open
neighborhood $\widetilde K\supseteq S$
and an open interval $U\ni0$ such that
$F_C$ is defined and smooth on
$\widetilde K\times U$.  Note that the induction hypothesis is
quantified over \emph{all} valuations and \emph{all} compact subsets of $\R^{D}$. This is what allows
the sequencing case to instantiate it at the (compact) image of the
first command, and the loop case to instantiate it at each value of the loop counter.  The reachability claim is then extracted from the
induction at the end.

\medskip\noindent
\emph{Case $\Skip$.}  The denotation
\[
  F_{\Skip}(\sigma,h)\;=\;\sigma
\]
is the identity in $\sigma$ and constant in $h$, hence smooth on
$\R^{D}\times\R$; take $\widetilde K=\R^{D}$ and $U=\R$.

\medskip\noindent
\emph{Case assignment $\vec x:=\vec e$.}
The denotation is
$F_{\vec x:=\vec e}(\sigma,h)=\sigma[\vec x\leftarrow\sem{\vec e}_{\nu_h}(\sigma)]$.
An expression without calls to implicit solvers is built from program variables, logical variables, constants, and smooth primitives. The map
$(\sigma,h)\mapsto\sem{e}_{\nu_h}(\sigma)$ is therefore jointly smooth
on $\R^{D}\times\R$, since $h$ enters as an additional real argument of a
smooth function and every other logical variable is a constant.  If $\vec e$ contains
$\Solve{\vec y}{\vec\xi}{\vec G}$ subexpressions, then \Cref{thm:ift},
applied to the compact set $S$, supplies for each one an open
neighborhood $V\supseteq S$ and an open interval
$U\ni0$ on which its denotation $\varphi_{\vec G}(\sigma,h)$ is
jointly smooth; intersecting these finitely many neighborhoods and
intervals makes $(\sigma,h)\mapsto\sem{\vec e}_{\nu_h}(\sigma)$ defined and smooth on
the resulting $\widetilde K\times U$.  The update operation
$u(\sigma,\vec v)=\sigma[\vec x\leftarrow\vec v]$ is smooth (linear in
$\vec v$ and the identity in the coordinates of $\sigma$ outside
$\vec x$), so
\[
  F_{\vec x:=\vec e}(\sigma,h)
  \;=\;u\bigl(\sigma,\sem{\vec e}_{\nu_h}(\sigma)\bigr)
\]
is a composite of smooth maps on $\widetilde K\times U$.

\medskip\noindent
\emph{Case sequencing $C_{1};\,C_{2}$.}
$F_{C_{1};C_{2}}(\sigma,h)=F_{C_{2}}(F_{C_{1}}(\sigma,h),h)$.  By the
induction hypothesis for $C_{1}$ at $S$, obtain
$\widetilde K_{1}\supseteq S$ and $U_{1}\ni0$ with
$f:=F_{C_{1}}$ smooth on
$\widetilde K_{1}\times U_{1}$.  Fix an open interval $I\ni0$ with
compact closure $\overline I\subseteq U_{1}$, and apply
\Cref{lem:composition} to get an open $W$ with
$S\subseteq W\subseteq\overline W\subseteq\widetilde K_{1}$ and the
compact set $K_{1}:=f(\overline W\times\overline I)\subseteq\R^{D}$.  By the induction
hypothesis for $C_{2}$ at the compact set $K_{1}$, obtain
$\widetilde K_{2}\supseteq K_{1}$ and $U_{2}\ni0$ with
$g:=F_{C_{2}}$ smooth on
$\widetilde K_{2}\times U_{2}$.  For
$(\sigma,h)\in W\times(I\cap U_{2})$,
\[
  f(\sigma,h)\;\in\; f(\overline W\times\overline I)\;=\;K_{1}\;\subseteq\;\widetilde K_{2},
  \qquad\text{so}\qquad
  F_{C_{1};C_{2}}(\sigma,h)\;=\;g\bigl(f(\sigma,h),h\bigr)
\]
is defined and smooth there, as a composite of smooth maps.
Take $\widetilde K:=W$ and $U:=I\cap U_{2}$.

\medskip\noindent
\emph{Case bounded iteration $\For{T}\,C$.}
Let $n=\nu(T)$. By the semantics,
\[
  F_{\For{T}\,C}(\sigma,h)
  \;=\;\bigl(\sem{C}_{\nu_h[i\mapsto n-1]}\circ\cdots\circ\sem{C}_{\nu_h[i\mapsto 0]}\bigr)(\sigma),
\]
the sequential composition of the body for the counter values
$k=0,1,\dots,n-1$.  The induction hypothesis for $C$ holds at every valuation, in particular at $\nu[i\mapsto k]$ for each $k$, and at every compact subset of $\R^{D}$. Iterating the
sequencing case across the $n$-step composition supplies the
requisite open neighborhood and interval. If $n=0$, the loop is the
identity.

\medskip\noindent
\emph{Reachability.}
Now unroll the bounded loops of $C$, writing it as the sequence of
assignments $A_{1};\dots;A_{N}$, where each copy of a loop body has the value of its counter substituted for the counter.  Each prefix
$P_{i}\equiv A_{1};\dots;A_{i}$ is itself a command, so the claim just
proven applies to it at $S=K_{0}$, giving an open
$\widetilde K_{i}\supseteq K_{0}$ and an open interval $U_{i}\ni0$ on
which $F_{P_{i}}$ is defined and smooth.  Shrink the
data produced for $C$ so that
$\widetilde K\subseteq\bigcap_{i}\widetilde K_{i}$ and
$U\subseteq\bigcap_{i}U_{i}$, and shrink $U$ once more to an open
interval $I\ni0$ whose compact closure $\overline I$ lies in the
previous $U$.  \Cref{lem:composition} yields an open $W$ with
$K_{0}\subseteq W\subseteq\overline W\subseteq\widetilde K$, and for
each $i$ the set
$K_{i}:=F_{P_{i}}(\overline W\times\overline I)\subseteq\R^{D}$ is
compact, with
\[
  F_{P_{i}}(\sigma,h)\;\in\;F_{P_{i}}(\overline W\times\overline I)\;=\;K_{i}
  \qquad\text{for all }\sigma\in K_{0}\subseteq W\text{ and }h\in I.
\]
Hence the finite union
\[
  K\;:=\;K_{0}\cup K_{1}\cup\dots\cup K_{N}
\]
is a compact subset of $\R^{D}$ containing all states reachable from
$K_{0}$, as claimed.
\end{proof}

\section{Proof of Soundness}
\label{app:soundness}

We first show that substitution is pullback. This is the key technical lemma that underlies the soundness of the logic.
Throughout, $\nu$ is a valuation. Denotations under $\nu$ are partial, and each is defined and smooth on an open set of states (\Cref{subsec:solve}). Without calls to implicit solvers, they are defined on all of $\R^{D}$.

\paragraph{Substitution.}
Let $\vec p = (p_{1},\dots,p_{m})$ be a tuple of distinct program
variables and $\vec u = (u_{1},\dots,u_{m})$ a tuple of
expressions.  The associated
\emph{simultaneous-substitution map} is
\[
  U_{\vec p,\vec u}(\sigma)
  \;:=\;
  \sigma\bigl[\vec p\leftarrow\sem{\vec u}_\nu(\sigma)\bigr],
\]
which is defined at $\sigma$ when $\sem{\vec u}_\nu$ is.
The syntactic substitution $A[\vec u/\vec p]$ replaces each occurrence of $p_j$ in the atoms of $A$ by $u_j$, and it is defined by
induction on the assertion grammar:
\begin{align*}
  e[\vec u/\vec p]
    &:= \text{the expression $e$ with each $p_j$ replaced by $u_j$}, &
  (dA)[\vec u/\vec p]
    &:= d\bigl(A[\vec u/\vec p]\bigr), \\
  (A_{1}+A_{2})[\vec u/\vec p]
    &:= A_{1}[\vec u/\vec p] + A_{2}[\vec u/\vec p], &
  (A_{1}\wedge A_{2})[\vec u/\vec p]
    &:= A_{1}[\vec u/\vec p] \wedge A_{2}[\vec u/\vec p].
\end{align*}
Since substitution only targets program variables, every logical
variable $\ell$ satisfies $\ell[\vec u/\vec p]=\ell$. A routine induction on expressions shows that for every expression $e$ and every state $\sigma$ at which $U_{\vec p,\vec u}$ is defined and $\sem{e}_\nu$ is defined at $U_{\vec p,\vec u}(\sigma)$,
\begin{equation}\label{eq:subst-expr}
  \sem{e[\vec u/\vec p]}_\nu(\sigma)=\sem{e}_\nu\bigl(U_{\vec p,\vec u}(\sigma)\bigr).
\end{equation}

\begin{lemma}[Substitution of logical variables]
\label{lem:subst-logical}
Let $i$ be a logical variable and $t$ an expression built from logical variables and constants. For every assertion $A$, $\sem{A[t/i]}_\nu=\sem{A}_{\nu[i\mapsto\sem{t}_\nu]}$.
\end{lemma}
\begin{proof}
By induction on $A$, with an inner induction on expressions for atoms;
write $\nu'=\nu[i\mapsto\sem{t}_\nu]$.  Every clause of the semantics of
expressions and assertions reads a logical variable only through the
valuation, so the only nontrivial base case is the variable $i$ itself:
\[
  \sem{i[t/i]}_\nu\;=\;\sem{t}_\nu\;=\;\sem{i}_{\nu'} .
\]
The remaining cases follow from the induction hypothesis (IH); for
instance,
\[
  \sem{(dA)[t/i]}_\nu
  \;=\;d\,\sem{A[t/i]}_\nu
  \;\stackrel{\text{IH}}{=}\;d\,\sem{A}_{\nu'}
  \;=\;\sem{dA}_{\nu'},
\]
and the cases for $+$, $\wedge$, and primitive operations are identical.
\end{proof}

\begin{lemma}[Pullback compatibilities]
\label{lem:pullback-props}
Let $F\colon X\to Y$ be smooth.  Then $F^{*}$ satisfies the following,
each a direct consequence of \Cref{def:pullback}:
\begin{itemize}
  \item[(P1)] \emph{Precomposition on $0$-forms:} for any
    $g\in C^{\infty}(Y,\R)$, $\;(F^{*}g)(x)=g(F(x))$.
  \item[(P2)] \emph{Additivity and wedge-compatibility:}
    $F^{*}(\alpha+\beta)=F^{*}\alpha+F^{*}\beta$ and
    $F^{*}(\alpha\wedge\beta)=F^{*}\alpha\wedge F^{*}\beta$.
  \item[(P3)] \emph{Naturality of $d$:}
    $F^{*}(d\alpha)=d(F^{*}\alpha)$.
    \item [(P4)] \emph{Functoriality:} for any smooth $G\colon Y\to Z$,
    $(G\circ F)^{*}=F^{*}\circ G^{*}$
\end{itemize}
These identities are local, so they also hold on any open set where $F$ is defined and smooth and the forms are defined.
\end{lemma}

\begin{lemma}[Substitution equals pullback]
\label{lem:subst-pullback}
For every assertion $A$ and every state $\sigma$ at which $U_{\vec p,\vec u}$ is defined and $\sem{A}_\nu$ is defined at $U_{\vec p,\vec u}(\sigma)$, the form $\sem{A[\vec u/\vec p]}_\nu$ is defined at $\sigma$ and
\[
  \bigl(U_{\vec p,\vec u}^{*}\,\sem{A}_\nu\bigr)_\sigma
  \;=\;
  \bigl(\sem{A[\vec u/\vec p]}_\nu\bigr)_\sigma .
\]
\end{lemma}

\begin{proof}
Abbreviate $U:=U_{\vec p,\vec u}$. The set of states $\sigma$ described in the lemma is open, and the identities below hold at every state of this set, hence on a neighborhood of each of its states. The proof is by
structural induction on $A$, using the 
compatibilities (P1)--(P3) of \Cref{lem:pullback-props}.
 
\medskip\noindent
\emph{Atom $A=e$.}\;  Both sides of the claim are $0$-forms. By (P1) and \eqref{eq:subst-expr},
\[
  \bigl(U^{*}\sem{e}_\nu\bigr)(\sigma)
  \;=\; \sem{e}_\nu\bigl(U(\sigma)\bigr)
  \;=\; \sem{e[\vec u/\vec p]}_\nu(\sigma).
\]

\medskip\noindent
\emph{Inductive cases.}\; Each case is an application of (P2) or
(P3), invoking the induction hypothesis (IH).
\begin{align*}
  U^{*}\sem{A_{1}+A_{2}}_\nu
    &\stackrel{\text{(P2)}}{=}
       U^{*}\sem{A_{1}}_\nu + U^{*}\sem{A_{2}}_\nu
       \stackrel{\text{IH}}{=}
       \sem{A_{1}[\vec u/\vec p]}_\nu + \sem{A_{2}[\vec u/\vec p]}_\nu
       = \sem{(A_{1}+A_{2})[\vec u/\vec p]}_\nu, \\[2pt]
  U^{*}\sem{A_{1}\wedge A_{2}}_\nu
    &\stackrel{\text{(P2)}}{=}
       U^{*}\sem{A_{1}}_\nu \wedge U^{*}\sem{A_{2}}_\nu
       \stackrel{\text{IH}}{=}
       \sem{A_{1}[\vec u/\vec p]}_\nu \wedge \sem{A_{2}[\vec u/\vec p]}_\nu
       = \sem{(A_{1}\wedge A_{2})[\vec u/\vec p]}_\nu, \\[2pt]
  U^{*}\sem{dB}_\nu
    &\stackrel{\text{(P3)}}{=}
       d\bigl(U^{*}\sem{B}_\nu\bigr)
       \stackrel{\text{IH}}{=}
       d\,\sem{B[\vec u/\vec p]}_\nu
       = \sem{(dB)[\vec u/\vec p]}_\nu.
\end{align*}
The final equality in each line is the corresponding clause in the
definition of $\sem{\cdot}_\nu$ and the syntactic substitution.
\end{proof}

\subsection{Soundness}
\thmexactsound*
\begin{proof}
By induction on the height of a derivation $\mathcal{D}$ of
$\Delta\vdash\{A\}\,C\,\{B\}$. The induction hypothesis quantifies over all valuations of the context of each premise.  Fix a valuation $\nu$ of $\Delta$ and
write $F_{C}:=\sem{C}_\nu$, a partial map that is smooth on the open set where it is defined. Call a state $\sigma$ \emph{admissible} for the triple $\{A\}\,C\,\{B\}$ if $F_C$ is defined at $\sigma$ and $\sem{B}_\nu$ is defined at $F_C(\sigma)$. The admissible states form an open set. We must show that at every admissible $\sigma$, $\sem{A}_\nu$ is defined and $(F_C^{*}\sem{B}_\nu)_\sigma=(\sem{A}_\nu)_\sigma$. We use the pullback
compatibilities (P1)--(P4) of \Cref{lem:pullback-props} on the open set of admissible states, and we drop the subscript $\nu$ when it is clear.

\medskip\noindent
\emph{Base cases.}

\emph{\textsc{Skip}.}
Since $F_{\Skip}=\id$,
\[
  F_{\Skip}^{*}\sem{A}\;=\;\id^{*}\sem{A}\;=\;\sem{A},
\]
which is $\nu\models\{A\}\,\Skip\,\{A\}$.

\emph{\textsc{Assign}.}
For $C\equiv\vec x:=\vec e$, the denotational semantics gives
$F_{C}(\sigma)=\sigma[\vec x\leftarrow\sem{\vec e}(\sigma)]
 =U_{\vec x,\vec e}(\sigma)$, so $F_{C}=U_{\vec x,\vec e}$.  At every
admissible state,
\[
  F_{C}^{*}\sem{A}
  \;=\;U_{\vec x,\vec e}^{*}\sem{A}
  \;\stackrel{\text{\Cref{lem:subst-pullback}}}{=}\;\sem{A[\vec e/\vec x]},
\]
with \Cref{lem:subst-pullback} instantiated at $\vec p=\vec x$ and
$\vec u=\vec e$.  This is $\nu\models\{A[\vec e/\vec x]\}\,C\,\{A\}$.
This covers implicit solves as a special case. When $\vec e$ is a
$\Solve{\vec y}{\vec\xi}{\vec G}$, its denotation
$\sem{\vec e}=\varphi_{\vec G}(\cdot,\nu(h))$ is smooth on the open set where it is defined (\Cref{subsec:solve}), so $U_{\vec x,\vec e}$
is a smooth substitution map there and the same argument yields
$\nu\models\{A[\Solve{\vec y}{\vec\xi}{\vec G}/\vec x]\}\,\vec x:=\Solve{\vec y}{\vec\xi}{\vec G}\,\{A\}$.

\emph{\textsc{Const}.}
Suppose $\mathrm{fv}(A)\cap\mathrm{mod}(C)=\emptyset$, and write
$M:=\mathrm{mod}(C)$.  The map $F_{C}$ fixes every coordinate outside
$M$, so for $j\notin M$ the $j$-th component of $F_{C}$ is the coordinate
projection $x_{j}$. Logical variables are never modified, and their values are given by $\nu$. Hence, for $j\notin M$ and for every atom $e$ with
$\mathrm{fv}(e)\cap M=\emptyset$,
\[
  F_{C}^{*}(dx_{j})\;\stackrel{\text{(P3)}}{=}\;d(x_{j}\circ F_{C})\;=\;dx_{j},
  \qquad
  F_{C}^{*}\sem{e}\;\stackrel{\text{(P1)}}{=}\;\sem{e}\circ F_{C}\;=\;\sem{e},
\]
since $\sem{e}$ depends only on coordinates outside $M$. For the same reason, $\sem{e}$ is defined at $\sigma$ whenever it is defined at $F_C(\sigma)$.  Every subassertion of $A$
also has no free variables in $M$, so a structural induction on $A$
propagates these identities to all of $\sem{A}$:
\begin{align*}
  F_{C}^{*}\sem{A_{1}+A_{2}}
    &\stackrel{\text{(P2)}}{=} F_{C}^{*}\sem{A_{1}}+F_{C}^{*}\sem{A_{2}}
     \stackrel{\text{IH}}{=} \sem{A_{1}}+\sem{A_{2}}
     = \sem{A_{1}+A_{2}},\\
  F_{C}^{*}\sem{A_{1}\wedge A_{2}}
    &\stackrel{\text{(P2)}}{=} F_{C}^{*}\sem{A_{1}}\wedge F_{C}^{*}\sem{A_{2}}
     \stackrel{\text{IH}}{=} \sem{A_{1}}\wedge\sem{A_{2}}
     = \sem{A_{1}\wedge A_{2}},\\
  F_{C}^{*}\sem{dB}
    &\stackrel{\text{(P3)}}{=} d\bigl(F_{C}^{*}\sem{B}\bigr)
     \stackrel{\text{IH}}{=} d\,\sem{B}
     = \sem{dB}.
\end{align*}
Hence $F_{C}^{*}\sem{A}=\sem{A}$ at every admissible state, i.e.\
$\nu\models\{A\}\,C\,\{A\}$.

\medskip\noindent
\emph{Inductive step.}
The last rule applied has one or more premises derivable at strictly
smaller height. By the induction hypothesis each premise is valid at every valuation of its context.

\emph{\textsc{Seq}.}
The denotational semantics gives
$F_{C_{1};C_{2}}=F_{C_{2}}\circ F_{C_{1}}$. Let $\sigma$ be admissible for $\{P\}\,C_1;C_2\,\{R\}$. Then $F_{C_1}(\sigma)$ is admissible for the second premise, so $\sem{Q}$ is defined at $F_{C_1}(\sigma)$ and $F_{C_{2}}^{*}\sem{R}=\sem{Q}$ on a neighborhood of $F_{C_1}(\sigma)$. Hence $\sigma$ is admissible for the first premise, so $\sem{P}$ is defined at $\sigma$ and $F_{C_{1}}^{*}\sem{Q}=\sem{P}$ at $\sigma$. By functoriality,
\[
  F_{C_{1};C_{2}}^{*}\sem{R}
  \;\stackrel{\text{(P4)}}{=}\; F_{C_{1}}^{*}\bigl(F_{C_{2}}^{*}\sem{R}\bigr)
  \;\stackrel{\text{prem.~2}}{=}\; F_{C_{1}}^{*}\sem{Q}
  \;\stackrel{\text{prem.~1}}{=}\; \sem{P}
\]
at $\sigma$.

\emph{\textsc{For}.}
Let $n=\nu(T)$. Write $F_{k} := \sem{C}_{\nu[i\mapsto k]}$ for the denotation of the body with the
loop counter $i$ set to $k$, and
$G_{n} := F_{n-1}\circ F_{n-2}\circ\cdots\circ F_{0}$ for
the denotation of $\For{T}\,C$, with $G_{0}=\id$.
Since $i$ is not declared in $\Delta$, $\nu[i\mapsto k]$ is a valuation of $\Delta,i{:}\N$ for each $k$. The premise is valid at $\nu[i\mapsto k]$, so at every state admissible for it,
\[
  F_{k}^{*}\sem{A}_{\nu[i\mapsto k+1]}
  \;\stackrel{\text{\Cref{lem:subst-logical}}}{=}\;
  F_{k}^{*}\sem{A[(i+1)/i]}_{\nu[i\mapsto k]}
  \;\stackrel{\text{prem.}}{=}\;
  \sem{A}_{\nu[i\mapsto k]} .
\] By \Cref{lem:subst-logical} again, the pre- and postcondition of the conclusion denote $\sem{A}_{\nu[i\mapsto 0]}$ and $\sem{A}_{\nu[i\mapsto n]}$.
We show by induction on $m\le n$ that
$G_{m}^{*}\sem{A}_{\nu[i\mapsto m]}=\sem{A}_{\nu[i\mapsto 0]}$ at every state admissible for $G_m$ and $\sem{A}_{\nu[i\mapsto m]}$. If $m=0$, then $G_{0}=\id$ and the
claim is immediate. For $m\ge 1$, $G_{m}=F_{m-1}\circ G_{m-1}$, and the argument of the \textsc{Seq} case, applied to the induction hypothesis for $G_{m-1}$ and the premise at $k=m-1$, gives
\[
  G_{m}^{*}\sem{A}_{\nu[i\mapsto m]}
  \;\stackrel{\text{(P4)}}{=}\; G_{m-1}^{*}\bigl(F_{m-1}^{*}\sem{A}_{\nu[i\mapsto m]}\bigr)
  \;\stackrel{\text{prem.}}{=}\; G_{m-1}^{*}\sem{A}_{\nu[i\mapsto m-1]}
  \;\stackrel{\text{IH}}{=}\; \sem{A}_{\nu[i\mapsto 0]}.
\]
Taking $m=n$ gives the conclusion of \textsc{For}.

\emph{\textsc{Sum}.}
A state admissible for the conclusion is admissible for both premises, since $\sem{B_1+B_2}$ is defined exactly where $\sem{B_1}$ and $\sem{B_2}$ are. By linearity of pullback and the premises
$F_{C}^{*}\sem{B_{j}}=\sem{A_{j}}$ ($j=1,2$),
\[
  F_{C}^{*}\sem{B_{1}+B_{2}}
  \;\stackrel{\text{(P2)}}{=}\; F_{C}^{*}\sem{B_{1}}+F_{C}^{*}\sem{B_{2}}
  \;\stackrel{\text{prem.}}{=}\; \sem{A_{1}}+\sem{A_{2}}
  \;=\; \sem{A_{1}+A_{2}}.
\]

\emph{\textsc{Wedge}.}
By wedge-compatibility and the same premises,
\[
  F_{C}^{*}\sem{B_{1}\wedge B_{2}}
  \;\stackrel{\text{(P2)}}{=}\; F_{C}^{*}\sem{B_{1}}\wedge F_{C}^{*}\sem{B_{2}}
  \;\stackrel{\text{prem.}}{=}\; \sem{A_{1}}\wedge\sem{A_{2}}
  \;=\; \sem{A_{1}\wedge A_{2}}.
\]

\emph{\textsc{Ext}.}
The form $\sem{dB}$ is defined exactly where $\sem{B}$ is. By naturality of $d$ and the premise $F_{C}^{*}\sem{B}=\sem{A}$,
which holds on the open set of admissible states,
\[
  F_{C}^{*}\sem{dB}
  \;=\; F_{C}^{*}\bigl(d\,\sem{B}\bigr)
  \;\stackrel{\text{(P3)}}{=}\; d\bigl(F_{C}^{*}\sem{B}\bigr)
  \;\stackrel{\text{prem.}}{=}\; d\,\sem{A}
  \;=\; \sem{dA},
\]
which is the conclusion $\nu\models\{dA\}\,C\,\{dB\}$.

\emph{\textsc{Equiv}.}
Suppose $A\equiv A'$ and $B\equiv B'$, so $\sem{A}=\sem{A'}$ and
$\sem{B}=\sem{B'}$ with the same sets of definition. The premise gives $F_{C}^{*}\sem{B}=\sem{A}$ at every admissible state, so
\[
  F_{C}^{*}\sem{B'}
  \;=\; F_{C}^{*}\sem{B}
  \;\stackrel{\text{prem.}}{=}\; \sem{A}
  \;=\; \sem{A'},
\]
which is $\nu\models\{A'\}\,C\,\{B'\}$.

\medskip
This completes the induction. Since $\nu$ was an arbitrary valuation of $\Delta$, $\Delta\models\{A\}\,C\,\{B\}$ holds in
every case.
\end{proof}
}{}
\end{document}